\documentclass[letterpaper,10pt,journal,onecolumn]{IEEEtran}
\usepackage[T1]{fontenc}
\usepackage{amsmath,amssymb,booktabs,tikz,cite}
\usepackage[hidelinks,pdfencoding=auto,psdextra]{hyperref}
\hypersetup{pdftitle={What the Collector Learns from Compressed Randomized Response}}
\newtheorem{theorem}{Theorem}
\newtheorem{proposition}{Proposition}
\newtheorem{definition}{Definition}
\newtheorem{lemma}{Lemma}
\newtheorem{corollary}{Corollary}
\hypersetup{pdfsubject={Channel simulation and local differential privacy},pdfauthor={Jiseok Bang and Seungkwang Lee}}

\begin{document}

\title{What the Collector Learns from Compressed Randomized Response}
\author{Jiseok~Bang and Seungkwang~Lee%
\thanks{Jiseok Bang and Seungkwang Lee are with the Department of Cyber Security, Dankook University, Yongin 16890, Republic of Korea. Correspondence should be addressed to Seungkwang Lee (sk.cryptographic@dankook.ac.kr).}%
\thanks{ORCID: \mbox{Jiseok Bang, \href{https://orcid.org/0009-0008-5285-9403}{0009-0008-5285-9403}}\ifCLASSOPTIONtwocolumn\protect\\\else,\ \fi\mbox{Seungkwang Lee, \href{https://orcid.org/0000-0001-9534-9624}{0000-0001-9534-9624}}.}}

\maketitle

\begin{abstract}
A client can reproduce a randomized report by sending a row index into a shared random table. What does the transcript (public state and index) reveal beyond the report? The input marks a nonempty set of positions. Conditional on the input, report bits are independent, with a higher probability of a one at marked positions. Fix the two probabilities strictly between zero and one, and fix the maximum number of marks at two or more. With free shared randomness, exact simulation requires only a constant number of bits as the report length grows. Preserving the original local differential privacy bound requires doubly logarithmic communication. If the report alone must suffice to simulate the transcript, the cost grows logarithmically. We measure excess information by the conditional mutual information between input and transcript given the report. Among exact protocols preserving the privacy bound, the minimum excess under the worst prior scales inversely with table size, from a sufficiently large multiple of the logarithm of the report length to a fixed fraction of the binary Rao bound. For two marks and sublinear table sizes in this range, we obtain the leading constant. We also analyze growing numbers of marks at fixed bit probabilities or a fixed privacy budget. For a 128-bit telemetry channel with one or two marks, exact simulation under the original privacy bound requires three bits. With five bits the minimax excess lies between 7.99388 and 9.43075 millionths of a bit per report.
\end{abstract}

\section{Introduction}
A browser and a collector share a random table of binary reports. The browser chooses a row using its private input and sends the row index, or \emph{address}. The collector sees the report and knows which other rows were available. Can this knowledge distinguish inputs that the report alone leaves equally likely?

Chrome used RAPPOR (Randomized Aggregatable Privacy-Preserving Ordinal Response) to estimate the distribution of homepages. Two hashes of a domain mark one or two positions in a Bloom filter~\cite{rappor,bloom,chromiumhash}. Randomization produces a 128-bit report with about 76 ones on average. For a new estimation task, the randomizer and estimator can be designed jointly~\cite{wangfreq,shah,zhousparse,zhangsparse}. Preserving the full report distribution lets a service reuse an existing dictionary estimator~\cite{rappor}. For independent reports it preserves the law of any estimator based on the decoded vectors, including joint likelihood methods~\cite{fanti}.

We seek the shortest fixed-length message that reproduces the report distribution exactly. We then require the \emph{transcript} (public state and address) to retain the report's pure local differential privacy (LDP) bound. The collector may still guess the input more accurately. To exclude every such gain, we require a single randomized map that simulates the transcript from the report for all inputs. We call the observations \emph{equivalent}. Table~\ref{tab:intro-costs} compares the costs.

\begin{table}[tb]
\caption{Communication in bits for one report. The growth rates are for fixed \(p,q,k\), \(k\ge2\). Growth and Shared count only the uplink when shared randomness is free. The last column counts setup and reply together (Section~\ref{sec:total-cost}). Both finite columns use a 128-bit report and all singletons and pairs.}
\label{tab:intro-costs}
\centering\small\setlength{\tabcolsep}{3pt}
\begin{tabular}{@{}lccc@{}}
\toprule
Guarantee & Growth & Shared & Unshared\\
\midrule
Exact report distribution & \(\Theta(1)\) & 1 & 14\\
Exact report and LDP & \(\log_2\log_2 n+O(1)\) & 3 & \([124,128]\)\\
Equivalence & \(\Theta(\log n)\) & \([8,12]\) & 128\\
\bottomrule
\end{tabular}
\end{table}

\subsection{Our contributions}
\label{sec:contributions}
\paragraph*{Communication}
When the transcript retains the LDP bound, two inputs attaining it on a report also attain it on every positive-probability transcript event decoding to that report. This forces larger tables. Let \(p<q\) be the probabilities of a one at unmarked and marked positions, respectively. For fixed \(p,q\) and up to \(k\) marks among \(n\) positions, with \(k\to\infty,\ k=o(n)\), exact output requires asymptotically \((q/p)^k\) addresses, attaining the maximum-likelihood bound~\cite{doolittle}. Privacy multiplies this count by \(\Theta(\ln(n/k))\). This factor persists at fixed privacy budget, where a constant number of addresses suffices for output alone. Equivalence imposes a Rao-type lower bound even without the empty input.

\paragraph*{Excess information}
The reduction in minimum expected logarithmic loss is \(I(X;T\mid Y)\) for input \(X\), transcript \(T\) and report \(Y\). Among exact protocols retaining the LDP bound, we minimize this gain under the worst prior. For fixed \(k\ge2\) the minimum scales as \(1/M\) in the range of table sizes \(M\) in Theorem~\ref{thm:information-minimax}. For \(M=o(n)\) in this range we identify the leading constant for pairs and conditions for the construction to remain optimal to first order for more marks. Under the assumptions of Theorem~\ref{thm:growing-excess}, \(M\) times this minimum grows exponentially in \(k\) at fixed \(p,q\) and decays as \(k^{-2}\) at fixed privacy budget. For irrational \(p\), the latter rate can fail if \(M\) grows too slowly.

\paragraph*{Finite bounds and decisions}
For the 128-bit channel, our five-bit protocol attains less than \(1.18\) times the minimax excess. Write \(1\,\mu\mathrm{bit}=10^{-6}\) bits. Consider any exact five-bit protocol retaining the original privacy bound on all singletons and pairs. If its worst-prior excess is at most \(9.43075\,\mu\mathrm{bit}\) per report, the probability that the public state allows reports of different Hamming weights exceeds \(54.9\%\). Under the same prior on ten domains, one design reveals less mutual information yet gives the collector more correct top-two guesses than another. Finally, without shared randomness, exact reporting under the original privacy bound requires at least 124 bits in total for one input-independent setup and one reply.

\subsection{Related work}
\label{sec:related}
\paragraph*{Private estimation}
Communication constraints affect the accuracy of private frequency estimates~\cite{wangfreq,trilemma}. For distribution estimation over \(d\) categories, Hadamard Response attains optimal sample complexity with at most \(\log_2 d+2\) bits per user and no shared randomness~\cite{hadamard}. For a single marked category, pairwise-independent RAPPOR (PI-RAPPOR) preserves the mean and variance of each estimated count at the same bit probabilities~\cite{feldman}. We require the full joint law of the report bits.

\paragraph*{Compression under privacy constraints}
For cap-based mechanisms with a uniform reference distribution, modified minimal random coding retains \(\varepsilon\)-LDP for any number of candidates. Its utility guarantee concerns estimation error~\cite{shah}. Poisson private representation uses a variable message length to reproduce the target law. It guarantees \(2\alpha\varepsilon\)-privacy for the index and shared randomness when the original mechanism is \(\varepsilon\)-private and \(\alpha>1\)~\cite{ppr}. Hillebrand et al.\ reduce expected communication for sparse vectors under metric privacy~\cite{hillebrand}. 

Bun et al.~\cite{bunHeavy} use a public list of candidates to approximate a protocol for \(N\) users. Under their hypotheses the message has \(O(\log\log N)\) bits at fixed error and the privacy bound increases by a constant factor. Our double logarithm is in the number of positions in one report and holds for exact output at the original privacy level.

Nam et al.~\cite{namResolution} define decompositions preserving the output law of a locally private channel. In their block design construction, each output identifies its class and its index within that class, hence both the public state and the message. A block design mechanism has only two likelihood levels per output. In our channel a report with at least two ones and two zeros has three levels on pairs.

\paragraph*{What the collector learns}
Blackwell's order compares statistical experiments by the decisions they support~\cite{blackwell}. A gain function assigns a reward to each decision and input~\cite{gain}. Different information objectives favor different mechanisms~\cite{extremal}. Neither the privacy parameter nor the estimation error determines the risk of inference~\cite{beyond}. Arcolezi and Gambs audit privacy loss empirically across local protocols~\cite{ldpaudit}. We hold the report law fixed and measure the gain from observing the transcript.

Privacy against a receiver entitled to an output also arises in secure randomized computation~\cite{data}. In randomized quantization of Laplace noise, for instance, the receiver can observe the dither as well as the message~\cite{laplace}. For our product channel, equivalence imposes moment identities on the columns of each public table.

\paragraph*{Channel simulation with shared randomness}
Harsha et al.\ study expected communication for remote generation~\cite{harsha}. Li and El Gamal~\cite{li} and Li~\cite{listrong} bound the conditional entropy of an output represented as a function of the input and independent shared randomness. Flamich et al.~\cite{flamich} use functional information to characterize the minimum such conditional entropy to within \(\log_2 e\) bits. For a fixed number of shared samples, Rowan et al.~\cite{rowan} bound expected message length using the mutual information between the input and output given those samples. Here we fix the message width and ask how informative the transcript is given the output.

With a fixed message alphabet, exact simulation amounts to a convex mixture of deterministic strategies with bounded output support~\cite{cubitt}. The minimum alphabet size is the signaling dimension~\cite{doolittle}. For equivalent observations, a decomposition for perfect privacy~\cite{perfect} yields the upper bound in~\eqref{eq:eq-finite}. Alon~\cite{alon} bounds rank under entrywise perturbations of the identity. Our rank bound uses the mean squared error in a matrix of likelihood moments. For binary-input symmetric-output channels, Zhao and Li~\cite{zhao} bound how much the weighted average capacity of the binary symmetric components can exceed the original channel capacity when the number of distinct crossover probabilities is limited.

The main proofs appear in Sections~\ref{sec:communication}--\ref{sec:evaluation} and Appendices~\ref{app:communication}--\ref{app:count}. The supplement gives the finite bounds and weight constraints in Proposition~\ref{prop:finite-private} (Parts A--D, J, and L.3), the remaining arguments for Theorem~\ref{thm:growing-excess} (Parts G and H), and the main computations for Section~\ref{sec:evaluation} (Parts F and M).

\section{Reports, transcripts, and the collector}
\label{sec:model}

\begin{definition}[Protocol]
An input \(X=x\) marks a nonempty subset of \([n]=\{1,\ldots,n\}\). Following the idea of randomized response~\cite{warner}, we randomize each bit of the input indicator vector. We call the resulting vector the \emph{native report} and denote its law by \(P_x\). Conditional on \(x\), its bits are independent, with probability \(q\) of a one on \(x\) and \(p\) elsewhere, where \(0<p<q<1\). The parties draw a fresh public state \(S\sim\mu\) independently of \(X\). The client uses private randomness to draw an address \(A\) from \(W_s(\cdot\mid x)\). The collector observes the transcript \(T=(S,A)\) and decodes \(Y=d(S,A)\). For a fixed state \(s\), the list \(d(s,1),\ldots,d(s,M)\) is the table, where \(M\) is the number of addresses. We can include independent decoder randomness in \(S\) and have the client ignore it.
\end{definition}

\begin{definition}[Three communication costs]
An uplink of \(b\) bits permits \(M=2^b\) addresses in each state. With free shared randomness, let \(M_{\rm out},M_{\rm priv},M_{\rm eq}\) be the minimum address counts for the three requirements below. Their costs in bits are \(b_j=\lceil\log_2 M_j\rceil\).
\begin{enumerate}
\item \emph{Exact output.} The entire vector \(Y\) has law \(P_x\) for each input.
\item \emph{Original privacy bound.} In addition to exact output, require \(P(T\in E\mid x)\le e^{\varepsilon_*}P(T\in E\mid x')\) for every event \(E\) and ordered input pair. Here \(\varepsilon_*\) is the smallest such parameter for the native report.
\item \emph{Equivalent observations.} Require exact output and a single randomized map from \(Y\) to \(T\) reproducing the transcript law for every input. The observations then allow the same decisions under every prior~\cite{blackwell,beyond}.
\end{enumerate}
\end{definition}

\begin{definition}[Input domains and excess]
We use \(\mathcal X_{\le k}=\{x:1\le |x|\le k\}\) and \(\mathcal X_k=\{x:|x|=k\}\), both on \([n]\). Unless stated otherwise the domain is \(\mathcal X_{\le k}\). For a prior \(\pi\) on the specified domain, the excess information is \(\Delta_\pi=I_\pi(X;T\mid Y)\) bits.
\end{definition}

\paragraph*{What the collector observes}
The collector follows the protocol and may use all of \(T\) for inference. We exclude timing and identifiers. Because \(S\) is independent of \(X\), LDP for the transcript is equivalent to the same bound on \(W_s\) for \(\mu\)-almost every state, as in public-coin protocols~\cite{shah,ppr,namResolution}. Indeed, integrate each address inequality over states. Conversely, any violation on a set of positive measure gives a transcript event violating LDP. There are finitely many input pairs and addresses.

Reweighting the public states independently of the input preserves LDP provided no mass is assigned to exceptional states where the conditional bound fails. Exact output and the bounds on \(\Delta_\pi\) rely on the prescribed distribution of states. We therefore exclude selective retries.

\paragraph*{Why privacy does not imply equivalence}
Preserving the privacy bound need not preserve guessing accuracy. Consider two equally likely inputs. Let their transcript distributions be \((6,3,2,1)/12\) and \((3,6,1,2)/12\). Suppose decoding merges the last two outcomes. The maximum likelihood ratio remains \(2\), but the merged outcome gives equal posterior probabilities. The optimal success probability is \(16/24\) with the transcript and \(15/24\) with the decoded observation.

Under equivalence, data processing in both directions gives \(I(X;T)=I(X;Y)\). Since \(Y=d(T)\), this means \(I(X;T\mid Y)=0\). Conversely, if the latter holds for one prior positive on all inputs, \(P_{T\mid Y}\) supplies the required map for every input.

\paragraph*{Historical parameters}
For the 128-bit example in Table~\ref{tab:intro-costs}, one of 32 cohorts determines the hashes~\cite[Sec.~5.4]{rappor}. We apply the Chrome 36 Bloom mapping~\cite{chromiumhash} to one string per report. Combining several strings in one filter can set more than two bits and falls outside the case \(k=2\) (Part M.1 of the supplement). The client retains each Bloom filter bit with probability \(1/4\) and otherwise replaces it with a fair coin. The permanent bit is one with probability \(3/8\) at an inactive position and \(5/8\) at an active one. An instantaneous response emits one with probability \(1/2\) for a permanent zero and \(3/4\) for a permanent one. For a single report, averaging over the permanent bit gives \(p=19/32\) and \(q=21/32\). We allow all \(128+\binom{128}{2}=8{,}256\) distinct inputs unless we specify a smaller dictionary. For repeated reports on an unchanged value, historical RAPPOR reuses the permanent bits~\cite{rappor,chromium}. Section~\ref{sec:repeat} distinguishes this case from independent randomization.

\begin{center}\small
\textit{Notation}\par\smallskip
\begin{tabular}{@{}ll@{}}
\toprule
\(n,k\) & Report length and maximum input size\\
\(p,q\) & Inactive and active bit probabilities\\
\(S,A,T,Y\) & State, address, transcript and report\\
\(M,b\) & Address count and fixed width in bits\\
\(Q\) & Report law with no marked positions\\
\(H,L\) & \(q/p,\ (1-q)/(1-p)\)\\
\(u,\ell\) & \(H^k,\ L^k\)\\
\(R_{n,k}\) & Binary Rao bound\\
\(\Delta_\pi\) & Excess for prior \(\pi\)\\
\(F_{n,M}(\mathcal X)\) & Minimum worst-prior excess on \(\mathcal X\)\\
\bottomrule
\end{tabular}
\end{center}

\section{Communication costs for the three guarantees}
\label{sec:communication}

The three costs depend on the same likelihood ratios. Let \(Q=\mathrm{Bern}(p)^{\otimes n}\), \(H=q/p\) and \(L=(1-q)/(1-p)\). For a singleton \(\{i\}\), the likelihood ratio relative to \(Q\) is \(v_i(y)=L+(H-L)y_i\). Then
\[
 P_x(y)=Q(y)v_x(y),\qquad v_x(y)=\prod_{i\in x}v_i(y).
\]
The ratio \(P_x(y)/Q(y)\) is at most \(H^k\). For privacy, the largest ratio \(P_x(y)/P_{x'}(y)\) is \((H/L)^k\) when \(n\ge2k\). Two disjoint \(k\)-sets attain it on a report with ones on the first set and zeros on the second. Thus \(\varepsilon_*=k\ln(H/L)\). We use natural logarithms for privacy and base-two logarithms for communication and information.

\subsection{Communication as the number of positions grows}

\begin{theorem}[Minimum communication for one report]
\label{thm:three-costs}
Fix \(0<p<q<1\) and let \(2\le k\le n/2\). Allow all nonempty inputs of size at most \(k\), with fresh input-independent public randomness. For fixed \(k\) as \(n\to\infty\),
\begin{align*}
 b_{\rm out}&=\Theta(1),\\
 b_{\rm priv}&=\log_2\log_2 n+O(1),\\
 b_{\rm eq}&=\Theta(\log n).
\end{align*}
If \(k\to\infty\) and \(k=o(n)\), then
\begin{align}
 M_{\rm out}&=(1+o(1))H^k,\label{eq:grow-out}\\
 M_{\rm priv}&=\Theta_{p,q}\big(H^k\ln(n/k)\big),\label{eq:grow-priv}\\
 b_{\rm eq}&=\Theta\big(k\log_2(n/k)\big).\label{eq:grow-eq}
\end{align}
\end{theorem}

For growing \(k=o(n)\), preserving the privacy bound costs \(b_{\rm priv}-b_{\rm out}=\log_2\ln(n/k)+O_{p,q}(1)\) additional bits. The proof turns on how each requirement restricts the choice of a row.

\paragraph*{Exact output for fixed \(k\)}
Let $\ell=L^k$ and $u=H^k$. The parties share a table of $M$ independent rows drawn from $Q$. For any event $E$ with $Q(E)=z$, the prescribed probability $P_x(E)$ is at most
$\min\{uz,1-\ell(1-z)\}$. The probability that at least one row lies in $E$ is $1-(1-z)^M$. Set $z_0=(1-\ell)/(u-\ell)$ and take $M$ large enough that $(1-z_0)^{M-1}\le\ell$. For $z\ge z_0$ this bounds the probability of missing $E$ by $\ell(1-z)$. For $0<z\le z_0$, the ratio $[1-(1-z)^M]/z$ is decreasing and is at least $u$ at $z_0$. Thus the probability that some row lies in $E$ is at least $P_x(E)$ for every input $x$.

These selection inequalities~\cite{artstein,mutualcover} are the cut constraints for a flow from tables to reports. Each table supplies its probability mass to reports it contains, and report $y$ demands $P_x(y)$. The flow gives an address distribution for each table and input. Zero bits cannot reproduce distinct output laws. The maximum-likelihood bound on the number of addresses is \(\sum_y\max_x P_x(y)\)~\cite{doolittle}. Its base-two logarithm is the maximal leakage for full input support~\cite{issaLeakage}. For general channels the minimum alphabet size can exceed this bound by an unbounded factor~\cite{cubitt}.

\paragraph*{How equality constrains the transcript}
\begin{lemma}[Rigidity]\label{lem:rigidity}
Suppose \(X\to T\to Y\) and the law of \(T\) satisfies the privacy bound with likelihood ratio \(R\). If \(P_x(y)=R P_{x'}(y)\), then
\[
 \Pr_x(T\in E,Y=y)=R\Pr_{x'}(T\in E,Y=y)
\]
for every measurable \(E\).
\end{lemma}
\begin{IEEEproof}
The nonnegative measure \(R P_{T\mid x'}-P_{T\mid x}\), weighted by the decoding probability of \(y\), has mass zero. It therefore vanishes on every event, including for a randomized decoder.
\end{IEEEproof}

\paragraph*{Lower bound under the original privacy constraint}
For a report \(y\) with at least \(k\) ones and \(k\) zeros, call a \(k\)-set \emph{high} if it selects only ones, and \emph{low} if it selects only zeros. These inputs give \(y\) probabilities \(uQ(y)\) and \(\ell Q(y)\). Lemma~\ref{lem:rigidity} gives a common measure \(\nu_y\) of mass \(Q(y)\) on the transcripts decoding to \(y\). There the high and low inputs induce \(u\nu_y\) and \(\ell\nu_y\), respectively.

Fix a state outside the common null set for the finitely many conditional inequalities. At most \((k-1)2^M\) coordinates have a column pattern occurring fewer than \(k\) times in the table. For every other coordinate \(i\), select \(k\) identical columns including \(i\). On every row with at least \(k\) ones and \(k\) zeros, this input is high if \(y_i=1\) and low otherwise. This choice is only for the proof. At almost every state the address probabilities sum to one simultaneously for all inputs, so we can choose a different input at each state in this argument.

Let $G$ denote the set of such reports and put $W=|Y|$. Sum the address probabilities for each chosen input, average over coordinates and restrict to $G$. The omitted coordinates reduce the average coefficient of $\nu_y$ by at most $u(k-1)2^M/n$. With $W\sim\mathrm{Bin}(n,p)$ under $Q$, this gives
\[
 1\ge \mathbb E_Q\!\left[\mathbf 1_G
       \left(\ell+(u-\ell)W/n\right)\right]
       -u(k-1)2^M/n .
\]
Strict convexity gives $pu+(1-p)\ell>1$, since $pH+(1-p)L=1$ and $k\ge2$. For fixed $k$, $Q(G)\to1$. Thus $2^M=\Omega(n)$, so $b_{\rm priv}\ge\log_2\log_2 n-O(1)$. The argument uses only inputs of size $k$.

For the upper bound, the construction in Section~\ref{sec:information} and Appendix~\ref{app:bank-concentration} uses \(M=O(\log n)\) rows. It corrects the address probabilities while keeping them in \([\ell/M,u/M]\).

\paragraph*{Simulating the transcript from the report}
Equivalence restricts the distribution of reports at each public state. If the report is \(y\), a simulator chooses the public state from a distribution independent of \(x\). Bayes' rule then gives nonnegative masses \(\nu_s(y)\) such that
\begin{equation}
 P(Y=y\mid S=s,x)=\nu_s(y)v_x(y),\qquad
 \mathbb E_S\nu_S(y)=Q(y).
 \label{eq:view-weights}
\end{equation}
For each input, the left side sums to one over the distinct reports at \(s\). Thus all the nonempty likelihood moments \(\sum_y\nu_s(y)v_x(y)\) equal one. Appendix~\ref{app:communication} gives the measure-theoretic form of this identity for general public randomness.

For \(t=\lfloor k/2\rfloor\), put
\begin{equation}
 R_{n,k}=
 \begin{cases}
  \sum_{j=0}^{t}\binom nj, & k=2t,\\
  2\sum_{j=0}^{t}\binom{n-1}j, & k=2t+1 .
 \end{cases}
 \label{eq:rao-size}
\end{equation}
Our lower bound and the perfect privacy decomposition of Rassouli and G{\"u}nd{\"u}z~\cite{perfect} give
\begin{equation}
 R_{n,k}\le M_{\rm eq}\le \sum_{r=1}^k\binom nr .
 \label{eq:eq-finite}
\end{equation}
For fixed \(k\) and \(p=1/2\), Appendix~\ref{app:communication} further shows \(b_{\rm eq}=t\log_2 n+O_k(1)\). The left side of~\eqref{eq:eq-finite} is the dimension count in the binary Rao bound for orthogonal arrays~\cite{rao} and the support bound for nondegenerate \(k\)-wise independent variables~\cite{abi86}. Take the Gram matrix of \(1\) and the \(v_I\) with \(1\le |I|\le t\) under \(\nu_s\). For odd \(k\), include also the products of degree \(t+1\) containing coordinate 1. Each report in the support contributes a rank-one term, so this matrix of order \(R_{n,k}\) has rank at most \(M\). Since \(|I\cup J|\le k\) and \(v_i^2=(H+L)v_i-HL\), every entry is determined up to the total mass \(\sum_y\nu_s(y)\), which can vary because the empty input is absent. Appendix~\ref{app:communication} proves that singular moment matrices can account for at most \(2k\) distinct Hamming weights. Since \(Q=\mathbb E_S\nu_S\) assigns positive mass to all \(n+1>2k\) weights, the moment matrix must have full rank with positive probability, so \(M\ge R_{n,k}\). The appendix also derives the upper bound directly from the same moment equations.

This proves the fixed-\(k\) order on \(\mathcal X_{\le k}\). On \(\mathcal X_k\) the lower moments are missing as well. For fixed \(p,q,k\), Corollary~\ref{cor:kset-rao} still gives \(M_{\rm eq}\ge(1-o(1))R_{n,k}\) on this smaller domain. For growing \(k=o(n)\), the inequalities \(\binom nt\ge(n/t)^t\) and \(\sum_{j=0}^k\binom nj\le(en/k)^k\) give~\eqref{eq:grow-eq}.

\paragraph*{Growing \(k\) at fixed \(p,q\)}
Let \(g=pH^2+(1-p)L^2\). Since \(g<H\), a second-moment estimate shows that \((1+o(1))H^k\) independent candidates suffice for exact output. For privacy, equality in the likelihood ratio bound limits the total mass of rows containing a common \(k\)-set. Appendix~\ref{app:growing} extracts rows of mass at least \(1/(4M)\), each retaining at least a \(p/8\) fraction of the remaining coordinates. Their intersection must contain fewer than \(k\) coordinates after \(\lfloor4M/H^k\rfloor+1\) selections, so
\[
 (np/4)(p/8)^{\lfloor4M/H^k\rfloor+1}< k .
\]
This yields the extra logarithmic factor. The construction in Appendix~\ref{app:growing} conditions on two empirical averages per input and transfers probability between pairs of addresses to restore the report law. This proves~\eqref{eq:grow-out}--\eqref{eq:grow-priv} and completes Theorem~\ref{thm:three-costs}.

\paragraph*{Why two marks matter}
For \(k=1\), each nonconstant report splits all inputs into high and low groups. Lemma~\ref{lem:rigidity} makes the transcript conditionally independent of the input on each such report. The two constant reports have exponentially small total probability, so their contribution to \(\Delta_\pi\) is at most that probability times \(\log_2 n\). For rational \(p=a/b\), independently shift each column of a \(b\)-row table with \(a\) ones per column by a uniform cyclic offset. Choosing a row \(y\) with probability \(v_i(y)/b\) for input \(i\) gives exact output, and conditioning on \(y\) cancels \(v_i(y)\). Thus \(b\) addresses suffice for equivalence.

\paragraph*{Relaxing the privacy bound}
\begin{corollary}\label{cor:slack}
Fix \(0<p<q<1\) and an integer \(k\ge2\). For each \(\eta>0\), a number of addresses depending only on \(p,q,k,\eta\) suffices for exact simulation on \(\mathcal X_{\le k}\) under pure \((\varepsilon_*+\eta)\)-LDP for all \(n\ge2k\). The same holds for \((\varepsilon_*,\delta)\)-LDP at every fixed \(0<\delta<1\).
\end{corollary}
Draw \(M\) independent rows from \(Q\). Put \(d=\ell\tanh(\eta/2)\), \(\alpha=\ell-d\) and \(\beta=u+d\), so \(\beta/\alpha\le e^{\varepsilon_*+\eta}\). Give each address mass \(\alpha/M\) and distribute the remainder by flow, with capacity \((\beta-\alpha)/M\) per address. For \(z=Q(E)\) and \(J\sim\mathrm{Bin}(M,z)\), the cut condition is
\[
 P_x(E)\le \alpha z+\mathbb E\min\{1-\alpha,(\beta-\alpha)J/M\}.
\]
The right side is concave with endpoints 0 and 1. It therefore suffices to dominate \(\min\{uz,1-\ell(1-z)\}\) at its corner \(z_0=(1-\ell)/(u-\ell)\). There, replacing \(J/M\) by \(z_0\) gives a margin \(d\min\{z_0,1-z_0\}\) and costs at most \((\beta-\alpha)/(2\sqrt M)\). Thus \(M=\lceil C\eta^{-2}\rceil\) suffices for small \(\eta\), uniformly in \(n\) (Part K.1). For the second assertion take \(\eta=-\ln(1-\delta)\). The extra cost in Theorem~\ref{thm:three-costs} thus depends on retaining the exact privacy limit.

\paragraph*{Growing \(k\) at fixed privacy budget}
In Theorem~\ref{thm:three-costs}, the privacy parameter grows linearly with \(k\). To hold it at \(\varepsilon>0\), fix \(p\) and set
\begin{equation}
 q_k=\frac{p e^{\varepsilon/k}}{1-p+p e^{\varepsilon/k}} .
 \label{eq:fixed-q}
\end{equation}
\begin{proposition}[Fixed privacy budget]\label{prop:budget}
For fixed \(p,\varepsilon\) as above and \(q=q_k\), on \(\mathcal X_{\le k}\) as \(k\to\infty\) with \(2k\le n\),
\[
 M_{\rm out}=\Theta(1),\qquad
 M_{\rm priv}=\Theta_{p,\varepsilon}(\ln(en/k)).
\]
For \(k=o(n)\), eventually \(M_{\rm out}=\lceil e^{(1-p)\varepsilon}\rceil\).
\end{proposition}
\begin{IEEEproof}[Proof outline]
Taylor expansion gives \(\ln H^k=(1-p)\varepsilon-p(1-p)\varepsilon^2/(2k)+O(k^{-2})\). Thus \(H^k\) approaches its limit from below, leaving enough slack in the selection inequality even at an integer limit. Concentration handles events away from the endpoints. When \(k=o(n)\), the maximum-likelihood bound tends to that limit. For privacy the repeated-column argument uses a fixed gap \(pH^k+(1-p)L^k-1\) in the limit, and the construction uses bounded likelihoods. Part H.1 of the supplement gives the count. The private construction is in H.3, with the choice of zero auxiliary rows justified at the end of H.4. Equation~\eqref{eq:eq-finite} still governs equivalence.
\end{IEEEproof}

\subsection{The 128-coordinate RAPPOR instance}

\begin{proposition}[Communication for one RAPPOR report]
\label{prop:three-bits}
For $n=128$, $p=19/32$, and $q=21/32$, on the domain of all one- and two-position inputs, free shared randomness gives \(b_{\rm out}=1\), \(b_{\rm priv}=3\) and \(8\le b_{\rm eq}\le12\). Here \(b_{\rm priv}\) requires exact output under the original privacy bound.
\end{proposition}

\paragraph*{Ruling out four addresses}
Let \(u=H^2,\ \ell=L^2\), and call a report regular if its Hamming weight \(w\) lies in \([2,n-2]\). Using Lemma~\ref{lem:rigidity}, fix a public state outside the null set and write \(C_i\subseteq[M]\) for the addresses whose rows have a one at coordinate \(i\). For regular reports we compare each coordinate's contribution to \(u\nu_y\) if \(y_i=1\) and \(\ell\nu_y\) otherwise. Every input contributes at least \(\ell\nu_y\) by comparison with a high input. If \(C_i\subseteq C_j\) for some \(j\ne i\), choose \(\{i,j\}\). This input attains \(u\nu_y\) wherever \(y_i=1\). Otherwise choose \(\{i\}\). These choices are fixed before summing over addresses.

At address \(a\), the coefficient can fall short only if \(C_i\) contains \(a\), is maximal under inclusion and occurs only once. The shortfall is at most \(u-\ell\). Removing \(a\) from these sets gives an antichain on \(M-1\) elements. By Sperner's theorem its size is at most \(B_M=\binom{M-1}{\lfloor(M-1)/2\rfloor}\)~\cite{sperner}. The target coefficient averaged over coordinates is \(\ell+(u-\ell)w/n\). The average shortfall is at most \((u-\ell)B_M/n\). Each chosen input's address probabilities sum to one. Integrating the comparison over regular reports, whose common measures have masses \(Q(y)\), gives the necessary inequality
\begin{equation}
 B_M\ge\frac{n}{u-\ell}
 \left(\mathbb E\!\left[\mathbf1_{\{2\le W\le n-2\}}
       \bigl(\ell+(u-\ell)W/n\bigr)\right]-1\right),
 \label{eq:antichain-finite}
\end{equation}
where \(W\sim\mathrm{Bin}(n,p)\). At the RAPPOR parameters in Proposition~\ref{prop:three-bits}, the right-hand side lies between \(4.0995\) and \(4.0996\) by exact rational evaluation. Part L.4 of the supplement lists the corresponding bounds up to \(n=65{,}536\). Four addresses give \(B_4=3\). Thus even a two-bit field with unlimited public randomness is insufficient.

\paragraph*{A protocol with eight addresses}
The protocol mixes 511 components, one per record in the certificate. Record \(s\) specifies a table with \(g_s\in\{7,8\}\) rows, a positive rational weight \(\lambda_s\) and a rule that tags exactly \(j_s\) rows for each input. Tagged rows have higher selection probability. Several records can refer to the same table. Put \(c_s=\ell+(u-\ell)j_s/g_s\). The parties draw \(s\) with probability \(\lambda_s c_s\) and apply a uniform permutation \(\pi\) to its 128 columns. For input \(x\) the client tags rows using the rule for \(\pi^{-1}x\) in the original table. Each tagged address has probability \(u/(g_s c_s)\) and each remaining address has probability \(\ell/(g_s c_s)\). The record probabilities sum to one, and ratios of address probabilities under any two inputs are at most \(u/\ell\). Thus the transcript satisfies the original privacy bound even though the collector knows the record and the permutation.

To verify exactness for an input of size \(r\), classify each row by its Hamming weight \(w\) and the number \(h\) of ones in the active positions. Uniform column permutation gives each output in a class the same probability, since a permutation within the active and inactive positions can carry any such output to any other. In the prescribed report the counts of ones in these two groups are independent. Hence the target class mass is
\begin{equation}
 b_{r,q}(h)\,b_{n-r,p}(w-h),\qquad
 b_{m,t}(j)=\Pr[\mathrm{Bin}(m,t)=j].
 \label{eq:finite-class-mass}
\end{equation}
The verifier uses rational arithmetic to check normalization for all \(511\cdot8{,}256=4{,}218{,}816\) combinations of records and inputs. Summing over records confirms~\eqref{eq:finite-class-mass} for all \(129(2+3)=645\) classes, including impossible classes of mass zero. Appendix~\ref{app:communication} describes the record format and accumulation rule. Since every table fits in eight addresses, this construction attains three bits.

In one component, two columns read \(1111100\) and \(1110110\) from top to bottom. When the input marks either column alone, the client tags the first four ones in that column. Row 5 has a one in both columns, so the report leaves the prior odds unchanged. Only the second input tags row 5. Observing the state and address 5 therefore multiplies the odds in its favor by \(u/\ell=e^{\varepsilon_*}\approx1.706\), the largest factor the privacy bound allows.

\paragraph*{Exact output with one bit}
If we require only exact output, the parties can share two independent draws $y_1,y_2$ from $Q$. The client selects $y_1$ with probability
\[
 \tfrac12\bigl[1+v_x(y_1)-v_x(y_2)\bigr].
\]
This lies in $[0,1]$ because $H^2-L^2<1$ here. By exchangeability the selected density at $y$ is $2\mathbb E_{Y_2}[(1+v_x(y)-v_x(Y_2))/2]=v_x(y)$.

This rule violates the original privacy bound. Choose disjoint pairs $x,x'$ and a table whose first row has ones on $x$ and zeros on $x'$, with the reverse pattern in the second row. Such tables occur with positive probability under $Q$. For the event consisting of these tables and address one, the ratio of probabilities under $x$ and $x'$ is $(1+u-\ell)/(1-u+\ell)\approx3.046$. The largest ratio for the report alone is $u/\ell\approx1.706$. The collector can distinguish which pair was active more confidently on this event even though the decoded vector has the correct law.

With reference law \(Q\), the sampling rule of Bassily and Smith~\cite{bassilySmith} accepts \(y\sim Q\) with probability \(v_x(y)/2\). It returns an exact report half the time and an erasure otherwise. We require a report every time. With a relaxed bound, a different one-bit rule always returns a report for \(\eta\ge\ln(11191/10647)\) (Part K.2 of the supplement).

\paragraph*{Eight to twelve bits for equivalent observations}
For \(k=2\), \eqref{eq:eq-finite} gives \(M_{\rm eq}\ge n+1\) independently of the probabilities. At \(n=128\) a seven-bit field is therefore insufficient.

For a twelve-bit construction, index candidate rows by $(U,V)$ with $U$ a five-bit word and $V\in\mathbb F_{128}$. At field point $i$ take the word $U\mathbin{\oplus}\mathrm{proj}_5(iV)$ for any surjective binary linear projection, then add an independent uniform public five-bit offset modulo two, bit by bit. Set the report bit to one if the resulting word represents an integer below $19$. Under a uniform choice of row and fixed offsets, the words at any two distinct points are independent and uniform because their difference is the projection of $(i-j)V$ and $U$ makes the first word independently uniform.

At fixed offsets, pairwise independence makes the average of $v_x$ across addresses one. Assign probability $v_x(y)/2^{12}$ to each address with row $y$. Since the offsets give each fixed row law $Q$, weighting by $v_x(y)$ yields $P_x$ and leaves the transcript conditionally independent of $x$ given $y$.

If a uniform row must yield 128 pairwise independent uniform five-bit words for each fixed public state, the table needs at least \(1+128(32-1)=3969\) rows. Indeed, the 31 centered orthogonal contrasts on each word are mutually orthogonal across words and orthogonal to the constant. This excludes eleven bits under the additional condition on the words. The minimum for equivalence alone remains open. How much can the transcript reveal beyond the report at intermediate widths?

\section{Excess information in the transcript}
\label{sec:information}

\subsection{The collector's decision problem}

The collector can compute \(Y\) from \(T\). For a prior \(\pi\), the chain rule therefore gives
\begin{equation}
  \Delta_\pi=I_\pi(X;T)-I_\pi(X;Y)
            =I_\pi(X;T\mid Y).
  \label{eq:excess-information}
\end{equation}
All information quantities and Kullback--Leibler (KL) divergences are in bits unless specified otherwise. Under logarithmic loss, the posterior minimizes expected loss~\cite{gneiting}. Thus \(\Delta_\pi\) is the reduction in minimum expected logarithmic loss when the collector sees \(T\) instead of \(Y\).

For a fixed prior this difference is also the objective in channel upgrading~\cite{ordentlichUpgrade}. There the constraint bounds the entire upgraded output alphabet. Here we limit the number of addresses per public state, even though the collector sees both the state and the address.

For any loss in \([0,1]\), write \(\mathcal R(O)\) for the minimum expected loss given \(O\). The collector can always decode \(Y\), and the change in optimal risk is bounded by the total variation between posteriors. Hence
\begin{align}
  0\le\mathcal R(Y)-\mathcal R(T)
  &\le \mathbb E_\pi\!\left[
    \operatorname{TV}\!\left(P_{X\mid T},P_{X\mid Y}\right)\right]
    \notag\\
  &\le \sqrt{\tfrac{\ln 2}{2}\,\Delta_\pi}.
  \label{eq:bayes-risk-gap}
\end{align}
The last step uses Pinsker's and Jensen's inequalities. For a list of two guesses, the loss is zero if the input is on the list and one otherwise~\cite{gain}. A tie for second place can give a gain of order \(\sqrt{\Delta_\pi}\) even at the original privacy bound (Part L.1 of the supplement).

To bound \(\Delta_\pi\) from above, let \(K(dt\mid y)\) be a simulator supported on transcripts decoding to \(y\), and write \(K P_x\) for its output law under \(Y\sim P_x\). The KL chain rule gives
\begin{align}
  U_\pi(K)
  &:=\mathbb E_{x\sim\pi}
       D_{\rm KL}\!\left(P_{T\mid X=x}\,\middle\|\,K P_x\right)
       \notag\\
  &=\Delta_\pi+D_{\rm KL}\!\left(P_T\,\middle\|\,K P_Y\right).
  \label{eq:simulation-decomposition}
\end{align}
We call the divergence inside the expectation the simulation divergence for input \(x\). Since \(T\) determines \(Y\) under both laws, adjoining \(Y\) leaves the divergence unchanged. At \(K=P_\pi(T\mid Y)\) the last term is zero. Allowing all simulators as in the weighted output deficiency of~\cite{banerjeeDeficiency} can only reduce the minimum.

\paragraph*{A common simulator for all inputs}
For any exact private protocol with a finite transcript alphabet,
\begin{equation}
 \sup_\pi\Delta_\pi=\min_K\max_x
 D_{\rm KL}(P_{T\mid x}\Vert K P_x),
 \label{eq:radius}
\end{equation}
where \(K\) must preserve the decoded report. Dropping that restriction gives a KL deficiency~\cite{raginskyDef} no larger than this radius. Equation~\eqref{eq:simulation-decomposition} gives the upper bound for any \(K\). Continuity on the finite simplex ensures attainment. Choose a maximizing prior \(\pi_*\) and hold \(K_*=P_{\pi_*}(T\mid Y)\) fixed as the prior varies. The last divergence in~\eqref{eq:simulation-decomposition} is \(O(t^2)\) along \((1-t)\pi_*+t\delta_x\), by Taylor expansion at two coincident laws. Privacy ensures common positive support after null transcripts are removed, even at boundary priors. Differentiating toward each point mass gives \(D_{\rm KL}(P_{T\mid x}\Vert K_*P_x)\le\Delta_{\pi_*}\).

Part L.1 extends the argument to continuous public randomness.

\paragraph*{Which leakage measure?}
Equivalent observations agree under every leakage measure monotone under postprocessing~\cite{mciverAbstract}. The converse can fail for a particular measure. On the 128-bit channel with full support on all singletons and pairs, the increase in maximal leakage under exact simulation and the original privacy bound is below \(1.2\times10^{-27}\) bits. Conditional maximal leakage given the report, in contrast, dominates \(\Delta_\pi\) for finite transcripts~\cite{issaLeakage}. Part L.2 explains how these comparisons depend on the input support.

\subsection{Minimax excess information}

The protocol must work for every prior. On a specified input domain \(\mathcal X\), define
\[
 F_{n,M}(\mathcal X)=\inf_{\mathcal C}\ \sup_{\pi\ {\rm on}\ \mathcal X}
                 \Delta_\pi(\mathcal C),
\]
where \(\mathcal C\) ranges over protocols with exact output, at most \(M\) addresses and the original privacy bound on the transcript. We omit \(\mathcal X\) when the statement applies to both domains or the domain is clear. For a fixed finite protocol, the inner supremum equals Wyner's secrecy capacity expression for the degraded channel \(X\to T\to Y\)~\cite{wyner}. Write \(\sigma^2=p(1-p)(H-L)^2\) for the variance of \(v_i\) under \(Q\).

\paragraph*{Attainment and symmetry}
If no protocol is feasible, \(F_{n,M}=+\infty\). Otherwise replace the public state \(S\) by the table \(D=(d(S,1),\ldots,d(S,M))\), padding unused addresses. This preserves decoding and privacy and cannot increase \(\Delta_\pi\). Conversely, whenever \(D\) is independent of \(X\), the parties can first draw \(D\) publicly and the client can then draw \(A\) given \(D,X\). The constraints are closed on a finite simplex, so continuity and compactness give a minimum. Section~\ref{sec:model} gives \(F_{n,M}=0\) exactly for \(M\ge M_{\rm eq}\), with the equivalence threshold taken on the same input domain.

For a finite protocol, \(\Delta_\pi=H(T\mid Y)-H(T\mid X,Y)\) is concave in \(\pi\) since the first term is concave and the second linear. For an input domain closed under coordinate permutations, apply a fresh uniform public permutation \(G\) to the input and undo it on the report. Exactness and channel symmetry make \(G\) independent of \((X,Y)\). Writing \(G\pi\) for the permuted prior,
\[
 \Delta_\pi(\mathcal C^{\rm sym})
 =\mathbb E_G\Delta_{G\pi}(\mathcal C)
 \le\Delta_{\mathbb E_G G\pi}(\mathcal C).
\]
Since \(\mathbb E_G G\pi\) is uniform conditional on input size, it suffices to consider such priors in the minimax problem. For \(k\)-sets this leaves just the uniform prior. For singletons and pairs we must still optimize the total mass on pairs. A fixed asymmetric protocol can have a different worst prior.

\begin{theorem}[Excess information with \(M\) addresses]
\label{thm:information-minimax}
Fix \(0<p<q<1\), an integer \(k\ge2\), and \(0<c<1\).
Let \(\mathcal X\) consist of all nonempty sets of at most \(k\) positions or just the sets of size \(k\).
For some \(C=C(p,q,k)\) and all sufficiently large \(n\),
\[
 F_{n,M}=\Theta(1/M),\qquad
 C\ln n\le M\le c R_{n,k},
\]
where \(R_{n,k}\) is given by~\eqref{eq:rao-size}. The implicit constants may depend on \(p,q,k,c\).
The uniform prior on \(k\)-sets gives the \(\Omega(1/M)\) lower bound for every exact protocol, even without privacy.

For \(k=2\), put \(A_*=\sigma^4/[4q(1-q)\ln2]\).
For sufficiently large \(n\) and \(M\ge C'\ln n\),
\[
 \boxed{\displaystyle F_{n,M}=\frac{A_*}{M}
       +O_{p,q}(M^{-2}+n^{-1}).}
\]
The lower bound for this expansion uses the uniform pair prior and the privacy constraint. A single protocol gives an upper bound \(A_*/M+O_{p,q}(M^{-2})\) for all priors. Thus \(A_*\) is the leading constant when \(M=o(n)\).
\end{theorem}

In the range \(C\ln n\le M\le cR_{n,k}\), the optimal excess with a \(b\)-bit address is of order \(2^{-b}\). The upper endpoint is a fixed fraction of the dimension in the Rao bound, with \(R_{n,2}=n+1\) and \(R_{n,3}=2n\).

On the full domain this gives \(\Theta(1/\ln n)\) excess at \(b_{\rm priv}+d\) bits for any sufficiently large fixed integer \(d\). Indeed \(M_{\rm priv}\le 2^{b_{\rm priv}}<2M_{\rm priv}\) and \(M_{\rm priv}=\Theta(\ln n)\). Choose \(d\) so \(2^{b_{\rm priv}+d}\ge C\ln n\) eventually. The result need not cover \(d=0\).

\paragraph*{From excess information to moment errors}
Let \(\pi\) be uniform on any nonempty collection of inputs. For a lower bound, simulate the public state from \(P_{S\mid Y}\). The divergence of \(P_{X,Y,S}\) from \(P_{X,Y}P_{S\mid Y}\) is \(I(X;S\mid Y)\le\Delta_\pi\). In the protocol the law of \((X,S)\) is \(\pi\otimes P_S\). Write \(Z=\sum_x\pi_xv_x\) and \(\nu_s(y)=P(Y=y\mid S=s)/Z(y)\). The density of the simulated law of \((X,S)\) relative to \(\pi\otimes P_S\) is
\[
 1+r_x(s)=\sum_y\nu_s(y)v_x(y).
\]
Indeed \(P_Y=QZ\), so the simulation averages \(P_{X\mid Y}\) over reports at \(s\). The residual \(r_x(s)\) measures the error in the moment identity obtained by summing~\eqref{eq:view-weights} over \(y\). The density averages to one over \(x\) and is at most \(R=(H/L)^k\). Discarding \(Y\) gives
\begin{equation}
 \Delta_\pi\ge \frac{\psi(R)}{\ln 2}\mathbb E_{X,S}r_X(S)^2 ,
 \label{eq:information-kl-lower}
\end{equation}
where \(\psi(t)=(t-1-\ln t)/(t-1)^2\) with \(\psi(1)=1/2\) by continuity. This follows by adding the zero-mean \(r_X(S)\) to the negative natural log of the density and using that \(\psi(t)=\int_0^1 a/[1+a(t-1)]\,da\) decreases on \(t>0\). At fixed \(p,q\), the factor \(\psi(R)\) is of order \((L/H)^k\), which weakens this bound when \(k\) grows.

\paragraph*{Rank and moment errors}
Under the uniform prior on \(k\)-sets, \eqref{eq:information-kl-lower} controls only moments indexed by sets of size \(k\). To bound lower-order moments, sample one coordinate from each of \(k\) random disjoint blocks. Centering in some blocks and averaging in the others bounds the mean square errors in the entries of a Gram matrix of dimension \(R_{n,k}\). Write \(N=R_{n,k}\). At each state the Gram matrix \(\mathbf G\) has rank at most \(M\). With the scaling of Appendix~\ref{app:wide}, \(\mathbb E\operatorname{tr}\mathbf G=N\sigma^{2t}\), where \(t=\lfloor k/2\rfloor\). Cauchy--Schwarz on the nonzero eigenvalues and Jensen's inequality give
\[
 N^{-2}\mathbb E\min_a\|\mathbf G-a\,\mathrm{Id}\|_F^2
 \ge \sigma^{4t}(1/M-1/N).
\]
For \(M\le cN\), the right side is at least \((1-c)\sigma^{4t}/M\). Appendix~\ref{app:wide} bounds the left side by \(O(\mathbb E r_X(S)^2)+o(1/M)\), so~\eqref{eq:information-kl-lower} gives the claimed lower bound.

For \(k=2\), compare the posteriors given \(Y\) and \((S,Y)\) under the uniform pair prior. On a regular report, Lemma~\ref{lem:rigidity} fixes the relative odds among pairs selecting equal bits. Averaging the test in Appendix~\ref{app:sharp} over these pairs with weights from the first posterior preserves its mean under both. Only pairs selecting unequal bits contribute to the leading term of its second moment. Their probability \(2q(1-q)\) enters the denominator of \(A_*\). When \(M\) is proportional to \(n\), the remainder can be as large as the leading term. We therefore derive separate bounds for 128 positions.

\begin{proposition}[Finite bounds under transcript privacy]
\label{prop:finite-private}
Fix \(n=128,\ k=2,\ p=19/32,\ q=21/32\). On either domain of Theorem~\ref{thm:information-minimax}, every exact protocol with at most \(M\) addresses and transcript privacy parameter at most \(\varepsilon_*\) satisfies the following lower bound for the uniform prior \(\pi\) on pairs. The third column gives achievable upper bounds on the minimax excess. The last column is an asymptotic benchmark, rounded to two decimals.
\[
\begin{array}{r@{\quad}r@{\quad}r@{\quad}r}
 M & 10^6\Delta_\pi\ge & 10^6F_{128,M}\le & 10^6 A_*/M\\ \hline
 8  &37.199380 &27560.14 &52.41\\
 16 &17.619854 &27560.14 &26.21\\
 32 & 7.99388  &9.43075 &13.10\\
 64 & 1.424857 &9.43075 &6.55
\end{array}
\]
The upper bound at \(M=8\) uses the specific certificate in Proposition~\ref{prop:three-bits} (Part L.3). Leaving addresses unused gives the upper bounds at 16 and 64. A single protocol at \(M=32\) serves both domains and satisfies \(10^6\sup_\pi\Delta_\pi\le9.43075\). Thus its worst-case excess is less than \(1.18\) times the minimum on each domain.

On the domain of singletons and pairs, let \(D(S)\) be the difference between the largest and smallest Hamming weights of reports attainable with positive probability at state \(S\). At \(M=32\), every exact private protocol on this domain with \(10^6\sup_\pi\Delta_\pi\le9.43075\) satisfies
\[
 \Pr\{D(S)\ge1\}>0.5490,\qquad \Pr\{D(S)\ge12\}>0.00221 .
\]
If \(D(S)\le11\) almost surely, every exact private protocol with 32 addresses on this domain has worst-prior excess above \(10.0962\,\mu\mathrm{bit}\) per report.
\end{proposition}

\paragraph*{Outline of the finite bounds}
At \(M=32\), the finite bounds place the optimum between \(0.61\) and \(0.72\) times the benchmark \(A_*/M\). Here \(M/n=1/4\), and the rank correction in~\eqref{eq:wide-final} has a different coefficient.

The uniform prior on pairs gives a lower bound on the worst case on either domain. At five bits we compare the posteriors given the transcript and the report. Dividing the transcript law by the mean pair likelihood restores the report law \(Q\). Three tests based on inner products of centered columns cover overlapping ranges of the state statistics. For the central test (Part B.5), retaining all entries of the third-moment tensor with at least two equal address indices sharpens the bound. Part B.7 combines the tests into a bound depending only on the row weight. Under the new law this weight is \(\mathrm{Bin}(128,19/32)\) after averaging over states, though it need not be binomial within a state. The 129-term sum, corrected for weights \(0,1,127,128\), exceeds \(7.99388\) in microbits. With the same upper bound, the simpler test in Part D gives a lower bound of \(6.704349\,\mu\mathrm{bit}\) and certifies a factor of \(1.41\). Part D also gives the lower bounds for \(M=8,16,64\). Part B.6 verifies polynomial inequalities on 1,482 rectangles using rational arithmetic. Part L.6 describes the additional checks in Lean~4.

For the upper bound, draw one of 136 tables and permute its columns uniformly. Transfers between rows preserve normalization and match the class masses in~\eqref{eq:finite-class-mass}. For each row, the selection probabilities over inputs lie in a common positive multiple of \([L^2,H^2]\), proving privacy. To bound the excess, Part C uses one reference scale per row for both input sizes. Averaging over permutations then makes the bound depend only on the input size. Let \(D_1,D_2\) be the resulting bounds in nats. If the prior assigns mass \(t\) to pairs, then
\[
 (\ln 2)\Delta_\pi\le (1-t)D_1+tD_2\le\max(D_1,D_2).
\]
The larger bound converts to at most \(9.43075\,\mu\mathrm{bit}\) per report.

On the full domain, suppose each state determined the report weight. The weight would then be independent of input size, yet its conditional mean is \(np+|x|(q-p)\). Part J combines the lower bound for pairs with a bound on the information about input size revealed beyond the report to quantify how often the weight must vary within a state.

\subsection{A construction with balanced columns}
To see how the upper bound behaves for growing \(n\), return to Theorem~\ref{thm:information-minimax}. Appendix~\ref{app:private-table} gives \(O(1/M)\) for fixed \(k\). Controlling the number of ones in each column gives the sharper constant \(A_*\) for pairs. A \emph{mask} is a binary column of length \(M\), with a one at each address that reports a one in that coordinate. For each column, draw two uniform masks with \(\lfloor Mp\rfloor\) and \(\lceil Mp\rceil\) ones. Draw all masks independently and retain the collection if it passes the frequency test below. In each column independently, use the second mask with probability \(\theta=Mp-\lfloor Mp\rfloor\) and the first otherwise. Apply an independent uniform cyclic shift to each selected mask. Each report uses a fresh public collection, choices and shifts.

For an input \(x\) of size \(r\), let \(h_z\) be the fraction of addresses with pattern \(z\in\{0,1\}^r\) on the active positions. Its reference probability and likelihood ratio are \(t_z=p^{|z|}(1-p)^{r-|z|}\) and \(w_z=H^{|z|}L^{r-|z|}\). Require \(|h_z-t_z|\) to be uniformly small for all inputs, patterns, mask choices and shifts.

To define the address law, let \(\mathcal Z_r\) contain all patterns when
\(r<k\), and all patterns except \(0^k,1^k\) when \(r=k\). Set
\(b_r=\sum_{z\in\mathcal Z_r}t_zw_z\) and
\(\alpha_z=t_zw_z/b_r\) on \(\mathcal Z_r\), with zero weight elsewhere.
The client assigns probability \(w'_z/M\) to each address of
pattern \(z\), where
\begin{equation}
  e=1-\sum_z h_z w_z,\qquad w'_z=w_z+\alpha_z e/h_z .
  \label{eq:address-correction}
\end{equation}
The correction adds \(\alpha_z e\) to the total mass of pattern \(z\), restoring normalization in each state. For \(r=k\) the weights of \(0^k\) and \(1^k\) remain unchanged. Every pattern subject to correction has \(w_z\) strictly inside \([L^k,H^k]\). For
sufficiently small frequency deviations, \(h_z\ge t_z/2\) and all
\(w'_z\in[L^k,H^k]\). This gives the original privacy bound, tight by exactness and the disjoint inputs of Section~\ref{sec:communication}.

At any fixed address, the independent shifts and weight choices give independent
\(\operatorname{Bern}(p)\) bits conditional on the retained masks. Hence
\(\mathbb E[h_z\mid\text{masks}]=t_z\) and
\(\mathbb E[e\mid\text{masks}]=0\). Equation~\eqref{eq:address-correction}
then gives the prescribed probability \(t_z w_z\) for each active pattern.
The address selection uses only the active columns, so the other bits
retain their independent reference law even at the selected address.
This proves exactness of the full vector.

To bound the excess, let \(\mu\) be the joint law of the public state and an independent uniform address. Under \(\mu\) the report has law \(Q\). The simulator \(K=\mu(T\mid Y)\) maps a report drawn from \(P_x\) to a transcript with density \(w_z\) relative to \(\mu\). The actual protocol
has density \(w'_z\). Fix \(p,q,k\), let \(g=1+\sigma^2,\ r=|x|\), and take \(M\ge C_{p,q,k}\ln n\) for sufficiently large \(C_{p,q,k}\).
Appendix~\ref{app:bank-concentration} shows that
\begin{align}
 D_{\rm KL}(P_{T\mid x}\|K P_x)
 &=\frac{g^r-1-r\sigma^2}{2b_r\ln2}\frac{1}{M}
      +O(M^{-3/2}) .
 \label{eq:bank-leading}
\end{align}
Here \(g^r-1=\chi^2(P_x\Vert Q)\). The subtraction of \(r\sigma^2\) comes from fixing each column's weight up to rounding. The coefficient is largest at \(r=k\) since \(g^{r+1}-g^r-\sigma^2=\sigma^2(g^r-1)>0\) for \(r\ge1\) and \(b_r=1\) for \(r<k\).
For \(k=2\), the coefficient vanishes for singletons. For pairs, only the patterns \(01\) and \(10\) absorb the correction, so \(b_2=2q(1-q)\). Together with \(g^2-1-2\sigma^2=\sigma^4\), this gives the same \(A_*\) as in the lower bound. Appendix~\ref{app:sharp} improves the error to \(O(M^{-2})\) using the signed third moment of the overlap.

\paragraph*{When balanced columns attain the leading constant}
Let \(A_k^{\rm bal}\) denote the coefficient of \(1/M\) in~\eqref{eq:bank-leading} at \(r=k\). Fix \(p,q,k\) and take \(C_{p,q,k}\ln n\le M=o(n)\) with \(C_{p,q,k}\) sufficiently large. On both domains, \(MF_{n,M}\to A_k^{\rm bal}\) if
\[
 q^k(1-a^2)^{k-2}\ge 2a^2/3,\qquad a=1-L .
\]
At \(p=19/32,\ q=21/32\), this holds for \(2\le k\le9\). For every fixed \(k\ge10\) at these probabilities, put \(R'=MF_{n,M}/A_k^{\rm bal}\). Then
\[
 0.99215\le\liminf R'\le\limsup R'<1.
\]
Theorem I.1 gives a less restrictive condition in (I.3). For \(k\ge10\), Theorem I.2 uses simultaneous privacy constraints for the lower bound and Walsh characters for the construction. For a fixed input with at least two marks, the active character indices are linearly dependent with probability \(\Theta(1/M)\). The quadratic approximation can overestimate the divergence on this event (Part I.3). Whether \(R'\) converges for \(k\ge10\) remains open.

\subsection{Excess information as the number of marks grows}
\label{sec:grow-comparison}
Increasing \(k\) at fixed \(p,q\) raises the privacy budget. Holding that budget fixed instead makes \(q_k-p\) shrink as \(1/k\).

\begin{theorem}[Fixed channel and fixed privacy budget]
\label{thm:growing-excess}
Let \(k\to\infty\) with \(2k\le n\), on either domain of Theorem~\ref{thm:information-minimax}. Each case uses a sufficiently large constant \(C\) depending only on the fixed parameters.

\emph{Fixed channel.} Fix \(0<p<q<1\), let \(k=o(n)\), and put \(g=1+\sigma^2\). For every fixed \(b>0\),
\[
 F_{n,M}=\Theta_{p,q,b}(g^k/M)
\]
whenever \(CH^k\ln(en/k)\le M\le n^b\).

\emph{Fixed total privacy budget.} Fix \(0<p<1,\ \varepsilon>0\) and use \(q_k\) in~\eqref{eq:fixed-q}. Let \(M\to\infty,\ M=o(n)\) and \(M\ge C\ln(en/k)\). If \(p\) is rational or \(M/\ln k\to\infty\), then
\[
 F_{n,M}\sim
 \frac{p^2(1-p)^2\varepsilon^4}{4\ln 2}
 \frac{(1-k/n)^2}{k^2 M}.
\]
\end{theorem}

\paragraph*{Proof outline}
At fixed \(p,q\), taking logs of \(CH^k\ln(en/k)\le n^b\) gives \(k=O(\ln n)\). Appendix~\ref{app:private-table} gives the upper bound. For the lower bound, applying~\eqref{eq:information-kl-lower} directly would lose an exponential factor. Instead, reveal a uniform \(k\)-set one position at a time. During the first \(k-d\) draws stop if the conditional density exceeds two. Either the stopped paths already give the lower bound or a finite difference over the last \(d\) positions controls the second moment on the remaining paths. For fixed even \(d>2b\), the off-diagonal terms in the second moment of the signed average contribute at least \(-O((d/n)^{d/2})\). This loss is \(o(1/M)\) throughout \(M\le n^b\) (Theorem G.1). Under the same assumption \(k=o(n)\), Part G of the supplement proves the weaker limit \(\ln(MF_{n,M})/k\to\ln g\) if \(M\ge CH^k\ln(en/k)\) and \(\ln M=o(k\ln(n/k))\).

At fixed privacy budget, we project the error onto quadratic functions of the input. The matching construction starts with rows of law \(\mathrm{Bern}(p_0)^{\otimes n}\) for \(p_0=p+(k/n)(q_k-p)\). We use dependence between rows to balance the weighted column sums. As in the derivation of~\eqref{eq:bank-leading}, the linear term in the normalization error is then negligible in mean square. At this reference the largest sum of squared deviations of the bit probabilities is \(k(1-k/n)(q_k-p)^2=O(1/k)\). For \(k\)-sets the leading contribution to the variance comes from pairs of coordinates and scales as the square of this sum divided by \(M\) (Part H.3). Changing the reference multiplies all input likelihoods at a given address by the same factor, which cancels in the privacy comparison. Write \(A_k=\binom{k}{2}\sigma^4/(2\ln 2)\). In the range of the second assertion, dividing the bounds in (H.1) and (H.5) by \(A_k/M\) gives
\[
 (1-k/n)^2(1-M/n)-o(1)
 \quad\text{and}\quad (1-k/n)^2+o(1),
\]
respectively. Here the construction uses \(2m\sim M\) main rows, and \((1-k/n)^2\) ranges from \(1/4\) at \(n=2k\) to a limit of one for sparse inputs. Since \(M=o(n)\), the bounds agree to first order. In both parts of the theorem the lower bound holds under the uniform prior on \(k\)-sets even without privacy.

Rounding the column weights explains the arithmetic condition. For \(n=2k\) and a sufficiently large \emph{fixed} \(M\) depending on \(p,\varepsilon\), the order at fixed privacy budget is \(k^{-2}\) for rational \(p\) and \(k^{-1}\) for irrational \(p\) (Theorem H.1 and Part H.4). At \(p=\sqrt2-1\), \(n=2k\) and \(M=\lceil\sqrt{\ln k}\rceil\), Part H.4 rules out the \(1/(k^2M)\) rate even though \(M\) grows. The precise growth threshold for general irrational probabilities remains open.

The next section compares the reduction in logarithmic loss with the gain in guessing accuracy under the same prior.

\section{A 128-bit case study}
\label{sec:evaluation}
We compare three tables for the 128-bit channel, first with fixed column labels and then with random relabeling. All use five-bit addresses. This lets us vary the information available to the collector while keeping the decoded report distribution fixed. The protocol that gives the upper bound in Proposition~\ref{prop:finite-private} instead draws one of 136 tables.

\subsection{Three tables with fixed column labels}
\label{sec:tables}
The reference table consists of the first 128 columns of a 1,024-column table (Part M.1). All three tables have 32 rows and 128 columns, each with 19 ones. For every report, shift each column independently by a uniform cyclic offset. For singleton \(i\), select row \(y\) with probability \(v_i(y)/32\). For a marked pair, let \(J\) count the rows in which both shifted columns equal one and put \(z=J/32\). Assign weight \(H^2\) to rows with two ones and \(L^2\) to rows with two zeros. This excludes \(J=19\), since identical columns leave no mixed rows and \(19H^2+13L^2>32\). Give each mixed row weight
\[
 c_J=\frac{1-zH^2-(1-2p+z)L^2}{2(p-z)} .
\]
Divide all weights by 32 to obtain selection probabilities. The shifts give probabilities \(p^2H^2=q^2\) and \((1-p)^2L^2=(1-q)^2\) for the two equal patterns. The mixed patterns split the remaining mass equally, and selection ignores all other columns. Only for unequal bits can the likelihood relative to uniform addressing depend on the shifts beyond what the report reveals. For \(6\le J\le18\), the condition \(L^2\le c_J\le H^2\) holds exactly when \(J\le17\). Over all \(260{,}096\) combinations of pairs and relative shifts, the maximum \(J\) is 17 for the reference table and 16 for each of the two optimized tables.

\begin{table*}[ht]
\caption{Fixed column assignments and the 136-table protocol. Excess is in \(\mu\mathrm{bit}\) per report on all 8,256 inputs. For the ten domains, gain counts the additional reports per million for which the two guesses include the true domain, relative to the native report alone. A dash denotes an unevaluated entry.}
\label{tab:banks}\centering\small
\begin{tabular}{@{}lrrr@{}}
\toprule
Design & Uniform excess & Worst excess & Gain\\
\midrule
Reference & $[14.971,14.973]$ & $[37.217,38.662]$ & 1.320\\
Mean only & $[14.460,14.462]$ & $[69.213,76.522]$ & 0.477\\
Penalized & $[14.598,14.600]$ & $[23.204,23.384]$ & 0.657\\
136 tables & --- & $\le9.43075$ & ---\\
\bottomrule
\end{tabular}
\end{table*}

Starting from the reference table, we use two heuristic searches. One targets the mean simulation divergence over pairs (mean only). The other also penalizes large divergences for individual pairs (penalized). The mean-only table reduces excess under the uniform prior on all inputs but increases it under the worst prior (Table~\ref{tab:banks}). Parts F and M give the bounds and search procedures, including results for the uniform prior on pairs alone.

\subsection{Guessing a domain from one report}
\label{sec:domains}
Our illustrative prior uses ten named hosts among the top twenty traffic sources in the US General Services Administration's 30-day aggregate of November 29, 2026~\cite{dap}. We normalized their session counts, which account for \(4.13\%\) of the total across the twenty sources. These counts do not estimate homepage frequencies. We shortened six host names before hashing. This preserves their counts but can change which names collide (Part M.1). We generate synthetic reports using the Chrome 36 mapping~\cite{chromiumhash} and 32 equiprobable public cohorts. We use no individual records.

Within each cohort the transcript depends on the domain only through its marked positions. Thus \(\Delta_\pi\) for the induced prior on marked sets is also the reduction in minimum expected logarithmic loss for the domain. The collector names the two domains with largest posterior probabilities. The prior alone gives \(58.0895\%\) accuracy and the native report gives \(58.9049\%\). The leading domain cannot change because its prior odds against the runner-up exceed \(e^{\varepsilon_*}\). The same odds bound leaves just four candidates for second place, whereas all ten domains enter the logarithmic loss (Parts F.3 and F.4).

\subsection{Public relabeling at equal cost}
\label{sec:relabel}
Fix an ordering of the 128 column labels and divide it into four blocks of 32. After the prior is fixed, draw a public integer \(r\) uniformly from 0 through 31. Within each block, replace the zero-based position \(j\) by the bitwise exclusive-or (XOR) \(j\mathbin{\oplus}r\) or by the cyclic shift \((j+r)\bmod32\). Use the same \(r\) in all four blocks. Undo the permutation after decoding. A single fixed permutation only renames inputs and preserves the maximum over priors. Randomizing after the prior is fixed can reduce that maximum because the same prior must apply to every permutation. The two designs use different orderings, so the comparison does not isolate the effect of the rule.

\begin{table*}[t]
\caption{Public relabeling with 32 choices and 640 setup bits. Excess is in \(\mu\mathrm{bit}\) per report. The last two columns use the same ten-domain prior and average over cohorts. Gain is defined as in Table~\ref{tab:banks}.}
\label{tab:selector}\centering\small
\begin{tabular}{@{}llrrr@{}}
\toprule
Table & Rule & Worst excess & Ten-domain excess & Gain\\
\midrule
Reference & XOR & $[17.5387,17.6893]$ & $[11.2097,11.2101]$ & 0.980591\\
 & Cyclic & $[15.8026,15.8200]$ & $[11.2528,11.2531]$ & 0.953927\\
Mean only & XOR & $[15.6806,15.7221]$ & $[10.8473,10.8477]$ & 0.578166\\
 & Cyclic & $[15.4419,15.4731]$ & $[10.8299,10.8303]$ & 0.547803\\
Penalized & XOR & $[16.5377,16.6782]$ & $[10.9369,10.9373]$ & 0.579064\\
 & Cyclic & $[15.2680,15.2878]$ & $[10.9884,10.9887]$ & 0.608515\\
\bottomrule
\end{tabular}
\end{table*}

For each cohort and permutation we computed accuracy exactly and bounded the excess by a moment expansion with an explicit remainder (Parts F.3 and F.4). Both rules lower the worst excess for each table. Part M.2 gives all twelve designs. On the reference table, the XOR design yields about \(0.0267\) more top-two successes per million reports than the cyclic design. Under the same ten-domain prior, the cyclic design has lower minimum expected logarithmic loss (Table~\ref{tab:selector}). Since postprocessing cannot improve either optimum, neither experiment can simulate the other. On the penalized table the two criteria agree on average but disagree within 13 of 32 cohorts. For the penalized XOR design, \eqref{eq:bayes-risk-gap} bounds the gain by \(1{,}947\) successes per million reports. The exact calculation gives \(0.579\) per million (Part L.4).

\subsection{Repeated reports}
\label{sec:repeat}
In our model the domain and the public cohort stay fixed throughout a sequence. Fresh independent randomization preserves the law of each report but discards the dependence induced by a stored permanent response \(Z\)~\cite{rappor}. Table~\ref{tab:time} separates the effect of observing the independent transcripts from that of revealing \(Z\) early. Revealing \(Z\) at the outset lets the collector generate the entire native sequence. This disclosure has privacy parameter \(4\ln(5/3)\). For \(m\) independent reports, composition and decoding give the same tight bound \(m\varepsilon_*\) for reports and transcripts. The privacy parameters in the memoized row apply before disclosure of \(Z\). For eight independent reports, the estimated gain from the transcript is \(0.00245\) percentage points, with a pointwise \(95\%\) interval of \([0.002415,0.002480]\) (Part M.3).

\begin{table*}[t]
\caption{Top-two accuracy (\%) and gains (percentage points) for repeated reports. Each gain is measured relative to the preceding native row. The independent design uses the fixed penalized table. Its accuracy and gain after the first report are Monte Carlo estimates. The memoized rows are exact up to rounding. Sequence privacy is evaluated over all 8,256 inputs (Part M.4).}
\label{tab:time}\centering\small
\begin{tabular}{@{}lrrrrrr@{}}
\toprule
Reports & 1 & 2 & 4 & 8 & 16 & 32\\\midrule
Native, independent & 58.9049 & 59.35 & 60.11 & 61.55 & 64.32 & 69.51\\
Gain from transcript & 0.0000657 & 0.000361 & 0.00112 & 0.00245 & 0.00495 & 0.00914\\
Native, memoized & 58.9049 & 59.3107 & 59.9298 & 60.8261 & 61.9473 & 63.0787\\
Gain from revealing \(Z\) & 5.2264 & 4.8206 & 4.2016 & 3.3052 & 2.1841 & 1.0526\\
Sequence \(\varepsilon\), independent & 0.534 & 1.069 & 2.137 & 4.274 & 8.548 & 17.10\\
Sequence \(\varepsilon\), memoized & 0.534 & 0.990 & 1.574 & 1.955 & 2.040 & 2.043\\
\bottomrule
\end{tabular}
\end{table*}

Reusing the same shifted table limits the output to 32 reports, so a repeat is certain by the 33rd transmission (Part M.5). Collisions alone do not measure how well the collector can link reports to a user~\cite{naor,loloha}.

\subsection{The cost of communicating the public state}
\label{sec:total-cost}
The five bits specify only the reply. To describe the public state for a fixed table, the collector can send the relative column shifts in \(127\cdot5=635\) bits. The common shift can be absorbed into the address. This costs \(635+5=640\) bits including the reply. With 32 choices of relabeling, setup alone takes 640 bits (Table~\ref{tab:selector}), for a total of 645. The 136-table protocol uses an 8-bit label, a 717-bit permutation rank and a five-bit reply, totaling 730 bits.

To determine how much of this cost is unavoidable, consider any protocol without shared randomness in which the collector sends \(d_0\) input-independent bits \(U\) and the client replies with \(b\) bits \(A\). Both may use independent private coins. The client learns about the collector's coins only through \(U\), so \(X\to Z\to Y\) for \(Z=(U,A)\). We count only exchanged bits.

\begin{proposition}[Joint cost of setup and reply]\label{prop:setup}
For the full domain in Theorem~\ref{thm:three-costs}, write \(D_k=\sum_{r=1}^k\binom nr\), \(V_{n,k-1}=\sum_{j=0}^{k-1}\binom nj\). The minimum of \(d_0+b\) is \(\lceil\log_2 D_k\rceil\) for output alone and \(n\) for equivalence. Under exact output and the original LDP bound,
\[
 2^{d_0+b} V_{n,k-1}\ge 2^n-2V_{n,k-1} .
\]
For \(n=128,\ k=2\), the refined count gives \(d_0+b\ge124\) under this privacy requirement.
\end{proposition}
\begin{IEEEproof}
Factoring through \(Z\) bounds the channel rank by \(2^{d_0+b}\). Dividing each column by \(Q(y)\) gives rows \(v_x\) with distinct leading multilinear monomials of nonzero coefficient. Descending by degree yields rank \(D_k\). Sending \(x\) and sampling at the decoder attains the first bound.

Call \(y\) regular if it has at least \(k\) ones and \(k\) zeros. Comparing any \(k\)-set of its ones with any \(k\)-set of its zeros attains \(R=(H/L)^k\). Since \(Z\) inherits LDP, Lemma~\ref{lem:rigidity} forces equality at every used \(z\) producing \(y\). Suppose \(z\) also produces a regular \(y'\). Let \(x_+\) be a \(k\)-set of ones in \(y'\) and \(x_-\) a \(k\)-set of zeros in \(y\). If a \(k\)-set \(x\) consists of ones in \(y\) and zeros in \(y'\), then \(P(z\mid x_+)=R P(z\mid x)=R^2P(z\mid x_-)\), contradicting LDP. Thus both directed differences have size at most \(k-1\). By Kleitman's diameter theorem~\cite{kleitman}, each \(z\) covers at most \(V_{n,k-1}\) regular outputs since their Hamming diameter is at most \(2(k-1)\). Together they cover \(2^n-2V_{n,k-1}\).

Equivalence also gives \(X\to Y\to Z\). Under a full-support prior, outputs \(y,y'\) possible at one \(z\) have identical posteriors. Proportional likelihood columns give \(v_x(y)/v_x(y')=c>0\) for all \(x\). Singletons and pairs imply \(c^2=c\), hence \(c=1\) and \(y=y'\). Thus \(2^{d_0+b}\ge2^n\), attained by sending \(Y\).

For \(n=128,\ k=2\), if an exchange produces a regular report of weight \(w\) with positive probability, it allows at most \(66+|w-64|\) regular reports. All but at most \(2^{d_0+b}\) regular reports occur under at least three distinct exchanges. Weighting each occurrence by the reciprocal of the size bound gives \(2^{d_0+b}>2^{123}\) (Appendix~\ref{app:count}).
\end{IEEEproof}

For the 128-bit channel, a five-bit reply therefore requires at least 119 setup bits under the original privacy bound. For equivalence at the minimum total of 128 bits, the reply alone costs at least 16 bits (Part E of the supplement), although 12 suffice with shared randomness.

\section{Conclusion}
\label{sec:limitations}
Exact simulation at the original privacy bound still leaves room for inference from the transcript. With free shared randomness and fixed \(p,q,k\), \(k\ge2\), preserving this bound takes \(\log_2\log_2 n+O(1)\) bits, whereas equivalence takes \(\Theta(\log n)\) bits. Between these scales, each additional bit doubles the number of available addresses and the minimax excess is of order \(2^{-b}\) in the range of Theorem~\ref{thm:information-minimax}. For the 128-bit channel, our three-bit protocol has a worst-prior excess of about \(27{,}560\,\mu\mathrm{bit}\) per report. At five bits the minimax excess lies between \(7.99388\) and \(9.43075\,\mu\mathrm{bit}\). The minimum width for equivalence lies between eight and twelve bits.

Without shared randomness, one input-independent setup and one reply cost at least 124 bits in total under the original privacy bound. Implementations that change the distribution of public states must recheck the report law and the information bounds (Part L.6).

The comparison of logarithmic loss and guessing accuracy uses synthetic reports under a ten-domain prior. It does not cover changing values, timing or identifiers. Matching the single-report law does not ensure the right dependence across memoized reports. If the collector has no information about the permanent response and the protocol must simulate one instantaneous report for every permanent vector, even exact output alone costs at least 42 bits (Part L.5).

For the 128-bit channel the exact five-bit optimum and the minimum width for equivalence remain open. More generally, we do not know the leading term for \(M\) proportional to \(n\), either for pairs or at fixed privacy budget. Other open problems include the cost of equivalence for biased bits beyond its order of growth and the complexity of constructing optimal encoders for restricted dictionaries.

\appendices
\section{Communication bounds and the three-bit protocol}
\label{app:communication}

\subsection{Equivalent observations and the Rao bound}

Suppose that the report and transcript are equivalent. As in Section~\ref{sec:model}, include independent decoder coins in the public state \(S\). Given the original state, address and decoded report, the law of these coins is independent of \(x\). A simulator can therefore generate the extended state. Let \(K(ds\mid y)\) be the conditional law of this state given \(y\), and let \(P_S\) be the state distribution. Every report has positive probability under every input, so \(K(\cdot\mid y)\) is absolutely continuous with respect to \(P_S\). For almost every \(s\),
\[
 \nu_s(y)=Q(y)\frac{dK(\cdot\mid y)}{dP_S}(s)
\]
defines a finite positive measure supported on rows decoded at \(s\). By~\eqref{eq:view-weights}, \(\sum_y\nu_s(y)v_x(y)=1\) for each allowed nonempty input \(x\). The mass \(m_s=\sum_y\nu_s(y)\) may vary with \(s\), but \(\mathbb E_S m_s=1\).

\paragraph*{Rank bound for nonempty inputs}
Write \(t=\lfloor k/2\rfloor\) and \(v_\varnothing=1\). For \(k=2t\) let \(\mathcal F\) consist of all subsets of size at most \(t\). For \(k=2t+1\) take all \(I\) with \(|I\setminus\{1\}|\le t\). Thus \(|\mathcal F|=R_{n,k}\) and \(|I\cup J|\le k\) for \(I,J\in\mathcal F\). The Gram matrix of the functions \(v_I\) under \(\nu_s\) depends only on \(m=m_s\). In fact
\[
 G(m)=G(1)+(m-1)\operatorname{diag}_{I\in\mathcal F}
                      \big((-HL)^{|I|}\big).
\]
To see this, use \(v_i^2=(H+L)v_i-HL\) in \(v_Iv_J\). All resulting nonconstant monomials have integral one because \(|I\cup J|\le k\). A constant term can occur only if \(I=J\), with the coefficient displayed above.

Here \(G(1)\) is the Gram matrix under \(Q\). It is positive definite, since \(1,v_i\) form a basis on each coordinate, their products are linearly independent, and \(Q\) has full support. The set of real \(m\) with \(G(m)\) positive semidefinite is an interval containing 1 in its interior. Each other interior point is a strict convex combination of 1 and a point farther along the interval, so its matrix is positive definite. Singular matrices can occur only at the endpoints.

For each endpoint \(m\) with singular \(G(m)\), take a nonzero vector \(c\) in the null space of \(G(m)\) and set \(P_m=\sum_{I\in\mathcal F}c_Iv_I\). Then \(\int P_m^2\,d\nu_s=0\) at every state of that mass. The same holds for \(P_m(\pi y)^2\) for every coordinate permutation \(\pi\). Indeed, first reduce the square to multilinear likelihood monomials of degree at most \(k\), then permute. The constant coefficient stays fixed and each other monomial still has moment one. Thus the argument also covers odd \(k\), when \(\mathcal F\) singles out coordinate 1.

The permutation average of \(P_m(\pi y)^2\) is a polynomial \(F_m(w)\) of degree at most \(k\) in \(w=|y|\), since a multilinear bit monomial of degree \(j\) averages to \(\binom wj/\binom nj\). As an average of squares it is nonnegative at the integer weights \(0,\ldots,n\). The polynomial is nonzero because \(P_m\) is nonzero somewhere on the cube. Every \(y\) with \(\nu_s(y)>0\) at such a state satisfies \(F_m(|y|)=0\). Together, states with singular matrices can thus support at most \(2k\) distinct weights. Since \(Q=\mathbb E_S\nu_S\) assigns positive probability to all \(n+1>2k\) weights, the matrix is nonsingular with positive probability. Its rank \(R_{n,k}\) then bounds the support size from below, proving the lower bound in~\eqref{eq:eq-finite}.

\paragraph*{Perfect privacy}

Let \(D=\sum_{r=1}^k\binom nr\). The idea is to reduce support under linear constraints~\cite{koller}. Theorem~1 of Rassouli and G{\"u}nd{\"u}z~\cite{perfect} gives a decomposition with \(X\to Y\to S\), \(S\) independent of \(X\), and at most \(\operatorname{rank}(P_{X\mid Y})\) reports per state. For a prior positive on every input, Bayes' rule preserves the channel rank, which is at most \(D\). Sampling \(S\) publicly and sending the index of a report drawn from \(P_{Y\mid X,S}\) achieves the bound.

The moment equations give a direct proof of the same bound. Consider the polytope of nonnegative measures on $\{0,1\}^n$ with all $D$ nonempty likelihood moments equal to one. It is bounded since a singleton moment and $v_i\ge L$ imply total mass at most $1/L$. Since $Q$ belongs to this polytope, it is a mixture of vertices. If a measure has more than $D$ support points, the moment equations admit a nonzero perturbation on those points. Both signs preserve nonnegativity for sufficiently small perturbations, so every vertex has at most $D$ support points. Write $Q=\sum_s\lambda_s\nu_s$ for this mixture. Draw $s$ publicly with probability $\lambda_s$. Given $s$, choose row $y$ with probability $\nu_s(y)v_x(y)$. It follows that the conditional law of $s$ given $y$ is $\lambda_s\nu_s(y)/Q(y)$ independent of $x$, and the address of $y$ within this support is unique.

\paragraph*{The case \(p=1/2\)}
For fixed \(k\), we match the leading coefficient of \(\log_2 R_{n,k}\) using a binary Bose--Chaudhuri--Hocquenghem construction~\cite{bch,abi86}. Set \(d=\lceil\log_2(n+1)\rceil\), choose distinct nonzero \(\alpha_i\in\mathbb F_{2^d}\), and index rows by \(t\) field elements \(z_1,\ldots,z_t\). For odd \(k\) include one additional bit \(b\) in the row index, and for even \(k\) set \(b=0\). Put
\[
 B_i=b+\operatorname{Tr}_{\mathbb F_{2^d}/\mathbb F_2}
       \left(\sum_{a=1}^t z_a\alpha_i^{2a-1}\right).
\]
A uniform row gives \(k\)-wise independent fair bits. Indeed, a nonempty linear dependence of size at most \(2t\) would force all odd power sums through \(2t-1\) on that subset to vanish by nondegeneracy of the trace pairing. Repeated squaring makes all power sums vanish from 1 to \(2t\). The square matrix of powers from 1 to the subset size is invertible by the Vandermonde determinant formula and the nonzero evaluation points, a contradiction. For odd \(k\) the extra bit precludes every odd-size dependence. Adding an independent public fair bit to each column modulo two gives law \(Q\) at every fixed row. Given the offsets, weighting each row by \(v_x\) preserves normalization by \(k\)-wise independence. Conditioning on the report cancels this factor, so the conditional transcript law is independent of the input. Thus \(b_{\rm eq}\le td+(k\bmod 2)\), and~\eqref{eq:eq-finite} gives \(b_{\rm eq}=t\log_2 n+O_k(1)\).

\subsection{Verifying the three-bit protocol}
We found the records by linear programming, using their masses as variables in~\eqref{eq:finite-class-mass}. For singletons we considered all 24 priority orders of the four possible combinations of row-weight class and active bit. For pairs we ordered the rows with unequal active bits by increasing or decreasing Hamming weight. A numerical solution identified a positive support, after which the masses were solved for over the rationals. We do not claim that eight addresses are necessary.

\begingroup\emergencystretch=2em In the repository described in the supplement, \nolinkurl{three_bit/joint_certificate.json} contains 35 records for seven-row tables and 476 for eight-row tables. Each record identifies a table in \nolinkurl{three_bit/frozen_masks.json} by its key and specifies the weight \(\lambda\), the number \(j\) of rows to tag per input and the tagging rule. For a singleton, sort the rows by weight and active bit in the order specified by the record and tag the first \(j\) rows. For a pair, tag every row whose two active bits are \((1,1)\), then fill the remaining places from rows with unequal bits in the specified order of Hamming weights. Break ties by increasing row index.\par\endgroup

For each record and \(r=1,2\), enumerate the \(\binom{128}{r}\) possible placements of the active positions on the original table. A tagged row contributes \(\lambda u/[g\binom{128}{r}]\) to its class \((r,w,h)\), and an untagged row contributes \(\lambda\ell/[g\binom{128}{r}]\). To obtain each contribution, multiply the record probability \(\lambda c\) by the placement probability and the conditional address probability. The verifier sums each class across records and checks~\eqref{eq:finite-class-mass} using rational arithmetic.

\section{Communication as the number of marks grows}
\label{app:growing}

With the notation of Section~\ref{sec:communication}, fix \(p,q\) and set \(u=H^k,\ \ell=L^k\) and \(g=\mathbb E_Q v_i^2=pH^2+(1-p)L^2\). Since \(v_i\) is positive and nonconstant with upper bound \(H\) and mean one, \(1<g<H\).

\subsection{Exact output without the privacy constraint}
Assume \(k\to\infty\) and \(k=o(n)\). At each state at most \(M\) reports are possible. The sum of their probabilities maximized separately over inputs is at most \(M\). Moving the maxima outside the expectation over states gives
\[
 M\ge \sum_y\max_x P_x(y)\ge u Q\{|Y|\ge k\}.
\]
The first inequality is the maximum likelihood bound of Doolittle and Chitambar~\cite{doolittle}. For the second, mark \(k\) ones in each report with at least \(k\) ones. Since \(k=o(n)\), the binomial tail tends to one.

For the upper bound, take \(\eta=(g/H)^{k/3}\) and \(M=\lceil(1+2\eta)u\rceil\). For an event \(E\) with \(Q\)-probability \(z\), Cauchy--Schwarz and \(\mathbb E_Q v_x^2=g^{|x|}\) give
\[
 P_x(E)\le\min\{uz,\sqrt{g^k z},1-\ell(1-z)\}.
\]
To check the selection inequalities in Section~\ref{sec:communication}, draw \(M\) independent candidates from \(Q\). Fix \(D>1-\ln L\). For \(0\le z\le\eta/u\), the probability of drawing at least one candidate in the event satisfies
\[
 1-(1-z)^M\ge\frac{Mz}{1+Mz}\ge uz
\]
for large \(k\), since \((1+2\eta)/(1+(1+2\eta)\eta)\ge1\) for \(\eta\le1/2\). For \(\eta/u\le z\le Dk/u\), this probability is at least \(\eta\), and \(\sqrt{g^k z}\le\sqrt{Dk}\eta^{3/2}=o(\eta)\). Finally, at \(z\ge Dk/u\),
\((1-z)^{M-1}\le \exp(-(M-1)Dk/u)\le\ell\) for large \(k\). These three ranges prove~\eqref{eq:grow-out}.

\subsection{A privacy lower bound from row intersections}
We retain the assumptions \(k\to\infty\) and \(k=o(n)\). Let \(\mathcal G\) be the set of reports with at least \(np/2\) ones and at least \(k\) zeros. Eventually \(np/2\ge k\) and \(Q(\mathcal G)\to1\). Merge addresses that decode to the same row. Equality in the privacy bound (Section~\ref{sec:communication}) gives a common mass \(a_s(y)\) for each \(y\in\mathcal G\) at almost every public state \(s\), with \(\mathbb E_S a_S(y)=Q(y)\). Marking \(k\) ones gives the row probability \(u a_s(y)\). Marking \(k\) zeros gives \(\ell a_s(y)\). These identities hold simultaneously because the input and report alphabets are finite.

Choose a state at which \(\sum_{y\in\mathcal G}a_s(y)\ge 1/2\). Discard the rows in \(\mathcal G\) with \(a_s(y)<1/(4M)\), leaving a family \(\mathcal F\) of mass \(\tau\ge1/4\). Identify each row with the positions of its ones. For each \(k\)-set \(J\), normalization under input \(J\) gives
\[
 \sum_{y\in\mathcal F:\,J\subseteq y}a_s(y)\le 1/u .
\]
Write \(c_i=\sum_{y\in\mathcal F:\,i\in y}a_s(y)\). Since \(\sum_i c_i\ge np\tau/2\) and \(c_i\le\tau\), at least \(np/4\) coordinates have \(c_i\ge p\tau/4\).

Start with these coordinates and no selected rows. While at least \(k\) coordinates remain and the selected rows have total mass at most \(1/u\), the unused rows containing each remaining coordinate have mass at least \(p\tau/4-1/u\ge p\tau/8\) for large \(k\). Since the unused rows have total mass at most \(\tau\), some unused row contains at least a \(p/8\) fraction of the remaining coordinates. Select this row and keep only those coordinates. After at most \(\lfloor4M/u\rfloor+1\) selections, fewer than \(k\) coordinates remain. Otherwise the selected rows would have a common \(k\)-set and mass greater than \(1/u\). Consequently
\[
 \frac{np}{4}(p/8)^{\lfloor4M/u\rfloor+1}<k .
\]
Taking logarithms yields the lower bound in~\eqref{eq:grow-priv}. The proof uses only \(k\)-set inputs.

\subsection{An exact private protocol}
\label{app:private-table}
The upper bound holds for every \(2\le k\le n/2\) and every integer \(M\ge C u\ln(en/k)\), where \(C\) depends only on \(p,q\).
We choose a distribution over public tables and reference probabilities
for the addresses so that the decoded row has law \(Q\). For each input
we normalize the likelihoods, then transfer probability between addresses
to recover the target report law. The construction is finite, although computing the conditional probabilities below may be expensive.

\paragraph*{Selecting the public table}
Draw \(R_1,\ldots,R_M\) independently from \(Q\). Probabilities and
expectations refer to this product law unless stated otherwise. For each input \(x\), write \(V_i=v_x(R_i)\) and set
\begin{align*}
 I_x&=\{y:\ell<v_x(y)<u\},\qquad J_x=\{i:R_i\in I_x\},\\
 b_x&=\sum_{y\in I_x}Q(y)v_x(y).
\end{align*}
If \(|x|<k\), \(b_x=1\). Otherwise
\(b_x=1-q^k-(1-q)^k\ge b:=2q(1-q)>0\).
Choose \(0<\delta<\min\{b/2,1/8\}\) small enough that
\begin{equation}
 \frac{\delta}{b-\delta}(1+6/b)\le\min\{1-L,H-1\}.
 \label{eq:slack}
\end{equation}
Let \(G\) be the event that for every \(x\)
\[
 \left|1-\frac1M\sum_i V_i\right|\le\frac\delta2,\qquad
 \left|\frac1M\sum_{i\in J_x} V_i-b_x\right|\le\frac\delta2 .
\]

\paragraph*{Probability of rejection given two rows}
For any \(i\ne j\) and any \(y,z\), we claim
\(\Pr(G^c\mid R_i=y,R_j=z)\le\tau:=1/M\). In both averages the summands lie in
\([0,u]\) with second moment at most \(g^{|x|}\le g^k\).
Fixing two rows shifts either mean by at most
\(2u/M\le\delta/4\) for sufficiently large \(C\).
The remaining independent terms have total variance at most \(Mg^k\).
A violation requires a deviation of at least \(M\delta/4\) in their sum.
With \(J(t)=(1+t)\ln(1+t)-t\), Bennett's inequality~\cite{bennett}
gives the following two-sided bound.
\[
 2\exp\!\left[-\frac{Mg^k}{u^2}
 J\!\left(\frac{\delta u}{4g^k}\right)\right]
 \le 2\exp(-c_1 kM/u).
\]
Here \(J(t)\ge(t/2)\ln(1+t)\) by integrating the concavity bound for
the logarithm. Since \(H/g>1\),
\(\ln(1+(\delta/4)(H/g)^k)\ge c_2 k\) for \(k\ge2\).
Both constants are positive and depend only on \(p,q\). A union bound
over at most \(2(en/k)^k\) tests requires only \(c_1 kM/u\ge k\ln(en/k)+\ln(4M)\).
This holds uniformly for sufficiently large \(C\) since
\(\ln M=k\ln H+\ln(M/u)\) and \(M/u\ge C\ln(en/k)\ge C\).
Increase \(C\) if necessary so that \(\tau\le\delta/16\).

\paragraph*{A reference distribution on tables and addresses}
Write \(a(y)=\Pr(G\mid R_1=y)\) and
\(a(y,z)=\Pr(G\mid R_1=y,R_2=z)\).
Set \(a_i=a(R_i)\) and \(a_{ij}=a(R_i,R_j)\) for \(i\ne j\).
These probabilities lie in \([1-\tau,1]\), and \(a_{ij}=a_{ji}\)
by exchangeability. Put
\[
 w_i=1/a_i,\qquad \bar w=M^{-1}\sum_i w_i .
\]
Draw the public table \(S\) with density \(\mathbf1_G\bar w\) relative
to \(Q^{\otimes M}\). Given the table, assign address \(i\) reference
probability \(w_i/(M\bar w)\).
Since \(\mathbb E[\mathbf1_G w_i\mid R_i]=1\), the resulting joint
law \(\mu\) is normalized and its decoded row has law \(Q\).
To sample this table law, first draw an index uniformly and its row from \(Q\). With this row fixed, redraw all other rows independently from \(Q\) until \(G\) holds. Averaging the densities \(\mathbf1_G w_i\) over the initial index gives the stated table law.

\paragraph*{Transfers between addresses}
Fix \(x\) and abbreviate \(I=I_x,\ D=J_x\). Put
\[
 e=\frac1M\sum_i w_i(1-V_i),\qquad
 B=\frac1M\sum_{i\in D}w_i V_i .
\]
On \(G\), we have \(B\ge b_x-\delta\) and
\[
 |e|\le\delta/2+\tau(2+\delta/2)/(1-\tau)\le\delta .
\]
Set \(d=e/B\) on \(G\) and \(d=0\) elsewhere. This correction restores normalization but can change the marginal report law. To correct that change, write
\(m(y)=\mathbb E[d\mid G,R_1=y]\), \(m_i=m(R_i)\), and
\(\lambda(y)=Q(y)v_x(y)/b_x\) on \(I\).
Exchangeability and \(\mathbb E[\mathbf1_G w_i\mid R_i]=1\) give
\[
 b_x\sum_{y\in I}\lambda(y)m(y)
 =\mathbb E[\mathbf1_G B d]=\mathbb E[\mathbf1_G e]=0 .
\]
For each \(i\in D\), define
\begin{align*}
 \gamma_{ij}&=\frac{a_i V_j}{(M-1)b_x a_{ij}}\quad(j\ne i),\\
 P_i&=\sum_{j\in D\setminus\{i\}}\gamma_{ij}(m_j-m_i),
 \qquad c_i=d+P_i .
\end{align*}
Set \(c_i=0\) outside \(D\). The encoder chooses address \(i\)
with probability
\[
 \frac{w_i V_i(1+c_i)}{M\bar w}.
\]
The transfers sum to zero because \(w_i V_i\gamma_{ij}=w_j V_j\gamma_{ji}\).
Since \(Bd=e\), the address probabilities sum to one.
Using \(a_i\le1,\ a_{ij}\ge1-\tau\) and the first test defining \(G\) gives
\[
 \sum_{j\in D\setminus\{i\}}\gamma_{ij}
 \le \frac{M(1+\delta/2)}{(M-1)(1-\tau)b_x}
 \le\frac3{b_x},
\]
since \(M/(M-1)\le2,\ \tau\le\delta/16\).
Since \(|d|,|m_i|\le\delta/(b-\delta)\), this yields
\(|c_i|\le\delta(1+6/b)/(b-\delta)\).
For \(i\in D\), \(\ell/L\le V_i\le u/H\).
Thus~\eqref{eq:slack} gives \(\ell\le V_i(1+c_i)\le u\)
at every address. The reference probabilities are common to all
inputs, so the transcript satisfies the original privacy bound.

Under the original product law, given \(G,R_i=y\), the probability that \(R_j=z\) for \(j\ne i\)
is \(Q(z)a(y,z)/a(y)\). Hence for \(y\in I\)
\begin{align*}
 \mathbb E[P_i\mid G,R_i=y]
 &=\sum_{z\in I}\lambda(z)(m(z)-m(y))\\
 &=-m(y).
\end{align*}
Thus \(\mathbb E[c_i\mid G,R_i]=0\), including outside \(I\).
Since \(w_i\) depends only on \(R_i\), we get
\(\mathbb E[\mathbf1_G w_i(1+c_i)\mid R_i]=1\).
Summing the address probabilities under the public table law now
gives \(Q(y)v_x(y)\) for each report \(y\). This proves the upper
bound in~\eqref{eq:grow-priv}.

\paragraph*{Excess information}
Let \(K\) be the conditional law of the transcript under \(\mu\)
given the decoded row. The simulated law \(K P_x\) and the
actual law have densities \(V_i\) and \(V_i(1+c_i)\) relative to
\(\mu\). Pairwise cancellation eliminates the cross term, giving
\begin{align*}
 \chi^2(P_{T\mid x}\|K P_x)
 &=\mathbb E[\mathbf1_G B d^2]+U,\\
 U&=\frac1M\mathbb E\!\left[\mathbf1_G
             \sum_{i\in D}w_i V_i P_i^2\right].
\end{align*}
Weighted Cauchy--Schwarz and the coefficient bound give
\begin{align*}
 U&\le\frac{3}{b_xM}\mathbb E\!\left[\mathbf1_G
 \sum_{\substack{i,j\in D\\i\ne j}}
 w_i V_i\gamma_{ij}(m_j-m_i)^2\right]\\
 &=3\sum_{y,z\in I}\lambda(y)\lambda(z)(m(z)-m(y))^2\\
 &=6\sum_{y\in I}\lambda(y)m(y)^2
 \le\frac{6}{b_x}\mathbb E[\mathbf1_G B d^2].
\end{align*}
Conditioning on two rows cancels \(a_{ij}\) in the first equality.
The second uses \(\sum_{y\in I}\lambda(y)m(y)=0\), and the last follows from conditional Jensen's inequality.

Under the original product law, the terms \(w_i(1-V_i)\) defining
\(e\) are independent. Their second moment is at most
\((g^{|x|}-1)/(1-\tau)^2\). Their squared mean is at most
\(\tau^2\) times this bound by writing
\(\mathbb E[w_i(1-V_i)]=\mathbb E[(w_i-1)(1-V_i)]\).
Since \(B\ge b_x-\delta\) on \(G\), we obtain
\[
 \chi^2(P_{T\mid x}\|K P_x)
 \le\frac{1+6/b_x}{b_x-\delta}
     \frac{(M^{-1}+\tau^2)(g^{|x|}-1)}{(1-\tau)^2}.
\]
KL divergence in bits is at most \(\chi^2/\ln 2\).
Equation~\eqref{eq:simulation-decomposition} therefore gives
\(\sup_\pi\Delta_\pi=O_{p,q}((g^k-1)/M)\), uniformly in \(k\).
Theorem~\ref{thm:growing-excess} gives a matching lower bound in the stated polynomial range.

\section{Excess information for a fixed number of marks}
\label{app:information}

\subsection{Simulation divergence for balanced columns}
\label{app:bank-concentration}
We prove~\eqref{eq:bank-leading} uniformly over inputs of size \(r\le k\)
for fixed \(k\). Constants may depend on \(p,q,k\).

\paragraph*{Concentration of pattern frequencies}
Use the two masks per column and the independent cyclic shifts of Section~\ref{sec:information}. For a fixed input, let
\(E_x=\max_z|h_z-t_z|\). Accept the mask collection if \(E_x\le\delta_0\)
for every input, choice of masks and collection of shifts. Choose \(\delta_0>0\) small
enough to ensure \(h_z\ge t_z/2\) and \(w'_z\in[L^k,H^k]\) on acceptance.
This is possible because \(|e|\le 2^k H^kE_x\) and every
pattern subject to correction has likelihood strictly between the endpoints.

Before conditioning on acceptance, fix the choice of mask and the shift per column and a pattern on the active positions. Then \(Mh_z\) counts addresses
in the intersection of \(r\) independent uniform subsets of prescribed
sizes, taking complements for zeros. The product of their relative sizes
differs from \(t_z\) by at most \(k/M\). If \(s>0\) addresses remain,
the count after the next intersection is hypergeometric. By Hoeffding's
inequality for sampling without replacement~\cite{hoeffding}, the
probability of a deviation above \(M\eta\) in absolute value is at most
\(2\exp(-2 M^2\eta^2/s)\le2\exp(-2M\eta^2)\).
For \(s=0\) the probability is zero. Each subsequent intersection multiplies the previous error by a fraction at most one before adding a new error. Taking \(\eta=u/k\) and summing over patterns gives
\[
 \Pr(E_x>k/M+u)\le 2^{k+1}k\exp(-2Mu^2/k^2).
\]
Integration gives \(\mathbb E E_x^3=O(M^{-3/2})\).
There are at most \(\sum_{r=1}^k\binom nr(2M)^r\) choices of input,
mask weights and shifts. With \(u=\delta_0/2\) and \(k/M\le\delta_0/2\),
a union bound gives rejection probability \(O(M^{-2})\) for
\(M\ge C\ln n\) and sufficiently large \(C\). Indeed, \(n^k M^{k+2}\exp(-2Mu^2/k^2)\) is then bounded.

\paragraph*{Second moment of the normalization error}
Before conditioning on acceptance, each chosen mask is uniform given
its weight, which has distribution \(\lfloor Mp\rfloor+\operatorname{Bern}(\theta)\).
Before conditioning on the weight, the entries are exchangeable with mean \(p\). Expanding the variance \(\theta(1-\theta)\) of their sum gives the covariance of distinct entries. For two such entries the expected product of the likelihood ratios is
\[
 c_M=1-\frac{\sigma^2}{M-1}
       +\frac{(H-L)^2\theta(1-\theta)}{M(M-1)}.
\]
Let \(V_a\) denote the product likelihood at address \(a\).
Independence across the \(r\) active columns gives
\(\mathbb E V_a=1,\ \mathbb E V_a^2=g^r\), and
\(\mathbb E V_a V_{a'}=c_M^r\) for \(a\ne a'\).
Since \(e=1-M^{-1}\sum_a V_a\),
\begin{align*}
 \mathbb E e^2
 &=\frac{g^r-1}{M}+(1-1/M)(c_M^r-1)\\
 &=\frac{g^r-1-r\sigma^2}{M}+O(M^{-2}).
\end{align*}
Since \(e\) is bounded, conditioning on acceptance changes this moment
by \(O(M^{-2})\) and preserves the bound on the third moment of \(E_x\).
Acceptance depends only on the collection of masks. The independent choices and shifts therefore give \(\mathbb E[e\mid\text{masks}]=0\) for each accepted collection.

\paragraph*{Expansion of the divergence}
On acceptance, \(w'_z=w_z+\alpha_z e/h_z\). The lower bounds on
\(w'_z,h_z\) give the following uniform Taylor expansion in nats.
\begin{align*}
 \sum_z h_z w'_z\ln\frac{w'_z}{w_z}
 &=e+\frac{e^2}2\sum_z\frac{\alpha_z^2}{h_z w_z}
      +O(E_x^3)\\
 &=e+\frac{e^2}{2b_r}+O(E_x^3).
\end{align*}
For the second line, replacing \(h_z\) by \(t_z\) in the sum costs
\(O(E_x)\), and \(\sum_z\alpha_z^2/(t_z w_z)=1/b_r\).
Relative to the public state and an independent uniform address, the actual and simulated densities are \(w'_z,w_z\), respectively. Taking expectations and dividing by \(\ln2\)
proves~\eqref{eq:bank-leading}.

\paragraph*{A fixed collection of masks} For each accepted collection,
average the simulation divergence over inputs of size \(r\) for each
\(1\le r\le k\). Choose a collection whose sum of these \(k\) averages
is at most its expectation. A fresh uniform public permutation maps
each input uniformly to one of the same size. The decoder reverses
the permutation. Since the simulator also draws this permutation, the divergence for each input equals the corresponding average, which is \(O(1/M)\) for fixed \(k\).
For \(k=2\), the expected singleton divergence is \(O(M^{-3/2})\),
so this choice also attains the leading constant. Section~\ref{sec:evaluation} evaluates specific tables without assuming they attain this bound.

\subsection{A lower bound from the rank of the moment matrix}\label{app:wide}

The moment estimate in Section IV-B involves only \(k\)-sets. To use the rank bound we need moments of lower orders as well. We obtain them by centering some factors in a product and averaging the others. This proves the \(\Omega(1/M)\) lower bound in Theorem~\ref{thm:information-minimax} for both input domains using the uniform prior \(\pi\) on \(k\)-subsets of \([n]\). Let \(t=\lfloor k/2\rfloor\),
\(r=2t\), \(N=R_{n,k}\) from~\eqref{eq:rao-size}, and
\(R=(H/L)^k\). Put
\[
 C_k=\begin{cases}
  1, & k=r,\\
  \tfrac14\bigl(2/k+(H-1)^{-2}+(1-L)^{-2}\bigr), & k=r+1 .
 \end{cases}
\]
Every exact protocol with \(M\le N\) addresses per state satisfies
\begin{equation}
 M\Delta_\pi\ge
 \frac{\psi(R)\sigma^{4t}}{C_k\ln 2}
 \left(1-\frac MN\right)-O(\delta).
 \label{eq:wide-final}
\end{equation}
Here \(\delta=C_1\sqrt{(\ln n)/n}\), with \(C_1\) specified below.
All error bounds are uniform in \(M\) and the protocol for fixed \(p,q,k\). For fixed
\(0<c<1\) and \(M\le cN\), the excess is \(\Omega(1/M)\) even
without a privacy constraint.

\paragraph*{Errors on inputs of size \(k\)}
For this prior let \(Z=\mathbb E_\pi v_X\) and
\(\nu_s(y)=P(Y=y\mid S=s)/Z(y)\). Exactness gives
\(P_Y=QZ\), so \(\mathbb E_S\nu_S=Q\). Because decoding is deterministic, \(\nu_s\) has at most \(M\) atoms per state. Its mass satisfies
\(m_s:=\int d\nu_s\le L^{-k}\) since \(Z\ge L^k\). Put
\[
 r_x(s)=\int v_x\,d\nu_s-1,\qquad
 \rho=\mathbb E_{X,S}r_X(S)^2 .
\]
As in~\eqref{eq:information-kl-lower}, the simulated law
\(P_{X,Y}P_{S\mid Y}\) induces a density \(1+r_x(s)\) on
\((X,S)\) relative to \(\pi\otimes P_S\). These densities are
at most \(R\) and average to one over \(x\). Hence
\[
 \Delta_\pi\ge
 \mathbb E_{X,S}[-\log_2(1+r_X(S))]\ge\frac{\psi(R)\rho}{\ln 2}.
\]

\paragraph*{Moments of centered products}
Write \(z_i=v_i-1\), \(z_U=\prod_{u\in U}z_u\) and
\(\theta_U=\int z_U\,d\nu_S\). Let \(D_j=\mathbb E_{S,U}\theta_U^2\) for an independent uniform
\(j\)-set \(U\). Apply an independent uniform random permutation to the coordinates and form \(k\) blocks
\(B_i\) of size \(\lfloor n/k\rfloor\), discarding the remainder.
Choose one coordinate uniformly and independently from each block.
Conditional on the public state and blocks, center \(r_X\) in each of the first \(j\) choices by subtracting its average over that choice. Average over the remaining choices. Let \(q_j\) be the expected square of the result, including the expectation over states and blocks. Averaging and centering are complementary
orthogonal projections. The \(2^k\) products of these projections are mutually orthogonal and sum to the identity. Omitting the term with no centering and using block symmetry gives
\begin{equation}
 \sum_{j=1}^k\binom kj q_j\le\rho .
 \label{eq:wide-projections}
\end{equation}
To compare \(D_j\) with \(q_j\), use \(d\zeta=dP_{S,B}\,d\nu_S(y)\,d\nu_S(y')\).
Write \(b_i,b_i'\) for the block means of \(z(y),z(y')\), and
\(K_i,K\) for the block and full means of their coordinatewise product.
Squaring before averaging over the chosen coordinates gives, for \(1\le j\le k\),
\begin{align*}
 D_j&=\int\prod_{i\le j}K_i\,d\zeta,\\
 q_j&=\int\prod_{i\le j}(K_i-b_i b_i')
              \prod_{i>j}(1+b_i)(1+b_i')\,d\zeta .
\end{align*}
Let \(e=\max_i\{|b_i|,|b_i'|,|K_i-K|\}\).
With \(\omega=\max\{H-1,1-L,(H-1)^2,(1-L)^2\}\),
\[
 \zeta(e>x)\le 6k L^{-k}\exp[-nx^2/(4k\omega^2)] .
\]
Indeed \(\zeta\) has mass \(\mathbb E_S m_S^2\le L^{-k}\), and for fixed blocks
each row marginal is bounded by \(L^{-k}Q\). Apply Hoeffding's inequality
to \(b_i,b_i'\) under \(Q\). For \(K_i-K\), condition on the rows and
sample the block without replacement~\cite{hoeffding}. In each case the
summands are in \([-\omega,\omega]\) and the block size is at least \(n/(2k)\).
Thus \(\int e^r\,d\zeta=O(n^{-t})\).

The integrand for \(q_r\) is at least \(c_0|K|^r-Ce^r\).
To see this, note \(e\le 2\omega\) and put \(C_0=2(1+2\omega)\).
For \(|K|\ge C_0 e\) the first \(r\) factors have the sign of \(K\)
and magnitude at least \(|K|/2\). Their product is nonnegative since
\(r\) is even. The remaining factors lie in \([L^2,H^2]\). Otherwise the absolute product is
\(O(e^r)\). Hence \(\int (|K|+e)^r d\zeta=O(\rho+n^{-t})\).

Put \(\tau=|K|+e\). Denote the \(k\) factors for \(D_j\) and \(q_j\) by
\(a_i,c_i\), respectively, with \(a_i=1\) for \(i>j\). Then
\[
 \prod_i a_i-\prod_i c_i
 =\sum_i\Big(\prod_{h<i}c_h\Big)(a_i-c_i)\Big(\prod_{h>i}a_h\Big).
\]
For \(i\le j\) both factors are \(O(\tau)\) and differ by \(O(e^2)\).
For \(i>j\) they are bounded and differ by \(O(e)\).
Since \(e\le \tau=O(1)\), the sum is
\(O(e^2\tau^{j-1}+e\tau^j)=O(e\tau^{j_*})\), where \(j_*=\min(j,r)\).
Take \(C_1=2\omega\sqrt{k(k+3)}\). On \(e>\delta\) boundedness gives
an integrated error \(O(n^{-k-3})=O(\delta n^{-j_*/2})\).
Elsewhere use \(e\le\delta\) and H\"older's inequality
\(\int \tau^{j_*}d\zeta\le C(\int \tau^r d\zeta)^{j_*/r}\). This gives
\begin{align}
 D_j&\le q_j+O\bigl(\delta(\rho+n^{-t})^{j_*/r}\bigr)\notag\\
 &\le q_j+O\bigl(\delta n^{-j_*/2}(1+n^t\rho)\bigr).
 \label{eq:wide-errors}
\end{align}

\paragraph*{Rank constraint for a Gram matrix of dimension \(N\)}
For even \(k\), use the functions \(\sigma^{t-|I|}z_I\) for
\(|I|\le t\). For odd \(k\), choose an independent uniform
coordinate \(a_*\), exclude it from \(I\), and multiply each
function by each of
\[
 \frac{\mathbf1_{\{y_{a_*}=b\}}}{\sqrt{p_b}},
 \qquad b\in\{0,1\},\quad p_0=1-p,\quad p_1=p .
\]
In both cases, the \(N\) functions have squared norm
\(\sigma^{2t}\) under \(Q\) by independence and
\(\mathbb E_Q z_i^2=\sigma^2\). Their Gram matrix \(\mathbf G\) under
\(\nu_S\) has rank at most \(M\) and expected trace \(N\sigma^{2t}\)
since \(\mathbb E_S\nu_S=Q\). For odd \(k\), functions for distinct values of \(b\) have disjoint supports, so \(\mathbf G\) has two diagonal blocks. Products within block \(b\) include the factor
\[
 \frac{\mathbf1_{\{y_{a_*}=b\}}}{p_b}=1+\lambda_b z_{a_*},
 \quad \lambda_0=\frac{-1}{H-1},\quad\lambda_1=\frac1{1-L}.
\]

Put \(\mathcal E=N^{-2}\mathbb E\|\mathbf G-m_S\sigma^{2t}\mathrm{Id}\|_F^2\).
For disjoint \(I,J\) of size \(t\), put \(U=I\cup J\). The entry
is \(\theta_U\) for even \(k\), yielding a contribution at most
\(D_r\) to \(\mathcal E\). For odd \(k\) the entry within block \(b\) is
\(\theta_U+\lambda_b\theta_{U\cup\{a_*\}}\). Each block contains
at most \(N^2/4\) entries. Averaging over ordered
pairs and \(a_*\) makes both sets uniform at their respective sizes. Since
\[
 (x+\lambda_b y)^2\le (1/k+\lambda_b^2)(kx^2+y^2),
\]
the two blocks contribute at most \(C_k(kD_r+D_k)\).
For odd \(k\), \eqref{eq:wide-projections} gives \(kq_r+q_k\le\rho\).
Thus by~\eqref{eq:wide-errors} the contribution for either parity
is at most \(C_k\rho+O(\delta(\rho+n^{-t}))\).

For the remaining entries within a block put \(d=|I|+|J|\) and
\(w=|I\cap J|\), so \(d-w\le r-1\). Expand
\(z_i^2=\sigma^2+(H+L-2)z_i\) on the intersection. Retaining
\(h\) linear terms gives degree \(j=d-2w+h+\iota\), where
\(\iota=1\) if the term includes \(z_{a_*}\) and \(\iota=0\) otherwise.
Only \(I=J\) gives a constant term, which the diagonal subtraction cancels. Every remaining term has \(1\le j\le r\).
For fixed sizes and overlap there are \(O(n^{d-w})\) entries.
Summing over these ordered pairs and all \(h\)-subsets of their
intersection, and averaging over \(a_*\) when present, weights
each \(j\)-set equally. Since \(N^2=\Theta(n^r)\) and each entry has a bounded
number of terms with bounded coefficients, the contribution is
\[
 O(n^{d-w-r}D_j)=O\bigl(\delta(\rho+n^{-t})\bigr).
\]
Indeed the \(q_j\) term is \(O(\rho/n)\) by~\eqref{eq:wide-projections},
and \(d-w-r-j/2=(d-h-\iota)/2-r\le -t\) controls the error
in~\eqref{eq:wide-errors}.

Finally, replacing \(m_S\sigma^{2t}\mathrm{Id}\) by the closest scalar matrix to \(\mathbf G\) can only decrease the squared distance. Apply Cauchy--Schwarz to
at most \(M\) nonzero eigenvalues. Jensen's inequality then gives,
for \(M\le N\),
\begin{align*}
 \mathcal E&\ge N^{-2}\mathbb E\bigl[\|\mathbf G\|_F^2-(\operatorname{tr}\mathbf G)^2/N\bigr]\\
  &\ge\sigma^{4t}(1/M-1/N).
\end{align*}
Combining the bounds on \(\mathcal E\) and using \(M=O(n^t)\) gives
\[
 \sigma^{4t}(1-M/N)\le
 (C_k+O(\delta))M\rho+O(\delta).
\]
Dividing by the coefficient of \(M\rho\) and applying the bound
on excess information proves~\eqref{eq:wide-final}.

\begin{corollary}\label{cor:kset-rao}
For fixed \(p,q,k\) with \(k\ge2\), equivalence on \(k\)-sets alone requires
\(M\ge (1-O_{p,q,k}(\sqrt{(\ln n)/n}))R_{n,k}\) as \(n\to\infty\).
\end{corollary}
\begin{IEEEproof}
If \(M\le N\), use \(\Delta_\pi=0\) in~\eqref{eq:wide-final}.
For \(M>N\) the claim is immediate.
\end{IEEEproof}

\subsection{The leading constant and remainder for pairs}\label{app:sharp}

Fix \(0<p<q<1\), put \(\gamma=H-L\), \(\sigma^2=p(1-p)\gamma^2\),
\(B=2q(1-q)\), and \(A_*=\sigma^4/(2B\ln 2)\).
For the lower bound we test two posteriors against a matrix of rank at
most \(M\). On reports with at least two ones and two zeros, we average
the test over pairs with matching bits. This preserves both posterior
means and controls the second moment.
The three lemmas below give the test inequality, choose a test using the spectrum of a moment matrix, and bound its second moment. Table~\ref{tab:pair-constants} records the constants.
All implicit bounds are uniform over protocols and, for conditional
estimates, over almost every state. They depend only on \(p,q\)
unless indicated.

\begin{table}[t]
\caption{Constants in the proof for pairs}
\label{tab:pair-constants}
\centering
\begin{tabular}{@{}ll@{}}
\toprule
Quantity & Source\\
\midrule
\(\sigma^2\) & Variance of \(v_i\) under \(Q\)\\
\(B=2q(1-q)\) & Probability of different marked bits\\
\(H^2/L^2\) & Privacy bound on likelihood ratios\\
\(1/3\) & Mean under density \(2(1-t)\) on \([0,1]\)\\
\(\lambda=n\sigma^2/M\) & Target trace divided by rank bound\\
\(2\lambda\) & Eigenvalue cap in Lemma~\ref{lem:pair-spectrum}\\
\(A_*=\sigma^4/(2B\ln 2)\) & Pair count and conversion to bits\\
\bottomrule
\end{tabular}
\end{table}

Use the uniform pair prior and write \(\Delta_{\rm pairs}\) for the corresponding excess information. Let \(N=\binom n2\),
\(v_i=L+\gamma y_i\), \(Z=N^{-1}\sum_{i<j}v_i v_j\),
\(a=P_{X\mid S,Y}\), \(b=P_{X\mid Y}\), and \(c=(2b+a)/3\).
Thus \(b_{ij}=v_i v_j/(NZ)\), and \(Na_{ij},Nb_{ij}\le H^2/L^2\)
by privacy. Let \(\mathbb E_s\) average conditional on \(S=s\), and
let \(d_s=\mathbb E_s D_{\rm nat}(a\|b)\).
Then \(\mathbb E_S d_S\le \Delta_{\rm pairs}\ln 2\).
Call a report regular if it contains at least two ones and two zeros.
Let \(E\) be the set of pairs with equal bits in the report. On regular reports, all pairs
in \(E\) share a common ratio \(\kappa=a_{ij}/b_{ij}\).
Indeed every comparison of a pair of ones with a pair of zeros
is tight by Lemma~\ref{lem:rigidity}, also after retaining only \((S,Y)\).
For a test function \(f\) on pairs that depends on the public state, define \(f^*\) by replacing
its values on \(E\) with their \(b\)-weighted mean. This preserves
both posterior means. Use \(f^*=f\) on irregular reports.

\begin{lemma}[Posterior test]\label{lem:pair-test}
For each such \(f\), writing \(a(f)\) for a posterior mean and likewise for \(b,c\), we have
\begin{align*}
 2d_s&\ge 2 B^{-1} A_s-B^{-2}V_s+J_s,\\
 A_s&=\mathbb E_s (b-a)(f),\qquad V_s=\mathbb E_s c((f^*)^2),\\
 J_s&=\mathbb E_s\sum_{i<j}c_{ij}
       \left(\frac{b_{ij}-a_{ij}}{c_{ij}}-\frac{f^*_{ij}}{B}\right)^2 .
\end{align*}
\end{lemma}
\begin{IEEEproof}
For \(u>-1\), the estimate
\[
 (1+u)\ln(1+u)-u
 =u^2\int_0^1\frac{1-t}{1+tu}\,dt\ge\frac{u^2}{2(1+u/3)}
\]
follows by integration and Jensen's inequality. Extend to \(-1\)
by continuity and apply it with \(u=a_{ij}/b_{ij}-1\). Summation gives
\(2D_{\rm nat}(a\|b)\ge\sum_{i<j}(b_{ij}-a_{ij})^2/c_{ij}\).
Complete the square using \(f^*/B\). The cross term uses
\((b-a)(f^*)=(b-a)(f)\).
\end{IEEEproof}
The residual \(J_s\) will control the error in replacing \(\kappa\) by one.

\paragraph*{Moments conditional on the public state}
At state \(s\), define \(\nu=P_{Y\mid S=s}/Z\),
\(\mathbf R_{ij}=\int v_i v_j\,d\nu\), and \(P_0=I-\mathbf1\mathbf1^\top/n\).
Set \(\mathbf G=P_0\mathbf R P_0\), let \(\bar y,\bar v\) denote coordinate means, and put
\[
 h_s=\frac1n+\int|\bar y-p|\,d\nu,\quad
 \beta_i=\int (v_i-\bar v)\bar v\,d\nu,\quad
 r=\int\bar v^2\,d\nu.
\]
We have
\(\nu(\mathcal Y)\le L^{-2}\), \(\mathbb E_S\nu=Q\),
\(\mathbb E_S h_S=O(n^{-1/2})\), and \(r=1+O(1/n)\) since
\(\int Z\,d\nu=1\) and \(\bar v^2-Z=O(1/n)\).
Also \(\nu(\mathcal Y)=1+O(h_s)\), and irregular reports have
conditional probability \(O(h_s)\) for large \(n\).
By construction \(\mathbf R_{ij}=\mathbf G_{ij}+r+\beta_i+\beta_j\) and
\[
 \sum_i\beta_i=0,\qquad \sum_i\beta_i^2=O(n d_s+1).
\]
Off the diagonal, \(\mathbf R_{ij}-1=N\mathbb E_s(b_{ij}-a_{ij})\)
because the input and state are independent.
Thus \(\sum_{i<j}(\mathbf R_{ij}-1)^2=O(N d_s)\) by the divergence inequality
and \(Nc_{ij}=O(1)\). Since \(n^{-1}\sum_j \mathbf R_{ij}=r+\beta_i\),
the second estimate follows by Jensen's inequality, including the bounded diagonal.

Since \(\int v_i\,d\nu=1+\beta_i+O(h_s)\) by replacing \(\bar v\)
with one in \(\int v_i\bar v\,d\nu\), we obtain uniformly
\begin{align*}
 \mathbf G_{ii}&=\sigma^2+(H+L-2)\beta_i+O(h_s),\\
 \int y_i\,d\nu&=p+\beta_i/\gamma+O(h_s),\\
 \int y_i y_j\,d\nu&=p^2+p(\beta_i+\beta_j)/\gamma+\mathbf G_{ij}/\gamma^2+O(h_s).
\end{align*}
The first line uses \(v_i^2=(H+L)v_i-HL\).
In particular \(\operatorname{tr}\mathbf G=n\sigma^2+O(nh_s)\).
The matrix \(\mathbf G\) is positive semidefinite of rank at most \(M\),
since deterministic decoding leaves at most \(M\) atoms at each state.

To control the second moment, replace each eigenvalue \(x\) of \(\mathbf G\)
by \(z=\min(x,2\lambda)\), where \(\lambda=n\sigma^2/M\).
Call the resulting matrix \(\mathbf F\), take \(f(i,j)=\mathbf F_{ij}\) and define
\[
 \Gamma=2\operatorname{tr}(\mathbf F\mathbf G)-\operatorname{tr}(\mathbf F^2)
         -2\lambda\operatorname{tr}\mathbf G+M\lambda^2.
\]
\begin{lemma}[Spectral estimate]\label{lem:pair-spectrum}
We have \(\Gamma\ge0\), \(2NA_s=\operatorname{tr}(\mathbf F\mathbf G)+O(n)\) and, for any fixed \(\xi>0\),
\[
 \left|\sum_i\beta_i(\mathbf F^2)_{ii}\right|
 \le \xi\Gamma+O_\xi(n\lambda(d_s+h_s)).
\]
\end{lemma}
\begin{IEEEproof}
Set \(\mathbf D=\lambda \mathbf G-\mathbf F^2\).
For \(x>0\) the quantity \(\phi(x)=2zx-z^2-2\lambda x+\lambda^2\)
equals \((x-\lambda)^2\) below the cap and \(2\lambda x-3\lambda^2\)
above it. In both cases \(\phi(x)\ge0\) and
\[
 \frac{(\lambda x-z^2)^2}{x}\le 2\lambda \phi(x) .
\]
Below the cap the left side is \(x\phi(x)\). Above it,
\(|\lambda x-z^2|\le\lambda x\) and \(2\phi(x)\ge\lambda x\).
Moreover \(\Gamma=\sum_{x>0}\phi(x)+(M-\operatorname{rank}\mathbf G)\lambda^2\ge0\).
Writing \(\mathbf G^+\) for the inverse on the range and zero on its orthogonal
complement gives \(\operatorname{tr}(\mathbf D\mathbf G^+\mathbf D)\le2\lambda\Gamma\).
With \(\mathbf D_{ii}^2\le \mathbf G_{ii}(\mathbf D\mathbf G^+\mathbf D)_{ii}\) by Cauchy--Schwarz,
\[
 \left|\sum_i\beta_i \mathbf D_{ii}\right|
 \le \left(2\lambda\Gamma\sum_i\beta_i^2 \mathbf G_{ii}\right)^{1/2}.
\]
Also \(\sum_i\beta_i \mathbf G_{ii}=O(n(d_s+h_s))\) by the diagonal formula.
Young's inequality and the bound on \(\sum_i\beta_i^2\) now give
the claim for \(\mathbf F^2=\lambda \mathbf G-\mathbf D\).
Since \(0\preceq \mathbf F\preceq \mathbf G\), the entries of \(\mathbf F\) are bounded.
In \(2NA_s=\sum_{i\ne j}\mathbf F_{ij}(\mathbf R_{ij}-1)\), restoring the
diagonal costs \(O(n)\). The constant and row terms then vanish
since \(\mathbf F\mathbf1=0\).
\end{IEEEproof}

\begin{lemma}[Second moment]\label{lem:pair-variance}
For the test in Lemma~\ref{lem:pair-spectrum} and any fixed \(\xi>0\),
\begin{align*}
 NV_s &\le \tfrac B2\operatorname{tr}(\mathbf F^2)+\xi\Gamma\\
 &\quad +O_\xi\big(n+\lambda^2+n\lambda(d_s+h_s+\sqrt{J_s})\big).
\end{align*}
\end{lemma}
\begin{IEEEproof}
\emph{Equal bits.}
On regular reports, the common test value on equal pairs has magnitude
at most \(C(y^\top \mathbf F y+n)/n^2\). Both the block of ones and the block
of zeros have sum \(y^\top \mathbf F y\) since \(\mathbf F\mathbf1=0\). Removing the
diagonal costs \(O(n)\), and the likelihoods of equal pairs sum to
order \(n^2\). Also
\[
 \begin{aligned}\mathbb E_s (y^\top \mathbf F y)^2&
 \le 2H^2 n\lambda\int y^\top \mathbf F y\,d\nu
 \\ &=2H^2n\lambda\operatorname{tr}(\mathbf F\mathbf G)/\gamma^2
 =O(n^2\lambda^2).\end{aligned}
\]
Thus equal pairs on regular reports contribute to \(V_s\) at most
\(O(M^{-2}+n^{-2})\).
On regular reports \(b(E)\) is bounded below by a positive constant,
so \(|\kappa-1|\le C\sum_{(i,j)\in E}|b_{ij}-a_{ij}|\).
With \(W_{ij}=(b_{ij}-a_{ij})/c_{ij}-f^*_{ij}/B\), Cauchy--Schwarz gives
\[
 \sum_E|b_{ij}-a_{ij}|
 \le\Big(\sum_E c_{ij}W_{ij}^2\Big)^{1/2}
   +B^{-1}\Big(\sum_E c_{ij}(f^*_{ij})^2\Big)^{1/2}.
\]
Averaging on the regular event and using Jensen's inequality gives
\[
 \eta_s:=\mathbb E_s[\mathbf1_{\rm reg}|\kappa-1|]
 =O(\sqrt{J_s}+M^{-1}+n^{-1}).
\]
On irregular reports the contribution of equal-bit pairs to \(NV_s\)
is \(O(h_s\operatorname{tr}(\mathbf F^2))=O(n\lambda h_s)\) by
\(Nc_{ij}=O(1)\) and \(\mathbf F^2\preceq2\lambda \mathbf G\).

\emph{Different bits.}
Let \(\mathcal M_{ij}=\{y_i\ne y_j\}\), \(m_0=\int d\nu\),
\(m_i=\int y_i\,d\nu\) and \(m_{ij}=\int y_i y_j\,d\nu\).
The equal-bit contribution to \(N\mathbb E_s a_{ij}=1\) changes
by \(O(h_s+\eta_s)\) if we replace \(a_{ij}\) by \(b_{ij}\),
using \(a_{ij}=\kappa b_{ij}\) on regular reports and
\(Na_{ij},Nb_{ij}=O(1)\) elsewhere. Thus
\begin{align*}
 N\mathbb E_s[b_{ij}\mathbf1_{\mathcal M_{ij}}]
 &=HL(m_i+m_j-2m_{ij}),\\
 N\mathbb E_s[a_{ij}\mathbf1_{\mathcal M_{ij}}]
 &=1-H^2m_{ij}-L^2(m_0-m_i-m_j+m_{ij})\\
 &\quad +O(h_s+\eta_s).
\end{align*}
Since \(2p(1-p)HL=1-p^2H^2-(1-p)^2L^2=B\),
substitution of the conditional moments gives
\begin{align*}
 N\mathbb E_s[b_{ij}\mathbf1_{\mathcal M_{ij}}]
 &=B+\frac{HL(1-2p)}{\gamma}(\beta_i+\beta_j)\\
 &\quad-\frac{2HL}{\gamma^2}\mathbf G_{ij}+O(h_s),\\
 N\mathbb E_s[a_{ij}\mathbf1_{\mathcal M_{ij}}]
 &=B+\frac{(1-p)L^2-pH^2}{\gamma}(\beta_i+\beta_j)\\
 &\quad-\frac{H^2+L^2}{\gamma^2}\mathbf G_{ij}+O(h_s+\eta_s).
\end{align*}

Both coefficients of \(\mathbf G_{ij}\) are negative. Writing \(\mathbf F_{ij}=\langle u_i,u_j\rangle\) and \(\mathbf G_{ij}=\langle w_i,w_j\rangle\) gives
\[
 \sum_{i,j}\mathbf F_{ij}^2\mathbf G_{ij}
 =\Big\|\sum_i u_i\otimes u_i\otimes w_i\Big\|^2\ge0 .
\]
Thus the terms in \(\mathbf G_{ij}\), summed against \(\mathbf F_{ij}^2\)
over \(i<j\), contribute at most \(O(n)\) after removing the diagonal.
The constant \(B\) contributes at most \(B\operatorname{tr}(\mathbf F^2)/2\). For the row terms use
\[
 \sum_{i<j}(\beta_i+\beta_j)\mathbf F_{ij}^2
 =\sum_i\beta_i\big((\mathbf F^2)_{ii}-\mathbf F_{ii}^2\big).
\]
Apply Lemma~\ref{lem:pair-spectrum} with tolerance \(\xi/(1+|c_1|)\), where \(c_1\) is the row coefficient for \(c=(2b+a)/3\).
Use \(\operatorname{tr}(\mathbf F^2)\le2\lambda\operatorname{tr}\mathbf G=O(n\lambda)\)
for the error terms. Adding the equal-bit contribution proves the bound.
\end{IEEEproof}

\paragraph*{Averaging over states}
Multiply Lemma~\ref{lem:pair-test} by \(2NB\). By
Lemmas~\ref{lem:pair-spectrum} and~\ref{lem:pair-variance},
with \(\xi=B/4\) and a constant \(C\) depending only on \(p,q\),
\begin{align*}
 4NBd_s&\ge4NA_s-(2/B)NV_s+2NBJ_s\\
 &\ge 2\lambda\operatorname{tr}\mathbf G-M\lambda^2
       +\tfrac12\Gamma+2NBJ_s\\
 &\quad-C\big[n+\lambda^2+n\lambda(d_s+h_s+\sqrt{J_s})\big].
\end{align*}
Since \(Cn\lambda\sqrt{J_s}\le NBJ_s+C^2 n^2\lambda^2/(4NB)\),
the last square root costs \(O(\lambda^2)\) after using the positive term in \(J_s\).
Also \(2\lambda\operatorname{tr}\mathbf G-M\lambda^2=n^2\sigma^4/M+O(n\lambda h_s)\).
Drop the nonnegative terms and use
\(n\lambda\mathbb E h_S=O(\sqrt n\lambda)=O(n+\lambda^2)\) to obtain
\[
 (4NB+Cn\lambda)\mathbb E d_S
 \ge n^2\sigma^4/M-O(n+\lambda^2).
\]
Since \(n\lambda/N=O(M^{-1})\) and \(\lambda^2/N=O(M^{-2})\),
division and \(\mathbb E d_S\le\Delta_{\rm pairs}\ln2\) yield
\[
 \Delta_{\rm pairs}\ge A_*/M-O_{p,q}(M^{-2}+n^{-1}).
\]

\paragraph*{Upper bound for balanced columns}
For \(M\ge3\), before conditioning on acceptance, fix the column weights \(s,t\).
The number \(J\) of addresses at which both columns contain a one is hypergeometric with mean \(st/M\) and
\[
 \begin{aligned}&\mathbb E(J-st/M)^3\\
 &\quad=\frac{st(M-s)(M-t)(M-2s)(M-2t)}{M^3(M-1)(M-2)}=O(M).\end{aligned}
\]
Counting ordered \(j\)-tuples in the overlap gives \(\mathbb E(J)_j=(s)_j(t)_j/(M)_j\) for \(1\le j\le3\)
in falling factorials, yielding both moments. The variance is \(O(M)\).
Integrating the hypergeometric tail bound of Appendix~\ref{app:bank-concentration} gives a fourth central moment of \(O(M^2)\).
Each pattern deviation \(h_z-t_z\) is a signed copy of
\((J-st/M)/M\) plus a deterministic \(O(M^{-1})\) rounding term.
Thus the expectation of each signed cubic product of deviations is
\(O(M^{-2})\), and \(\mathbb E\max_z|h_z-t_z|^4=O(M^{-2})\).
For a singleton all deviations are \(O(M^{-1})\).
Rejection has probability \(O(M^{-2})\) once the number of addresses
exceeds a sufficiently large multiple of \(\ln n\), so the bounds
persist on acceptance.

Near the reference frequencies, the divergence in nats at a given state,
\(\sum_z h_z w'_z\ln(w'_z/w_z)\), has bounded derivatives through
order four because each \(h_z\) and \(w'_z\) stays strictly positive.
The Taylor expansion gives \(e+e^2/(2b_r)\) plus a homogeneous cubic in the deviations and a remainder of order \(O(\max_z|h_z-t_z|^4)\). Both corrections average to \(O(M^{-2})\). The linear term has zero mean and the
conditional second moment is \(\sigma^4/M+O(M^{-2})\) for pairs
and \(O(M^{-2})\) for singletons. Here \(b_2=B\), \(b_1=1\).
The simulation bound proves \(\sup_\pi\Delta_\pi\le A_*/M+O(M^{-2})\).
The bound also holds for a suitable fixed collection with fresh uniform coordinate permutations. Choose an accepted collection whose average simulation
divergences for singletons and pairs sum to at most their expected sum.
Hence the uniform pair prior is within
\(O_{p,q}(M^{-2}+n^{-1})\) of the worst prior for either construction.

\section{A weighted count for the 124-bit bound}\label{app:count}
Let \(U\) be the collector's setup, \(A\) the client's reply and \(Z=(U,A)\) the exchange of \(d_0+b\) bits. A report is regular if it contains at least \(k\) ones and \(k\) zeros. Under exact reporting and the original privacy bound, two regular reports possible at the same exchange differ by at most \(k-1\) positions in each direction (proof of Proposition~\ref{prop:setup}).

For \(k=2\), let \(\mathcal F_z\) be the family of regular reports possible at \(z\), each identified with its set of ones. For \(y\in\mathcal F_z\) of weight \(w\), we claim \(|\mathcal F_z|\le h_y=2+\max(w,n-w)\). Every other set arises from \(y\) by deleting, adding or swapping one element. Deletions and additions cannot coexist. Without swaps this already gives the bound. Any two swaps share the removed or added element. They form a star between the set and its complement, allowing at most \(\max(w,n-w)\) swaps. Each swap permits only the deletion of its removed element or the addition of its new element. Since the two cannot coexist, this adds at most one report.

Mark \(y\) if it contains every other member of some family \(\mathcal F_z\) to which it belongs. Each family marks at most one report, so at most \(C=2^{d_0+b}\) reports are marked. Fix a regular report \(y\). At each \(z\) producing it, equality in the privacy bound fixes the maximum and minimum of \(P(z\mid x)\) over inputs as \(H^2c_z,L^2c_z\), independently of \(y\). Exactness for a pair of ones in \(y\) gives
\[
 \alpha_z=\frac{c_z P(y\mid z)}{Q(y)},\qquad
 \sum_{z:y\in\mathcal F_z}\alpha_z=1 .
\]
For unmarked \(y\), each such \(z\) can produce a regular report \(y'\) with a one outside \(y\). Since at most one position is deleted, \(y'\) also shares a one with \(y\). The pair \(x\) of these positions is mixed in \(y\) and has two ones in \(y'\). Using \(P(z\mid x)=H^2c_z\) and \(P(z'\mid x)\ge L^2c_{z'}\) elsewhere in \(P_x(y)/Q(y)\) gives \(HL\ge\alpha_z H^2+(1-\alpha_z)L^2\). Thus \(\alpha_z\le L/(H+L)<1/2\), so each unmarked report requires at least three distinct exchanges.

We count incidences between regular reports and exchanges. At \(n=128\), the bound on family size is \(h_y=66+|w-64|\). Assign weight \(1/h_y\) to each incidence involving \(y\), so the incidences at any one exchange have total weight at most one. Let \(S_0=\sum_{y\ {\rm regular}}1/h_y\) and let \(S_m\) be the sum over marked reports. Each marked report occurs at least once and \(S_m\le C/66\). Since \(|\mathcal F_z|\le h_y\) for every \(y\in\mathcal F_z\),
\[
 3S_0-2S_m\le\sum_z\sum_{y\in\mathcal F_z}1/h_y\le C .
\]
Consequently
\[
 \frac{2^{128}}{72}-\frac{258}{66}
 \le S_0\le \frac C3\left(1+\frac2{66}\right).
\]
The left inequality follows from Jensen's inequality on the uniform cube since \(h_y=66+|w-64|\) and \(\mathbb E|w-64|\le\sqrt{32}<6\), after removing 258 irregular reports. Hence \(C>2^{123}\), so \(d_0+b\ge124\).


\end{document}


\markboth{Supplementary Material}{Bang and Lee: Compressed Randomized Response}
\maketitle
\section*{Proofs and Numerical Bounds}
\noindent For the 128-bit Randomized Aggregatable Privacy-Preserving Ordinal Response (RAPPOR) channel with 32 addresses, the same bounds hold for the domain of all singletons and pairs and for pairs alone. We measure the minimax excess in millionths of a bit per report.
\[
 \boxed{7.99388\le10^6F_{128,32}\le9.43075}
\]
\paragraph*{Model}

Let \(n=128,\ M=32,\ p=19/32,\ q=21/32\).
The full input domain consists of singletons and unordered pairs of positions. The restricted domain contains just the pairs.
Set \(H=q/p,\ L=(1-q)/(1-p),\ \gamma=H-L,\ N=\binom n2\),
\(Q=\operatorname{Ber}(p)^{\otimes n}\) and
\(v_x(y)=\prod_{i\in x}v_i(y)\), where \(v_i=L+\gamma y_i\).
A fresh state \(S\) independent of \(X\) and an address \(A\) produce the transcript
\(T=(S,A)\) and the deterministically decoded report \(Y=d(T)\). Require exactly
\(P_x(y)=Q(y)v_x(y)\) for every input and transcript likelihood ratios at most
\(R=H^2/L^2\) for every ordered pair of inputs. The objective in bits is
\[
 F_{n,M}=\inf_{\mathcal C}\sup_\pi\Delta_\pi(\mathcal C),\qquad
 \Delta_\pi=I_\pi(X;T\mid Y).
\]
The infimum allows arbitrary public randomness.

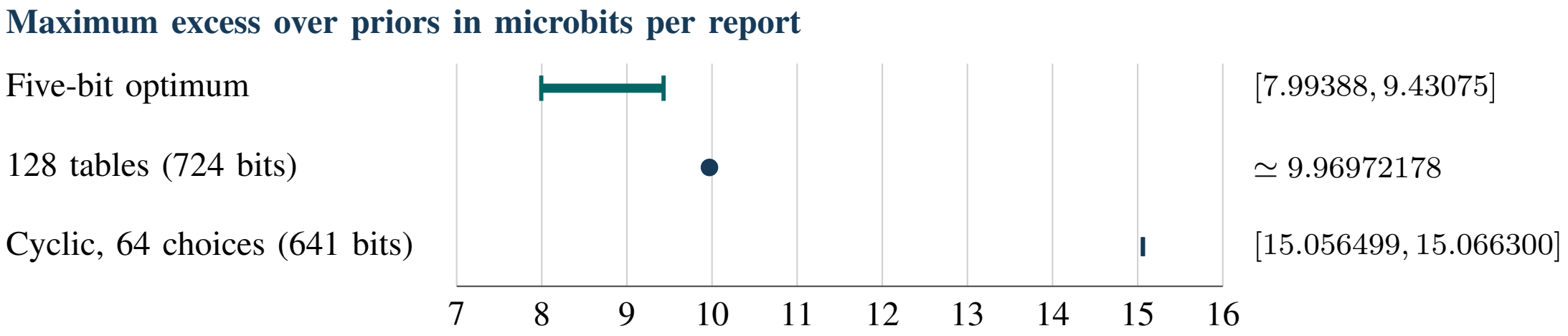
\begin{figure}[!ht]
\centering
\begin{tikzpicture}[x=.785cm,y=.73cm,font=\small]
\definecolor{navy}{RGB}{22,58,88}
\definecolor{greenline}{RGB}{0,102,100}
\node[anchor=west,font=\bfseries\small,text=navy] at (1.55,3.75) {Maximum excess over priors in microbits per report};
\foreach \xx in {7,8,...,16}{
 \draw[black!18,thin] (\xx,.45)--(\xx,3.26);
 \node[below] at (\xx,.42){\xx};
}
\draw[black!70] (7,.45)--(16,.45);
\node[anchor=west] at (1.55,2.95) {Five-bit optimum};
\node[anchor=west] at (1.55,1.95) {128 tables (724 bits)};
\node[anchor=west] at (1.55,.95) {Cyclic, 64 choices (641 bits)};
\draw[greenline,line width=2.4pt] (7.99388,2.95)--(9.43075,2.95);
\foreach \xx in {7.99388,9.43075} \draw[greenline,line width=1.1pt] (\xx,2.79)--(\xx,3.11);
\draw[navy,line width=1pt] (9.969721774,1.95)--(9.969721778,1.95);
\fill[navy] (9.969721778,1.95) circle[radius=2.3pt];
\draw[navy,line width=1pt] (15.056499,.95)--(15.066300,.95);
\foreach \xx in {15.056499,15.066300} \draw[navy,line width=.95pt] (\xx,.83)--(\xx,1.07);
\node[anchor=west,font=\footnotesize] at (16.2,2.95) {$[7.99388,9.43075]$};
\node[anchor=west,font=\footnotesize] at (16.2,1.95) {$\simeq9.96972178$};
\node[anchor=west,font=\footnotesize] at (16.2,.95) {$[15.056499,15.066300]$};
\end{tikzpicture}
\caption{The first interval bounds the five-bit optimum. Each of the other two encloses the worst excess of a particular protocol. The 128-table protocol in Part M.5 differs from the 136-table construction in Part C. The last row uses the penalized table and 64 cyclic permutations. Markers can be wider than the intervals. Setup costs in parentheses exclude the five-bit reply.}
\label{fig:finite-summary}
\end{figure}

\paragraph*{Guide}
For Proposition 3, Parts A--D and L.3 give the information bounds and Part J gives the weight constraints. Appendix D of the paper proves the 124-bit bound. Parts E and F treat reply length and public relabeling. The proof of Theorem 3 combines the upper bound in Appendix B-C of the paper with Parts G and H. Part I examines the leading coefficient for fixed \(k\). Part K covers relaxed privacy, Part L compares leakage measures and gives additional bounds, and Part M describes the experiments. Figure~\ref{fig:finite-summary} compares the bound for five bits with two other protocols.

\paragraph*{Reproduction}
We plan to release the tables, certificates and verification programs at \url{https://github.com/dku-kevin/compressed-rr-artifact}. Follow the installation instructions in the README and run \texttt{python -B reproduce.py} from the repository root. Run \texttt{python -IB checks/run\_checks.py} for finite identities used in the asymptotic proofs and \texttt{python -IB checks/examples.py} for the examples in Parts K and L. The reproduction guide describes the scope and inputs of the Lean checks in Part L.6.

The authors used OpenAI ChatGPT for literature searches, mathematical  checks, code and drafting.

\clearpage
\section{Posterior test for the lower bounds}
\noindent Under the uniform prior on pairs, let \(a=P_{X\mid S,Y}\), \(b=P_{X\mid Y}\),
\(Z=N^{-1}\sum_{i<j}v_i v_j\). Then \(b_{ij}=v_i v_j/(NZ)\), \(P_Y=QZ\), and
\(\Delta_\pi\ln2\ge\mathbb E D_{\rm nat}(a\|b)\) by the chain rule, since \(S,Y\) are functions of the transcript.
Write \(b(f)=\sum_{i<j}b_{ij}f(i,j)\) and similarly for \(a\).
Call \(y\) regular when \(2\le w=|y|\le n-2\).
On a regular report \(Y=y\), comparing any pair of ones with any pair of zeros attains the original privacy bound.
The slack is nonnegative and integrates to zero on this event, so it vanishes almost surely for all such comparisons simultaneously.
Thus \(a_{ij}/b_{ij}\) is constant over pairs with matching bits.
To obtain \(f^*\), replace the values of a test \(f\) on these pairs by their common \(b\)-weighted average. This preserves both posterior means. Leave \(f\) unchanged on irregular reports.

\paragraph*{A quadratic bound}
For any test \(\mathcal T\) depending on \(S,Y\), compare \(a\) to the law proportional to
\(b_{ij}e^{-\mathcal T_{ij}}\). Nonnegativity of the divergence gives
\(D_{\rm nat}(a\|b)\ge-a(\mathcal T)-\ln b(e^{-\mathcal T})\).
For a test \(f_s\) of mean zero under the uniform prior at each public state, \(\mathbb E a(f_s^*)=0\)
by independence of \(X,S\). If \(b(f_s)-f_s^*\le K_0\) pointwise and \(0<\lambda K_0<3\), taking \(\mathcal T=\lambda f_s^*\) gives
\begin{equation}
 \Delta_\pi\ln2\ge\lambda\mathbb E b(f_s)
 -\eta\mathbb E b((f_s^*)^2),\qquad
 \eta=\frac{\lambda^2}{2(1-\lambda K_0/3)}.
 \label{eq:finite-private-test}
\end{equation}
Indeed, for \(\xi=\lambda[b(f_s)-f_s^*]\), \(b(\xi)=0\) and
\(e^\xi\le1+\xi+\xi^2/[2(1-\lambda K_0/3)]\)
by Taylor's theorem for negative arguments. For nonnegative arguments the same bound follows from \(j!\ge2\cdot3^{j-2}\) for \(j\ge2\).
Thus \(\ln b(e^\xi)\le\eta b((f_s^*)^2)\).

Part D applies~\eqref{eq:finite-private-test} at four address counts. For the sharper five-bit bound, Part B returns to the variational inequality above and retains third moments.

\section{A five-bit lower bound from weighted column moments}
\begingroup
\newcommand{\EA}{\mathbb E_a}
\newcommand{\EI}{\mathbb E_i}
\newcommand{\EIJ}{\mathbb E_{ij}}
\newcommand{\ES}{\mathbb E_s}
\newcommand{\MA}{\mathbf1_{\rm match}}
\newcommand{\MI}{\mathbf1_{\rm mix}}
\newcommand{\MM}{\mathcal M}
\newcommand{\TTT}{\mathcal T}
\newcommand{\TUT}{\mathcal U}
\newcommand{\Btag}[1]{\tag{B.#1}}
\newcommand{\sgp}{\sigma'}
\newcommand{\BigPsi}{\mathcal P}
\noindent
\textbf{Claim.} For the uniform prior on pairs and at most 32 addresses,
every exact protocol meeting the original transcript privacy bound satisfies
\(10^6\Delta_\pi>7.99388\). This also applies on the full domain by restricting
the protocol to pairs. Part D gives a weaker bound of \(6.704349\) at this
address count. Part J uses the stronger bound proved here.

We first change measure so that the report has independent bits. At a fixed public state, the
weighted columns of the report table give a test for the posterior divergence. The leading
term comes from the second moments of the columns. To control the error, we retain third
moments with repeated address indices. Three tests cover different ranges of the same
state statistics. We combine them into a single function of report weight before averaging.
Section B.6 specifies the finite rational checks separately from the derivation.
All terminating decimals in this proof denote exact rationals.

\subsection{Posterior bound and choice of test}
In Part A, \(a,b\) denoted posterior laws. Here \(a\) indexes addresses and \(b=HL\). Put
\[
\begin{gathered}
 r=31,\quad g=H-L,\quad b=HL,\quad h=H^2,\\
 U=H^2+L^2,\quad c=1-2p,\quad \tau=1/r,\quad m=1/(n-1).
\end{gathered}
\]
Use both orders of a pair with equal probability. Write
\(\langle F\rangle=n^{-2}\sum_{i\ne j}F_{ij}\) and use
\(\EI,\EIJ\) for uniform averages over columns with replacement, including the diagonal.
Let \(y_{ai}\) denote bit \(i\) at address \(a\), padding the table with unused rows if needed. Set
\[
 p_a=\EI y_{ai},\quad l_a=p_a(1-p_a),\quad c_a=1-2p_a,\quad m_a=L+gp_a,\quad
 m_{aij}=(L+gy_{ai})(L+gy_{aj}).
\]
We use \(m_{aij}\) for the entries of the array \(m_{a\cdot\cdot}\), denoted below by \(M_a\).

\paragraph*{Change of measure}
Divide the transcript law under the pair prior by
\(Z(y_a)=n\langle M_a\rangle/(n-1)\).
The resulting measure has total mass one and report marginal \(Q\), because
the original marginal is \(Q(y)Z(y)\). Addresses with identical reports remain separate outcomes.
Write \(\ES\) for the new state average and \(\EA\) for the new conditional address
average, with weights \(\rho_a\). In particular \(np_a\) has law
\(\operatorname{Bin}(n,p)\) under \(\ES\EA\), even when its law within the state is different.

Use the test of Part A with the posterior conditioned on \(T=(S,A)\).
The same zero-slack argument justifies the star operation for this posterior.
Take symmetric arrays \(f,G\) and a scalar \(t'>0\) determined by the state,
with \(\langle f\rangle=0\). Let \(t>0\) be fixed and let \(\chi_a\) depend on the pair
and the decoded report alone. Write \(\bar G=n\langle G\rangle/(n-1)\). For
\(\mathcal V_a=t'f^*-t\chi_a+(t')^2G^*/6\), the variational inequality in Part A gives
\begin{align*}
 \frac{n-1}{n}(\ln 2)\Delta_\pi
 &\ge \ES\EA\left[
 t\langle M_a\chi_a\rangle-\frac{(t')^2}{6}\bar G\langle M_a\rangle
 +\left\langle M_a(1-e^{-\mathcal V_a})\right\rangle\right].
 \Btag{1}
\end{align*}
Indeed, the two starred arrays have actual posterior means averaging to \(0,\bar G\)
given the state under the original law, by independence of the input and state. The mean of \(t\chi_a\)
is fixed by the prescribed channel. Apply \(-\ln u\ge1-u\) to the exponential
average under the report posterior and then change measure. Keeping \(t\chi_a\)
fixed is what permits us to vary \(t'\) from state to state.

\paragraph*{Columns and scalar parameters}
Fix a state and define
\[
\begin{gathered}
 \ell=\EA l_a,\quad \ell_0=p(1-p)(n-1)/n,\quad
 \lambda=\tau\ell,\quad\lambda_0=\tau\ell_0,\\
 d=\ell/\ell_0,\quad u_*=(\tau-m)\ell_0,\quad t=\frac{2(.0574)}{n\lambda_0}.
\end{gathered}
\]
Here \(d\) is a scalar. In the 32-dimensional address space put
\begin{align*}
 X_i&=(\sqrt{\rho_a}(y_{ai}-p_a))_a,\quad
 v=(\sqrt{\rho_a}c_a)_a,\quad w=(\sqrt{\rho_a}m_a)_a,\\
 C&=\EI X_iX_i^\top,\quad \TTT=\EI X_i^{\otimes3},\quad
 K_{ij}=X_i^\top X_j,\quad d_i=v^\top X_i=K_{ii}-\ell,\quad s_i=w^\top X_i .
\end{align*}
The last identity for \(d_i\) follows by squaring a centered bit.
We have \(\EI X_i=0,\ \|X_i\|\le1,\ \operatorname{tr} C=\ell\).
Set \(e=w/\|w\|\), \(\Pi=I-ee^\top\), \(E=C-\lambda\Pi\), and
\[
 x=\|E\|_F,\qquad y=(\EI s_i^2)^{1/2},\qquad z=\|v-cw\|,\qquad
 \eta_0=e^\top C e\le y^2/L^2 .
\]
Thus \(x\) measures the departure of \(C\) from \(\lambda\Pi\), \(y\) the variation along \(w\), and \(z\) the deviation of the row weights from \(np\).
Since \(\Pi\) has rank \(r\) and \(\operatorname{tr}E=0\),
\[
 z^2=(H+L)^2\EA(p_a-p)^2,\qquad
 C_2=\operatorname{tr}(C^2)=\tau\ell^2+x^2-2\lambda\eta_0.
 \Btag{2}
\]
Write \(J_a=\langle M_a\MA\rangle\). Completing the square in
\(h p_a^2+L^2(1-p_a)^2\) and deleting the diagonal gives
\(J_a\ge j_0=b^2/U-h/n>0\). Take \(\chi_a=-u_*\) on mixed entries
and \(\chi_a=U l_a u_*/J_a\) on matching entries.

\paragraph*{Three choices of scale}
Let \(\alpha=1/(n-2)\), \(a'=\alpha v+\beta w\), \(a_i=(a')^\top X_i\) and take
\[
 f_{ij}=K_{ij}+a_i+a_j+m\ell,\qquad
 u=m\ell+(t/t')u_*,\qquad G_{ij}=(K_{ij}+a_i+a_j+u)^2 .
\]
Then \(\langle f\rangle=0\). The square defining \(G\) agrees with
\((f-(t/t')\chi_a)^2\) on mixed entries. Put
\(\xi=1.013,\ \omega=1.25,\ \tau_\xi=m+(\tau-m)/\xi\).
The tests below overlap. The last one uses a larger coefficient of \(s_i\) and
a slightly larger scale in the region where we can control the resulting error.
\begin{center}
\begin{tabular}{@{}lcllll@{}}
\toprule
Test & \(\beta\) & \(t'\) & \(u\) & Range & \(\delta\)\\
\midrule
Unscaled & .019 & \(t\) & \(m\ell+u_*\) & \(x\le .085\) & 1.05\\
Scaled & .019 & \(t/d\) & \(\lambda\) & \(\ell\ge.19,\ x\le.085\) & 1.06\\
Central & .069 & \(\xi t/d\) & \(\ell\tau_\xi\) &
 \(\ell\ge.212,\ x\le.004,\ z\le.24\) & 1.06\\
\bottomrule
\end{tabular}
\end{center}
For \(x>.085\) we use the simpler test in B.4. We select parameters to make
the scalar inequalities in B.6 hold throughout their respective ranges. The
argument requires only feasibility at the specified values.

\paragraph*{A common quadratic estimate}
Put \(A_\infty=\alpha+\beta H\) and \(F=1+2A_\infty+1/(4r)\). Since
\(|a_i|\le A_\infty\), \(0<u\le 1/(4r)\) and \(|K_{ij}|\le1\), the exponent is
bounded in absolute value by
\[
 t'F+t u_*\max(1,U/(4j_0))+(t'F)^2/6.
\]
Substitution gives a bound of .14 for the unscaled test and .165 for the
other two. We may therefore average the starred tests on the matching class
even for exceptional rows of weight \(0,1,127,128\), provided we deduct one per
exceptional row in (B.1) at the end. Indeed the exponential term changes by
at most \(h[(1-.165)^{-1}-(1-.165)]<1\).

In each state put
\begin{align*}
 S_f&=\EA\langle M_a f\rangle,\quad
 \MM=\EA\langle\MI G\rangle,\quad A_G=\EA\langle M_a(G-\bar G)\rangle,\\
 V^2&=\EA\left\langle M_a\MA\big(f-(t/t')\chi_a+t'G/6\big)\right\rangle^2 .
\end{align*}
For mixed entries use \(e^{-v_0-v_0^2/6}\le1-v_0+v_0^2/3\) for all real \(v_0\).
The log ratio of the two sides, right over left, is zero at the origin and has
derivative \(v_0^3/[9(1-v_0+v_0^2/3)]\). For matching entries use
\(e^{-v_0}\le1-v_0+\delta v_0^2/2\) since
\(1/(1-|v_0|/3)\le\delta\) on the stated ranges. The matching exponent
is constant on that class, with denominator \(J_a\). In units of \((t')^2 b/2\),
the state contribution in (B.1), before the exceptional deduction, is at least
\[
 \mathcal B=\frac{2S_f}{t'b}-\MM+\frac{A_G}{3b}-\frac{\delta V^2}{j_0 b}.
 \Btag{3}
\]
In particular the mixed square contributes \(-2\MM/3\) directly and
\(-\MM/3\) when the linear \(G\) term on the matching class is written
as a sum over all entries minus the mixed entries.

\subsection{Reducing the state bound to scalar inequalities}
For a local bound \(R\ge\lambda+x\ge\|C\|_{\rm op}\), splitting \(v=(v-cw)+cw\) gives
\[
 \|d_i\|_{L^2(i)}\le D=\sqrt R\,z+|c|y,\qquad
 \|a_i\|_{L^2(i)}\le T_0=\alpha\sqrt R\,z+|\alpha c+\beta|y .
\]
We bound the terms in (B.3) with these two linear forms.

\paragraph*{Linear term}
Use \(\EA m_{aij}=\|w\|^2+g(s_i+s_j)+g^2K_{ij}\).
The contribution of the constant vanishes. Deleting the diagonal in the two remaining
terms, and using \(\EI d_i=\EI s_i=0\) and \(1+2\alpha=n\alpha\), gives
\[
 S_f/g^2=C_2-m\ell^2-\frac{1+2\alpha}{n}\EI d_i^2
        -\frac{2\beta}{n}\EI d_i s_i+\frac{2\beta(1-2/n)}g\,y^2 .
 \Btag{4}
\]

\paragraph*{Mixed pairs}
The fraction \(H_{ij}=\EA\MI=2\ell+d_i+d_j-2K_{ij}\) is zero on the diagonal.
For a vector \(v'\), write \(\TTT(v')=\EI[(v')^\top X_i]X_iX_i^\top\).
Expand \(\MM=\EIJ H_{ij}G_{ij}\), using
\(\EIJ K_{ij}^3=\|\TTT\|_F^2\) and
\(\EIJ a_iK_{ij}^2=\langle\TTT(a'),C\rangle_F\). With \(v'=v-4a'\),
\begin{align*}
 \MM={}&(2\ell-4u)C_2+2\ell u^2-2\|\TTT\|_F^2
    +2\langle\TTT(v'),C\rangle_F\\
   &+4v^\top C^2a'+4u\EI d_i a_i+\EIJ H_{ij}(a_i+a_j)^2 .
 \Btag{5}
\end{align*}
Put
\[
 Z_\beta(\ell)=\big[(1-4\alpha)\sqrt{1-4\ell}+4\beta H\big]^2\ge\|v'\|^2,
 \qquad \TUT=2\|\TTT\|_F^2-2\langle\TTT(v'),E\rangle_F .
\]
Split \(C=\lambda I-\lambda ee^\top+E\) inside the Frobenius product.
For the identity term use
\(\operatorname{tr}\TTT(v')=\EI (d_i-4a_i)d_i\).
The projection term has absolute value at most \(2\lambda\sqrt{Z_\beta(\ell)}\,\eta_0\)
because \(|(v')^\top X_i|\le\sqrt{Z_\beta(\ell)}\).
Together with \(0\le H_{ij}\le1\) this yields
\[
 \MM\le (2\ell-4u)C_2+2\ell u^2+2\lambda D^2+
 D_0 DT_0+2\lambda\sqrt{Z_\beta(\ell)}\,\eta_0+2T_0^2-\TUT.
 \Btag{6}
\]
For the unscaled test \(D_0=8\lambda+4R+4u\) suffices by
\(|v^\top C^2a'|\le RDT_0\). For the other tests use the cancellation
\[
 2\lambda\operatorname{tr}\TTT(v')+4v^\top C^2a'+4u\EI d_i a_i
 =2\lambda\EI d_i^2+4v^\top C(C-\lambda I)a'+4(u-\lambda)\EI d_i a_i .
\]
The spectrum of \(C\) lies in \([0,\lambda+x]\). Applying Cauchy--Schwarz
to \(C^{1/2}v,C^{1/2}a'\) therefore gives \(D_0=4(\max(\lambda,x)+\lambda-u)\).

\paragraph*{Quadratic correction}
Set \(B_i^K=\mathbb E_j K_{ij}^2,\ B_i=\mathbb E_j[\mathbf1_{\{i\ne j\}}G_{ij}]\)
and \(B=\EI B_i\). The standard deviations of \(B_i^K,B_i\) over \(i\) are bounded, respectively, by
\[
 b_K=\lambda D+\tfrac12 x+\lambda y/L,\qquad
 b_F=b_K+2D/n+(4/n+2R+2u+2A_\infty)T_0 .
\]
Indeed \(B_i^K=X_i^\top C X_i=\lambda(\ell+d_i)-\lambda(e^\top X_i)^2+X_i^\top E X_i\).
Use \(\EI\|X_i\|^4\le\ell\le1/4\) and \(\EI(e^\top X_i)^4\le\eta_0\).
For the central test replace \(x/2\) by \(\sqrt{.52R}\,x\). In this region
\(\|X_i\|\le p+z/(H+L)\le\sqrt{.52}\) by the triangle inequality about \(p\).
Thus \(\EI(X_i^\top E X_i)^2\le.52\operatorname{tr}(CE^2)\le.52R x^2\).
With the diagonal included, \(B_i-B_i^K\) would be
\(2X_i^\top Ca'+(u+a_i)^2+\mathbb E_j a_j^2\), with standard deviation
at most \((2R+2u+2A_\infty)T_0\). Removing the diagonal adds at most \(2(D+2T_0)/n\)
since \(|G_{ii}-(\ell+u)^2|\le2|d_i+2a_i|\) by the bounds on \(K_{ii},a_i,u\).

The identities
\begin{align*}
 A_G&=2g\EI s_i B_i+g^2(\langle K G\rangle+m\ell B),\\
 \EIJ K_{ij}G_{ij}&=\|\TTT\|_F^2+2u C_2+4\EI a_i B_i^K+2(a')^\top C^2a'
\end{align*}
follow by expansion. In the diagonal correction use
\begin{align*}
 \EI K_{ii}G_{ii}
 &=\ell(\ell+u)^2+2(\ell+u)\EI d_i(d_i+2a_i)
  +\EI K_{ii}(d_i+2a_i)^2\\
 &\le \ell(\ell+u)^2+(3\ell+2u+1)D^2+4(2\ell+u+1)DT_0+4T_0^2 ,
\end{align*}
where \(0\le K_{ii}\le1\). With \(j_*=g^2/(3b)\) it follows that
\begin{align*}
 \frac{A_G}{3b}\ge{}&
 -\frac{2g}{3b} y b_F+j_*\left[\|\TTT\|_F^2+2u C_2+m\ell B-4T_0 b_K\right]\\
 &-\frac{j_*}{n}\left[\ell(\ell+u)^2+(3\ell+2u+1)D^2+
           4(2\ell+u+1)DT_0+4T_0^2\right].
 \Btag{7}
\end{align*}
In fact \(\EIJ G_{ij}=C_2+u^2+2\EI a_i^2\). Using (B.2) and
\(\EI G_{ii}=(\ell+u)^2+\EI(d_i+2a_i)^2\) yields
\[
 \tau\ell^2+u^2-2\lambda y^2/L^2-
 \frac{(\ell+u)^2+(D+2T_0)^2}{n}\ \le B\le\
 \tau\ell^2+u^2+x^2+2A_\infty T_0 .
 \Btag{8}
\]

\paragraph*{Matching pairs}
Fix \(a\) and put \(\nu_i=y_{ai}-p_a\),
\(Q_a=\EIJ\nu_i\nu_j K_{ij},\ D_a=\EI\nu_i d_i,\ S_a=\EI\nu_i s_i\).
After removal of \(\beta(s_i+s_j)\) the off-diagonal row sums of \(f\) vanish,
because \(-(\ell+d_i)+(n-2)\alpha d_i+(n-1)m\ell=0\).
The two within-class sums of this remaining array therefore both equal its
pairing with \(\nu_i\nu_j\). Using \(\nu_i^2=l_a+c_a\nu_i\) when removing
the diagonal gives
\begin{align*}
 \langle M_a\MA(f-(t/t')\chi_a)\rangle
 &= U[Q_a-u l_a-\alpha c_aD_a]+\beta B'_a S_a,\\
 B'_a&=2[h(p_a-1/n)-L^2(1-p_a-1/n)],\qquad |B'_a|\le2h .
\end{align*}
The root mean squares of \(D_a,S_a\) are at most \(\sqrt R D,\sqrt R y\)
by the operator bound on the Gram matrix \(\mathcal K=(K_{ij}/n)_{ij}\).
By Cauchy--Schwarz, \(\EI\nu_i^2=l_a\le1/4\) and \(\EA\nu_i\nu_j=K_{ij}\) give
\[
 \EA(Q_a-\lambda l_a)^2
 \le\tfrac14\operatorname{tr}[\mathcal K(\mathcal K-\lambda I)^2]
 =\tfrac14\operatorname{tr}[C(C-\lambda I)^2]
 \le\tfrac14(\sqrt R\,x+\lambda y/L)^2.
\]
Here \(C,\mathcal K\) have the same nonzero spectrum, and \(C-\lambda I=E-\lambda ee^\top\).
With \(\langle M_a\MA G\rangle\le h B\), this proves
\[
 V\le U\left[\tfrac12\sqrt R\,x+\tfrac{\lambda y}{2L}
 +|\lambda-u|/4+\alpha\sqrt R D\right]+2h\beta\sqrt R\,y+t'h B/6 .
 \Btag{9}
\]
Thus the choice \(u=\lambda\) removes a mismatch in the linear term.

\subsection{Lower bounds from the diagonal of the third moment}
We seek bounds in terms of the row weights \(i_a=np_a\).
For a generic weight \(i=0,\ldots,n\) write
\[
 \ell_i=(i/n)(1-i/n),\quad
 c_i=1-2i/n,\quad \mu_i=L+gi/n,\quad Z_i'=(H+L)^2(i/n-p)^2 .
\]
Thus \(l_a=\ell_{i_a},\ c_a=c_{i_a},\ m_a=\mu_{i_a}\) and \(\EA Z'_{i_a}=z^2\).
The indices \(a\) and \(i_a\) distinguish an address from its weight.
Let \(f_i=(|c_i|\ell_i)^{2/3}\), \(\underline f_i=10^{-12}\lfloor10^{12}f_i\rfloor\),
\(L_T(s)=.115^2(3s-2\cdot.115)/1024\) and \(L_i=L_T(\underline f_i)\).
Since \(\TTT_{aaa}=\rho_a^{3/2}c_a l_a\), convexity and the tangent to the cube at .115 give
\[
 \|\TTT\|_F^2\ge\sum_a(\rho_a f_{i_a})^3\ge
 (\EA f_{i_a})^3/1024\ge L_T(\EA f_{i_a})\ge\EA L_{i_a}.
 \Btag{10}
\]
All \(f_i<.211\) by cubing and comparing the 129 rational values. Denote \(L_T(.211)\) by \(L_{\max}\).

\paragraph*{Unscaled test}
On a rectangle with endpoints \(\ell_\pm,x_\pm\), use \(\theta=\max(.34,Z_\beta(\ell_-)/2)\).
Cauchy--Schwarz in (B.6) gives
\[
 \TUT+\theta x^2\ge (2-Z_\beta(\ell)/\theta)\|\TTT\|_F^2 .
\]
The coefficient is nonnegative and at least the convex function \(2-Z_\beta(\ell)/.34\).
Let \(\gamma_0,\kappa_0\) be the value and slope of this convex function at \(\ell_0\).
Then
\[
 \TUT\ge -\theta x^2+\gamma_0\EA L_{i_a}
                    -\kappa_0 L_{\max}(\ell_0-\ell)_+.
 \Btag{11}
\]
For a nonpositive \(\EA L_{i_a}\) this uses only nonnegativity.
Otherwise apply the tangent line and (B.10). A lower positive enclosure of
\(\gamma_0\) and an upper enclosure of \(\kappa_0\) suffice in both cases.

\paragraph*{Scaled test}
Here \(\ell\ge.19\). Choose \(k_0=.32\) if \(\ell<.20,\ x\le.017\) and .28
otherwise. Take \(\theta=k_0d\). Completing the square leaves
\[
 \TUT+\theta x^2=2\|\TTT-v'\otimes E/2\|_F^2+
                    (\theta-\|v'\|^2/2)x^2 .
 \Btag{12}
\]
The last coefficient is nonnegative by the interval checks below.
For \(x\le.017\) we retain the diagonal terms. Fix \(a\) and write \(i=i_a\),
\(W=\|w\|^2,\ e_a'=E_{aa}\). For \(\ell_i>0\), the identity
\(C_{aa}=\rho_a\ell_i=\lambda(1-\rho_a\mu_i^2/W)+e_a'\) gives
\[
 C_{aa}=B_i'(\lambda+e_a'),\qquad
 B_i'=\frac{\ell_i}{\ell_i+\lambda\mu_i^2/W}.
\]
Hence
\[
 \TTT_{aaa}-v'_a e_a'/2
 =\sqrt{\rho_a}\left[c_i B_i'\lambda+
      \big(c_i(B_i'-1/2+2\alpha)+2\beta\mu_i\big)e_a'\right].
\]

Use the 60 intervals \([l,h_0]\) of width .001 covering \([.19,.25]\).
Since \(\ell\le(\EA p_a)(1-\EA p_a)\),
\[
 W_-= \big[L+g(1-\sqrt{1-4l})/2\big]^2\le W\le H^2 .
\]
Bound \(B_i'\) from below by \(B_-\) using \((\ell,W)=(h_0,W_-)\)
and from above by \(B_+\) using \((l,H^2)\). Put
\begin{align*}
 M_i'&=\max_{B'\in\{B_-,B_+\}}|c_i(B'-1/2+2\alpha)+2\beta\mu_i|,\\
 R_i&=\min(1,(h_0/r+.017)/\ell_i),\qquad
 \epsilon_0=k_0l/\ell_0-Z_\beta(l)/2 .
\end{align*}
Here \(\rho_a\le R_i\) by the diagonal identity. In each interval the check gives
\(\epsilon_0>0\), with \(k_0=.32\) below .20 and .28 elsewhere.
Using
\(2\rho(A+B'u)^2+\epsilon_0 u^2\ge 2\rho A^2/(1+2\rho(B')^2/\epsilon_0)\)
and \(\lambda/d=\lambda_0\), we bound the \(a\)-th diagonal contribution
in (B.12), divided by \(d^2\), from below by
\[
 \rho_a\,\frac{2 c_i^2\lambda_0^2 B_-^2}{1+2R_i(M_i')^2/\epsilon_0}.
\]
For \(P_i\) take the minimum of the fraction over all intervals and the cap
\(P_{\max}=.000106^2/(4\cdot.000108)\), rounded down to a multiple
of \(10^{-16}\). Set \(P_i=0\) if \(\ell_i=0\). This proves
\[
 \TUT\ge-k_0 d x^2+d^2\EA P_{i_a}\qquad (x\le.017).
 \Btag{13}
\]
For \(x>.017\), the check \(k_0\ell_-/\ell_0>Z_\beta(\ell_-)/2\)
in B.6 still gives \(\TUT\ge-k_0 d x^2\). We charge \(d^2P_{\max}\)
when comparing this estimate with a target that includes \(d^2\EA P_{i_a}\).

\subsection{A bound common to the unscaled and scaled tests}
Normalize by \(t^2 b/2\), so that the state contribution before the exceptional
deduction is at least \((t'/t)^2\mathcal B\). Write
\[
\begin{gathered}
 \sigma=\frac{2g^2}{tb},\quad j_*=\frac{g^2}{3b},\quad t_G=j_*(4\ell_0)^2,\\
 B_0=.000000045,\quad B_2=.00020,\quad B_4=.004,\quad b_*=\frac{.342\cdot.17}{n^2}.
\end{gathered}
\]
For \(\xi'=1\) or \(1.013\) set \(a=m+(\tau-m)/\xi'\) in the following expression only:
\begin{align*}
 C_{\xi'}=(\xi')^2\ell_0^2\Bigg[
  &\frac{\sigma}{\xi'}(\tau-m)+\ell_0\bigg(-2\tau+4\tau a-2a^2\\
  &+j_*\left[2\tau a-\frac{(1+a)^2}{n}
     +m\left(\tau+a^2-\frac{(1+a)^2}{n}\right)\right]\bigg)\Bigg].
 \Btag{14}
\end{align*}
The subscript \(1\) denotes the scaled test. The origin of this coefficient is
the part of (B.3) independent of \(x,y,z\), after using (B.4), (B.6)--(B.8).
Before conversion of units this part is
\[
 \frac{\sigma d}{\xi'}(\tau-m)\ell^2-(2\ell-4u)\tau\ell^2-2\ell u^2
 +j_*\left[2u\tau\ell^2-\frac{\ell(\ell+u)^2}{n}
      +m\ell\left(\tau\ell^2+u^2-\frac{(\ell+u)^2}{n}\right)\right].
\]
Putting \(u=a\ell\) and multiplying by \((\xi'/d)^2\) gives \(d C_{\xi'}\).
The term \(j_*\|\TTT\|_F^2\) in (B.7) additionally yields
\(t_G\EA L_{i_a}\) in fixed units by (B.10), since \((\xi'/d)^2\ge(4\ell_0)^2\).
This contribution is distinct from \(\TUT\) in (B.6).

Define the target
\[
 \BigPsi=C_1d-B_0-B_2z^2-B_4 z^4+
           \EA(P_{i_a}+t_G L_{i_a})-.019(.195-\ell)_+ .
 \Btag{15}
\]
We will obtain \(\BigPsi\) in every state, with a further \(b_*\) if \(x>.004\)
or \(\ell<.19\). The allowance below .195 accommodates small \(\ell\),
where division by \(d\) is unsuitable.

\paragraph*{Choice of constants}
After restoring the factor \(t^2b/2\), the first term in (B.14) is linear
in \(t\) and the remaining terms are quadratic. The coefficient .0574 in \(t\)
balances this gain against the loss while keeping the exponential estimate in B.1 valid.
The scale \(t/d\) cancels \(\lambda-u\) in (B.9). Increasing it by a factor
of \(1.013\) in the central region reintroduces a small mismatch, but increases
the weight of the repeated tensor entries in B.5 by \(\xi^2\). Increasing
\(\beta\) from .019 to .069 strengthens the positive \(y^2\) term in (B.4)
at the cost of larger errors in (B.6)--(B.9). We use the larger value only
with the tighter bound on \(\|X_i\|\). Finally, \(\omega=1.25\) increases
both the allowance for diagonal error in (B.19) and the quartic penalty in
(B.20). The minimum in (B.22) accounts for both costs.

\paragraph*{Scaled region}
For \(\ell\ge.19,\ x\le.085\) take the scaled test.
B.6 verifies \(\mathcal B\ge d^2(\BigPsi+b_*\mathbf1_{\{x>.004\}})\)
by cancelling (B.14) and using (B.13). The hinge term in (B.15)
is nonpositive and can be omitted for this comparison.

\paragraph*{Small \(\ell\)}
For the unscaled choice \(u=m\ell+u_*\) define
\[
 \psi(\ell)=\sigma(\tau-m)\ell^2-(2\ell-4u)\tau\ell^2-2\ell u^2,\qquad
 \psi_0=\psi(\ell_0),\quad\psi_1=\psi'(\ell_0),\quad A=|\ell-\ell_0|.
\]
For \(x\le .085\), B.6 verifies, using (B.11),
\begin{align*}
 \mathcal B\ge{}&\psi_0+\psi_1(\ell-\ell_0)-.0205 A^2-.00000260-B_2z^2-B_4z^4\\
 &+\gamma_0\EA L_{i_a}-\kappa_0 L_{\max}(\ell_0-\ell)_+ .
 \Btag{16}
\end{align*}
For \(\ell\le.19\) substitute \(L_T(0)\) for the average here and
bound \(P_i,L_i\) in (B.15) by \(P_{\max},L_{\max}\).
After cancellation the difference from \(\BigPsi+b_*\) is bounded below
by a concave quadratic in \(\ell\). Direct rational evaluation gives positive
values at 0 and .19.

\paragraph*{Large \(x\)}
For \(x\ge.085\) take \(t'=t\), replace the unscaled \(f\) by \(s f\)
with \(s=.36\), and set \(G=0\). The exponent has magnitude below .14.
Use the matching average only on regular rows. It decreases the weighted
square by Jensen's inequality. Put \(\epsilon=.15\),
\(P_{\rm h}=1.05h(1+\epsilon)s^2/b,\ C_{\rm h}=\sigma s-P_{\rm h}\)
and \(D_{\rm h}=(1+2\alpha)/n\).
Young's inequality separates \(sf\) from \(\chi_a\), with
\[
 \EA\langle M_a\chi_a^2\rangle\le(b/2+U^2/(16j_0))u_*^2,\qquad
 \EIJ f_{ij}^2\le C_2+\alpha^2/4+4\beta^2 y^2+(m/4)^2 .
\]
The latter uses \(\EI d_i^2\le\ell(1-4\ell)\le1/16\).
In (B.4) use \(|\EI d_i s_i|\le H/4\) and maximize
\(m\ell^2+D_{\rm h}\ell(1-4\ell)\) as a quadratic in \(\ell\).
By (B.2), \(C_2\ge x^2-y^2/(2rL^2)\). Both \(C_{\rm h}\) and
\(2\sigma s\beta(1-2/n)/g-4P_{\rm h}\beta^2-C_{\rm h}/(2rL^2)\)
are positive. The normalized contribution is therefore at least
\begin{align*}
 C_{\rm h}(.085)^2
 &-\sigma s\left[\frac{D_{\rm h}^2}{4(4D_{\rm h}-m)}+\frac{\beta H}{2n}\right]
 -P_{\rm h}\left[\alpha^2/4+(m/4)^2\right]\\
 &-\frac{1.05}{b}(1+1/\epsilon)(b/2+U^2/(16j_0))u_*^2
 > \frac{\psi_0}{4\ell_0}+P_{\max}+t_G L_{\max}+b_* .
\end{align*}
The last comparison is rational. Since \(0<C_1<\psi_0\), this exceeds \(\BigPsi+b_*\).
We may deduct the same exceptional mass here as elsewhere.

\paragraph*{Row weights}
Now put
\[
 F_i=C_1\ell_i/\ell_0-B_0-B_2 Z_i'-B_4(Z_i')^2+
         P_i+t_G L_i-.019(.195-\ell_i)_+ .
 \Btag{17}
\]
By Jensen's inequality, \(\EA F_{i_a}\le\BigPsi\). We next improve this
bound in the region where the scaled test gives no extra \(b_*\).

\subsection{A sharper third-moment bound for the central test}
When \(\ell\ge.212,\ x\le.004,\ z\le.24\), we can use all tensor entries
with two equal indices. Set \(\eta=.342,\ \kappa=1.75,\ M_*=.015\). Split
\[
 v'_a=\sqrt{\rho_a}\chi'_{i_a}+u_\parallel w_a,\qquad
 \chi'_i=(1-4\alpha)(c_i-c\mu_i),\quad u_\parallel=(1-4\alpha)c-4\beta .
\]
As in B.2, \(\|X_j\|^2\le.52\), whence
\[
 |\langle\TTT(w),E\rangle_F|
 =|\mathbb E_j s_j X_j^\top E X_j|\le y\sqrt{.52R}\,x .
\]
For \(T=\TTT_{abc'}\) off the full diagonal \(a=b=c'\), apply
\(2T^2-2TV'\ge\kappa T^2-4(V')^2\) with
\(V'=\sqrt{\rho_a}\chi'_{i_a}E_{bc'}\). The total loss from the last squares is
at most \(4(1-4\alpha)^2 z^2 x^2\). Discard \(\kappa T^2\) for three distinct indices.

\paragraph*{Repeated indices}
To bound \(\TUT+\eta\omega d^2x^2\), keep only the diagonal part of the added term.
For \(i=i_a\) the binary square identity gives
\(\TTT_{aab}=\sqrt{\rho_a}c_i C_{ab}\), including \(b=a\).
Counting all three placements of the distinct index \(b\), we are left with
\[
 \rho_a\left(2c_i^2 C_{aa}^2-2c_i\chi'_i C_{aa} e'_a
          +3\kappa c_i^2\sum_{b\ne a}C_{ab}^2\right)+\eta\omega d^2(e'_a)^2
 \Btag{18}
\]
per address. For \(\ell_i>0\) set
\[
 R'_i=\min(1,(1/(4r)+.004)/\ell_i),\qquad
 t_i=\min(c_i^2,M_*|c_i|/(R'_i\mu_i)).
\]
By the diagonal identity in B.3, \(\rho_a\le R'_i\) and
\(e_a^2=(1-B_i')(1+e'_a/\lambda)\).
Replace \(c_i^2\) by \(t_i\) in the sum over \(b\ne a\).
Expanding \(\sum_{b\ne a}(C_{ab}+\lambda e_a e_b)^2\ge0\) gives
\[
 \sum_{b\ne a}C_{ab}^2\ge
 2\lambda e_a^2 C_{aa}-\lambda^2 e_a^2(1-e_a^2)-2\lambda e_a(Ce)_a .
\]
Across any subset of addresses retaining this estimate, the last term costs at most
\[
 6\kappa\lambda M_*\sqrt{1-4\ell}\sqrt R\,y/L^2
\]
in (B.18). Indeed,
\(\|Ce\|^2\le R y^2/W\) and
\(\sum_a(\rho_a t_{i_a}e_a)^2\le M_*^2(1-4\ell)/W\) on that subset, with \(W\ge L^2\).

Write \(B'=B'_i\) locally. Substituting \(C_{aa}=B'(\lambda+e'_a)\) makes
the first two terms on the right equal to
\((1-B')(\lambda+e'_a)[B'\lambda+(1+B')e'_a]\).
After the preceding deduction, (B.18) is therefore bounded below by
\(\rho_a[\lambda^2 m_0+\lambda e'_a m_1+(e'_a)^2m_2]+\eta\omega d^2(e'_a)^2\), where
\begin{align*}
 m_0&=2c_i^2(B')^2+3\kappa t_i B'(1-B'),\\
 m_1&=4c_i^2(B')^2-2c_i\chi'_i B'+3\kappa t_i(1-B')(1+2B'),\\
 m_2&=2c_i^2(B')^2-2c_i\chi'_i B'+3\kappa t_i(1-B')(1+B').
\end{align*}

\paragraph*{Uniform bound at each weight}
For each of the 19 intervals \([l,h_0]\) of width .002 in \([.212,.25]\), let
\[
 \pi_\pm=(1\pm\sqrt{1-4l})/2,\qquad
 \pi_*=(h_0+.24^2/(H+L)^2-p^2)/c .
\]
By concavity, \(\pi=\EA p_a\in[\pi_-,\pi_+]\).
Expanding (B.2) gives \(c\pi=\ell+z^2/(H+L)^2-p^2\), so \(\pi\ge\pi_*\)
since \(c<0\). Also \(\operatorname{Var}_a(p_a)=\pi(1-\pi)-\ell\). Thus
\[
 W_-=\max\{(L+g\pi_-)^2,(L+g\pi_*)^2\}\le W
 \le W_+=(L+g\pi_+)^2+g^2(1/4-l)
\]
with positive bases. As in B.3, bound \(B'\) using \((h_0,W_-)\) and
\((l,W_+)\). Compute intervals \([m_{j,-},m_{j,+}]\) by interval addition
and multiplication, using the smaller endpoint value of the concave function
\(B'(1-B')\) for its lower bound in \(m_0\).
For \(\epsilon_i=\eta\omega(l/\ell_0)^2+R'_i\min(0,m_{2,-})>0\),
completion of the square in \(e'_a\) gives at least \(\rho_a d^2\) times
\[
 \mathcal D_i(l)=\lambda_0^2
 \left(m_{0,-}-\frac{R'_i\max(m_{1,-}^2,m_{1,+}^2)}{4\epsilon_i}\right).
\]
If \(\ell_i=0\), or if \(\epsilon_i\) or \(\mathcal D_i(l)\) is nonpositive
in any interval, set \(T'_i=0\) and use zero as a lower bound for (B.18) at each address of weight \(i\).
This is valid since completing the square in (B.18) leaves a coefficient of
\((e'_a)^2\) at least
\(\eta\omega(.212/\ell_0)^2-(1-4\alpha)^2(.24)^2/2>0\).
Otherwise take the minimum of \(\mathcal D_i(l)\) over the 19 intervals,
round down to a multiple of \(10^{-15}\), and cap at \(P_i+.0000013\) to obtain \(T'_i\).
Combining the estimates gives
\begin{align*}
 \TUT\ge{}&d^2\EA T'_{i_a}-\eta\omega d^2 x^2-4(1-4\alpha)^2x^2 z^2\\
 &-2|u_\parallel|\sqrt{.52R}\,xy
   -6\kappa\lambda M_*\sqrt{1-4\ell}\sqrt R\,y/L^2 .
 \Btag{19}
\end{align*}

\subsection{Finite verification of the three scalar bounds}
\noindent\textbf{Proposition B.1 (computer-assisted).}
Set
\[
 D_*=\frac{10^6 n\, t^2 b}{2(n-1)\cdot.693147180559946},\qquad
 \Delta_P=D_*(C_\xi-C_1).
\]
For the unscaled and scaled tests, respectively, (B.16) and
\(\mathcal B\ge d^2(\BigPsi+b_*\mathbf1_{\{x>.004\}})\) hold on the domains
in B.1. On its stated domain the central test satisfies
\begin{align*}
 \frac{\xi^2}{d^2}\mathcal B\ge{}& C_1 d-B_0-B_2 z^2-\xi^2\omega B_4z^4\\
 &+\EA(\xi^2 T'_{i_a}+t_G L_{i_a})+(.10z^2-.0009)/D_* .
 \Btag{20}
\end{align*}

\begin{IEEEproof}
\textit{Rounding and grids.}
Use rational arithmetic. Bound \(\sqrt v\) from above by
\(r_+(v)=10^{-12}(1+\lfloor\sqrt{\lfloor 10^{24}v\rfloor}\rfloor)\)
and from below by \(r_-(v)=r_+(v)-10^{-12}\).
For \(Z_\beta(l)\), square the expression with the upper root.
Use \(r_+(Z_\beta(l))\) in penalties involving its square root.
In (B.11), put \(s_0=(1-4\alpha)r_+(1-4\ell_0)+4\beta H\) and use
\[
 \gamma_0=2-s_0^2/.34,\qquad
 \kappa_0=\frac{4(1-4\alpha)s_0}{.34 r_-(1-4\ell_0)} .
\]
Use the upper root for both endpoints \(\pi_\pm\) and for \(W_-\) in B.3.
For (B.10), compute \(\underline f_i\) by comparing integer cubes against
\(10^{36}(c_i\ell_i)^2\). All other rounding of \(P_i,T'_i\) is as in B.3 and B.5.

For each test take all products of consecutive intervals on the two axes.
In the following lists \(a:s:b\) denotes the progression from \(a\) to \(b\)
with step \(s\). Let
\[
 X_*=\{.005,.006,.008,.01,.013,.017,.022,.029,.036,.045,.055,.068,.081,.085\}.
\]
\begin{center}\small
\begin{tabular}{@{}llr@{}}
\toprule
Test & Endpoints on the \(\ell\) and \(x\) axes, respectively & Rectangles\\
\midrule
Unscaled & \(0,.05,.10,.15,.20,.23,.24,.25\) & 140\\
 & \(0,.0002,.0005,.001,.002,.003,.004\), then \(X_*\) &\\
Scaled & \(.19:.001:.20\), then \(.202:.002:.25\) & 1190\\
 & \(0:.0001:.0016,\ .002,.0025,.003,.004\), then \(X_*\) &\\
Central & \(.212:.002:.25\) & 152\\
 & \(0:.0005:.004\)&\\
\bottomrule
\end{tabular}
\end{center}

\paragraph*{Forming the polynomial on a rectangle}
Use subscripts \(-,+\) for lower and upper endpoints, and put
\(R=\lambda_++x_+\), \(\sgp=2g^2/(t'b)\). Evaluate \(D,T_0,b_K,b_F\)
using upper endpoints for nonnegative coefficients and roots.
Leave \(x,y,z\) and, for the unscaled test, \(A\) as variables.
We lower bound the difference between the two sides in units of \((t')^2b/2\).
The following steps give a quadratic polynomial plus a positive multiple of \(z^4\).

\begin{enumerate}
\item
Combine (B.4) and (B.6) using (B.2). Apart from the terms depending only
on \(\ell\) and the tensor term \(\TUT\), the lower bound is
\begin{align*}
 &(\sgp_- -2\ell_+ +4u_-)x^2+
 \left[\frac{2\lambda_+}{L^2}\big(\min(0,2\ell_- -4u_+)-\sgp_+\big)
           +\sgp_-\frac{2\beta(1-2/n)}g\right] y^2\\
 &-\frac{\sgp_+}{n}[(1+2\alpha)D^2+2\beta D y]
 -2\lambda_+D^2-D_{0,+}DT_0
 -2\lambda_+r_+(Z_\beta(\ell_-))y^2/L^2-2T_0^2 .
\end{align*}
Use \(\lambda_+-u_+\) for the difference in \(D_{0,+}\) in the central test.
For the unscaled test, subtracting the tangent of \(\psi\) leaves a remainder
bounded below by
\[
 [\sigma(\tau-m)-2(2-4m)\lambda_0-(2\ell_+-4u_-)/r
                   -4m\lambda_0-2\ell_+m^2] A^2 .
\]
This follows by expanding \(\ell^2\) and \(u^2\) about \(\ell_0,\lambda_0\).
For the other two tests the terms depending only on \(\ell\) combine with
those of (B.7)--(B.8) as in (B.14).

\item
For \(\TUT\), cancel the terms involving the row averages in (B.11),
(B.13) or (B.19) against the target. In the unscaled case this leaves
\(-\theta x^2\). In the scaled case use \(k_0=.32\) if
\(\ell_-<.20,\ x_+\le.017\) and .28 otherwise. Check
\(k_0 d_-> Z_\beta(\ell_-)/2\), then add
\(-k_0d_+x^2-d_+^2P_{\max}\mathbf1_{\{x_+>.017\}}\).
For the central test add the four negative terms of (B.19) with upper
bounds on their magnitudes, using \(x_+^2 z^2\) in place of \(x^2 z^2\).

\item
From (B.7) include the terms in \(yb_F,T_0 b_K,D^2,DT_0,T_0^2\)
with upper endpoints on the magnitudes of the negative coefficients.
For the unscaled test discard \(\|\TTT\|_F^2,m\ell B\) and add
\[
 j_*\left[2u_-\tau\ell_-^2-4u_-\lambda_+y^2/L^2
                   -\ell_+(\ell_++u_+)^2/n\right].
\]
For the other tests use (B.10) for \(\|\TTT\|_F^2\) as in B.4.
After accounting for (B.14), the remaining lower bound from
\(2u C_2+m\ell B\), including the factor \(j_*\), is
\[
 -j_*\left[(4\lambda_+^2+2m\ell_+\lambda_+)y^2/L^2+
                m\ell_+(D+2T_0)^2/n\right] .
\]

\item
Subtract \(\delta V^2/(j_0 b)\) with the upper bound (B.9), using the upper
endpoints in (B.8) and \(x^2\le x_+x\) there. Use \(t'_+=t,t/d_-,\xi t/d_-\)
and \(|\lambda-u|\le(\tau-m)A,0,\lambda_+-u_+\), respectively.

\item
Complete the subtraction of the target by adding the following terms.
In the scaled case we drop the nonpositive hinge in (B.15). For the central
test direct calculation gives \(\Delta_P<0,\ .0009+\Delta_Pd_+>0\).
\begin{align*}
 \text{Unscaled}\quad&.0205A^2+.00000260+B_2z^2+B_4z^4 ,\\
 \text{Scaled}\quad&d_-^2(B_0+B_2z^2+B_4z^4)-d_+^2b_*\mathbf1_{\{x_+>.004\}},\\
 \text{Central}\quad&d_-^2(B_0+B_2z^2)/\xi^2+\omega B_4 d_-^2 z^4\\
 &+\big[(.0009+\Delta_Pd_+)d_-^2-.10 d_+^2 z^2\big]/(D_*\xi^2).
\end{align*}
\end{enumerate}

\paragraph*{Verifying positivity on a rectangle}
Eliminate \(y\), then \(A\) if present, then \(x\) by completing the square.
For a variable \(v\), check that its quadratic coefficient \(a_v>0\) and
replace \(a_v v^2+2b_v v\) by \(-b_v^2/a_v\). Just before eliminating \(x\),
replace \(x^2\) in the positive term by
\(\theta_x x^2+(1-\theta_x)x_-^2\), with \(\theta_x=1/10\) for the central
test and \(1/5\) otherwise. The result has the form
\(Q_4(z)=a z^4+b' z^2+2e'z+f'\), \(a>0\).

For the scaled and central tests, a lower endpoint for \(z\) is
\[
 z_*=\frac{H+L}{2}
 \max\{0,r_-(1-4\ell_+)-|c|,\ |c|-r_+(1-4\ell_-)\}.
 \Btag{21}
\]
This is the reverse triangle inequality for \(1-2p_a\) and the constant
\(c\) in \(L^2(\rho)\), using (B.2). Omit the last argument for the scaled test.
If \(Q_4,Q_4',Q_4''\) are nonnegative at \(z_*\), then \(Q_4\ge0\)
on \([z_*,\infty)\), since \(Q_4'''(z)\ge0\) there.

For all remaining cases, including the unscaled test, find a rational \(s\) with
\[
 B_s=b'+2as>0,\qquad B_s(f'-as^2)>(e')^2.
\]
This suffices by \(z^4\ge 2sz^2-s^2\) and completion of the square.
For the central test try \(s=0:.0001:.10\). For the others try 0 and then
at most 64 midpoints, starting from \([0,10]\). After a failed test at \(s\),
replace the lower endpoint by \(s\) if \(B_s\le0\) or \(B_s^2s<(e')^2\),
and the upper endpoint otherwise. Every quadratic coefficient \(a_v\) used in the elimination is positive.
On each of the 1,482 rectangles, either the endpoint check at \(z_*\)
or the bound using a rational \(s\) establishes \(Q_4(z)\ge0\) over the required range.
This establishes the three inequalities throughout the stated regions.
\end{IEEEproof}

\subsection{Averaging under the prescribed report law}
We must average across public states without assuming that weights within
a state follow the binomial law. Define the following increment at weight \(i\):
\begin{align*}
 J'_i=\min\Big\{&D_* b_*,\ .6(.03898-Z_i'),\\
   &D_*\big[\xi^2 T'_i-P_i-(\xi^2\omega-1)B_4(Z_i')^2\big]-.0009+.10 Z_i'\Big\}.
 \Btag{22}
\end{align*}
In every state the test can be chosen to give at least
\(\EA[D_* F_{i_a}+J'_{i_a}]\) in the units of \(D_*\), before the exceptional
deduction. Indeed, the expectation of the minimum is bounded above by that
of any one of its arguments.
\begin{itemize}
\item If \(x>.004\) or \(\ell<.19\), use B.4 with the first argument.
\item Otherwise, if \(\ell<.212\) or \(z>.24\), the second argument has
nonpositive expectation. For the former, (B.21) with \(\ell_+=.212\)
gives \(z^2>.03898\). For the latter, \(.24^2>.03898\). Thus B.4 suffices.
\item In the remaining region, the third argument replaces \(P_i\) by
\(\xi^2 T'_i\) and \(B_4\) by \(\xi^2\omega B_4\) in (B.17).
Use \(\EA Z'_{i_a}=z^2,\ \EA(Z'_{i_a})^2\ge z^4\), omit the nonpositive hinge
in the target and apply (B.20).
\end{itemize}
For \(W_0\sim\operatorname{Bin}(n,p)\) the resulting rational bound is
\[
 \mathcal R=\mathbb E[D_*F_{W_0}+J'_{W_0}]
 -\frac{2D_*}{t^2 b}\Pr(W_0\in\{0,1,127,128\}) .
\]
Here the change of measure in B.1 charges the exceptional mass just once,
independently of which test is used in a state. Summing the 129 terms with
probabilities \(\binom ni19^i13^{128-i}/32^{128}\) gives
\[
 7.993888564338\le\mathcal R<7.993888564339 .
\]
Finally, \(\ln2=2\sum_{j\ge0}3^{-(2j+1)}/(2j+1)\), with tail at most
\(9/(4\cdot3^{41})\) after 20 terms. This gives the upper bound
\(.693147180559946\) used in \(D_*\). Since \(\mathcal R>0\), (B.1) now gives
\(10^6\Delta_\pi\ge\mathcal R>7.99388\). Together with Part C this yields
\(9.43075/7.99388<1.18\).
\endgroup

\section{A five-bit protocol for both input sizes}
\noindent
The public state specifies one of 136 binary \(M\times n\) tables and an independent uniform permutation of its columns.
For the relabeled input \(x\), the client selects row \(r\) with probability \(g_{rx}/M\) and sends its address. The collector returns the row in the original coordinate order.
With the tables and encoder preinstalled, describing the public state takes
\(8+\lceil\log_2(128!)\rceil=725\) bits. The address takes five bits.

\paragraph*{Matching the report law}
The certificate stores a rational coefficient \(q_j\) and 128 column masks per table.
Bit \(r\) of a mask, starting at zero, gives the entry in row \(r\).
Table \(j\) has probability \(\lambda_j=q_j d_j/\sum_k q_kd_k\), where \(d_j\) is the corresponding entry of
\texttt{ratio} in \nolinkurl{bounds/upper/law.json}. Dividing \texttt{a}, \texttt{x}, \texttt{s} and \texttt{bit} by \(U=10^{46}\)
gives positive row parameters \(a_r,x_r,s_r\) and class parameters \(\beta_c\). We suppress the table index.
Write \(w\) for the row weight, \(b=HL\), and \(B_w=M\binom nw p^w(1-p)^{n-w}\).
Group inputs by size and by the number of ones they mark in a row. Sum \(g_{rx}\) within each group over all rows of weight \(w\), then average over tables with weights \(\lambda_j\). The singleton and pair totals must equal
\[
 B_w\big((n-w)L,\,wH\big),\qquad
 B_w\left(\binom{n-w}2 L^2,\,w(n-w)b,\,\binom w2 H^2\right)
\]
respectively, in increasing order of the number of marked ones. These are the totals under the original report law multiplied by \(M\). Matching them suffices because column permutations act transitively on input--report pairs with the same input size, report weight and number of marked ones.

\paragraph*{Pair probabilities}
For a pair \(e\), let \(I_{re}\) indicate that its bits differ in row \(r\), and put \(V_{re}=v_e-bI_{re}\).
Define provisional densities by
\[
 P_e=M-\sum_r a_rV_{re},\qquad
 C_e=P_e\Big/\sum_r x_r I_{re},\qquad
 g^0_{re}=a_rV_{re}+x_r I_{re}C_e .
\]
The verifier \nolinkurl{bounds/upper/verify.py} checks positive denominators and \(0.8<C_e<1.1\).
For each pair the densities sum to \(M\) over rows. To match the totals for two ones and two zeros, replace \(a_r\) on matching rows by
\[
 a'_r=a_r-\epsilon_w,\qquad
 \epsilon_w=\frac{\sum_{j,r:\,w_{jr}=w}\lambda_j a_{jr}-B_w}
 {\sum_{j,r:\,w_{jr}=w}\lambda_j}.
\]
For each pair, offset the total change by adjusting its mixed rows equally.
This moves each density by at most \(50A\), where \(A=\max_w|\epsilon_w|<10^{-45}\), since \(MH^2<50\).

\paragraph*{Matching the totals for mixed pairs}
Normalization fixes the total mass of mixed rows for each pair but leaves its allocation across weights to be determined. Moving mass between two mixed rows of the same table for the same input pair preserves normalization.

Join two distinct row weights when a column pair is mixed in a row of each weight in the same table. Each such choice of a column pair and two rows in table \(j\) contributes \(\lambda_j\) to the edge capacity. For weights \(i,k\) and intersection size \(z\), two rows share
\(z(n-i-k+z)+(i-z)(k-z)\) mixed column pairs.
The graph connects all weights from 1 through 127.
Construct a maximum-weight spanning tree by adding edges in decreasing capacity order and skipping cycles. Break ties by taking the lexicographically larger pair of ordered endpoints first. Root the tree at a vertex of maximum weighted degree in the original graph, breaking ties by the smallest index. Process the tree from the leaves to the root. Divide the difference between the child's current mixed total and its target by the capacity of the edge to the parent. For each occurrence counted on that edge, subtract this amount at the child and add it at the parent. This meets the child's target and preserves the sum for each column pair. The root then meets its target since the three pair targets sum to \(MN\) over all weights and both totals for matching bits are exact.

To bound the initial error at weight \(w\), compute the absolute difference between the provisional total and its target
with \(C_e\) rounded down to multiples of \(1/U\), then add
\[
 (400000A+10000/U)\sum_{j,r:\,w_{jr}=w}\lambda_j .
\]
Indeed a row has at most 4096 mixed pairs, each affected by at most \(50A+1.3/U\).
Add each child's bound to its parent's bound. If \(\tau\) is the largest ratio of a child's bound to the corresponding edge capacity,
each density moves by at most \(50A+31\tau<\delta=10^{-32}\), since a row has at most 31 partners.
The actual transfers use exact signed residuals.

\paragraph*{Singleton probabilities and privacy}
For each column \(i\), let \(c=2w+y_{ri}\) on row \(r\).
Choose \(\xi_i>0\) so the following entries sum to \(M\) over rows.
\[
 \min\big\{(1-10^{-29})a_rH^2,\,\xi_i x_r v_i\beta_c\big\}.
\]
Normalize over the remaining rows. Cap any entries above the threshold, fix them and repeat. Each step increases the multiplier on the remaining rows. The verifier checks that the remaining mass and denominator stay positive.
Round down to multiples of \(1/U\) and assign the missing units to row zero to obtain \(g^0_{ri}\).
Apply the same procedure to each connected component of the graph on classes \(c\). Each pair of rows in distinct classes for a common column contributes \(\lambda_j\) to the corresponding edge.
The verifier checks that every root has zero residual, each entry changes by less than \(\delta\), and both \(g^0_{ri}\pm\delta\) lie in \([(a_r+\delta)L^2,(a_r-\delta)H^2]\).
The provisional densities for mixed pairs lie more than \(0.01\) from either endpoint of \([a_rL^2,a_rH^2]\).
Hence all final densities belong to \([a'_rL^2,a'_rH^2]\), which proves the original privacy bound on the full domain.

\paragraph*{A common bound for all priors}
Let \(h_z(u)=u\ln(u/z)-u+z\). For a fixed transcript, the contribution to excess information in nats, before weighting by the public state probability and dividing by \(M\), is
\[
 \min_{s>0}\sum_x\pi_x h_{s v_x}(g_{rx}).
\]
Indeed the minimizing \(s\) is the ratio of the prior means of \(g_{rx}\) and \(v_x\).
Substitution gives the divergence between the input posteriors given the transcript and its report,
multiplied by the prior mean density. Evaluating at the same \(s_r\) for both input sizes gives an upper bound.
Averaging over permutations makes this bound constant within each size.
Thus for any prior assigning mass \(t\) to pairs, the excess information in nats is at most \((1-t)D_1+tD_2\),
where \(D_k\) averages \(h_{s_r v_x}(g_{rx})\) over tables, uniform rows and uniform size-\(k\) inputs.

\paragraph*{Numerical error bounds}
For pairs, with \(E_r=\sum_e V_{re}\) and \(Z_r=\sum_e v_e\), the provisional sum per table is
\[
 -MN+\sum_e P_e\ln(C_e/b)
 +\sum_r\left[s_r Z_r+a_rE_r\ln(a_r/s_r)
 +x_r\ln(x_r/s_r)\sum_e I_{re}C_e\right].
\]
This follows by summing the mixed logarithms first over rows. For singletons we sum \(h\) directly.
The verifier checks \(0.7<a_r,x_r,s_r<1.3\). All densities during the adjustments and all \(s_rv_x\)
lie between \(0.5\) and \(1.6\), so \(|h'_{s_rv_x}|<2\). Add \(2\delta\) to each provisional average.

For \(\ln(u/v)\) we use \(2\sum_{j=1,3,\ldots,61} z^j/j\) with \(z=(u-v)/(u+v)\), checking \(|z|\le1/8\).
In units of \(1/U\) the tail is below one. Rounding down \(z\) costs less than one unit, and computing its squared value with downward rounding costs less than two.
The error in any successive odd power is below four units, since \(4/64+2/8+1<4\).
Including division, the error in the logarithm is at most \((1+2\sum_{j=1,3,\ldots,61}(4/j+1))/U<200/U\).
For each of the three pair terms, the sum of the positive coefficients of the logarithms after normalization is at most one, since it counts a subset of the mass of the provisional law. The same holds for the singleton term.
Rounding \(C_e\) down in the last sum costs at most \(1.3/U\) after normalization, since \(|\ln(x_r/s_r)|<1\).
Thus \(10000/U\) covers arithmetic errors in either average.
Using the first 61 positive terms of \(2\operatorname{atanh}(1/3)\) as a lower bound on \(\ln2\) gives
\[
 10^6\max(D_1,D_2)/\ln2\le 9.430748841067405 < 9.43075 .
\]

\section{Lower bounds for four choices of \texorpdfstring{\(M\)}{M}}
For \(n=128\), \(p=19/32\), \(q=21/32\), use the uniform prior on pairs and the test inequality~\eqref{eq:finite-private-test} of Part A. A projection onto a subspace containing all centered reports gives a bound for \(M=8,16,32,64\). Part B sharpens the bound for \(M=32\).

\paragraph*{Choosing the test}
Let \(P_0=I-\mathbf1\mathbf1^\top/n\).
At each public state, choose a rank-\(M\) orthogonal projector
\(\Pi=UU^\top\) in \(\mathbf1^\perp\) whose range contains
\(P_0y\) for every supported report. There are at most \(M\) such
reports and \(M\le64\). Construct the orthonormal columns of \(U\)
by orthogonalizing these vectors in fixed order and completing with
projected coordinate vectors. Put
\begin{align*}
 \delta&=M/(n-1),& B&=\Pi-\delta P_0,\\
 d_i&=B_{ii}=\Pi_{ii}-M/n,& h&=(H+L)/(n-2).
\end{align*}
Take \(f_s(i,j)=2B_{ij}+h(d_i+d_j)\). It sums to zero since
\(B\mathbf1=0\) and \(\operatorname{tr}B=0\). Also
\(\|B\|_F^2=M(1-\delta)\).

For a report in the support, let \(J=\{i:y_i=1\}\), \(r=n-w\),
\(z=wr/n\), \(e=\sum_{i\in J}d_i\), and \(\xi=wM/n+e\).
Since \(0\le\Pi_{ii}\le1\) and \(\operatorname{tr}\Pi=M\),
\[
 e\in I_w=[\max(0,M-r),\min(w,M)]-wM/n .
\]
Write \(\gamma=H-L\). Expanding the test gives
\begin{align*}
 S_w(e)&:=\sum_{i<j}v_iv_j f_s(i,j)\\
 &=(1-\delta)\gamma^2 z\\
 &\quad+\gamma e\{h[(w-1)H+(r-1)L]-H-L\}.
\end{align*}
Indeed \(By=(1-\delta)P_0y\), \(\sum_i d_iv_i=\gamma e\)
and \(v_i^2=(H+L)v_i-HL\).
Since \(2\Pi-I\) is orthogonal, \(|2\Pi_{ij}|\le1\) for \(i\ne j\),
so \(f^*_{ij}\ge-1-2h\). Using \(Z\ge L^2\) and \(0\in I_w\),
we may take \(K_0=26/25\) in~\eqref{eq:finite-private-test}. It suffices to verify
\[
 1+2h+\frac{\max_{w,\,e\in I_w} S_w(e)}{NL^2}\le\frac{26}{25},
\]
which requires only the two endpoints for each weight since \(S_w\) is affine.

\paragraph*{Bounding the second moment}
For \(2\le w\le n-2\) define
\begin{align*}
 C_w(e)&=\xi-\xi^2/M-\delta(2-\delta)z/n,\\
 D_w(e)&=4C_w(e)-4h(1-\delta)(1-2w/n)e\\
 &\quad+h^2\max(w,r)M(1-\delta),\\
 E_w(e)&=(H^2+L^2)(1-\delta)z+(L^2-H^2)e\\
 &\quad+he[(w-1)H^2-(r-1)L^2],\\
 V_w(e)&=HL D_w(e)+
 \frac{E_w(e)^2}{H^2\binom w2+L^2\binom r2}.
\end{align*}
We claim \(\sum_{i<j}v_iv_j(f^*_{ij})^2\le V_w(e)\).
First sum over unordered mixed pairs. With
\(R=U^\top\operatorname{diag}(y)U\), we have \(\operatorname{tr}R=\xi\)
and
\[
 \sum_{\rm mix}\Pi_{ij}^2=\operatorname{tr}(R-R^2)\le\xi-\xi^2/M.
\]
As \(\Pi y=P_0y\), \(\sum_{\rm mix}\Pi_{ij}=-z\), so
\(\sum_{\rm mix}B_{ij}^2\le C_w(e)\).
The identity for \(By\) gives
\[
 \sum_{\rm mix} B_{ij}(d_i+d_j)=-(1-\delta)(1-2w/n)e.
\]
Also \(\sum_{\rm mix}(d_i+d_j)^2\le\max(w,r)\|B\|_F^2\),
since the cross term is \(-2e^2\). Thus \(D_w(e)\) bounds the sum of squares over mixed pairs. On each of \(J,J^{\rm c}\), the sum of
all entries of the corresponding principal block of \(B\) is
\((1-\delta)z\). Removing the diagonals gives \(E_w(e)\), the sum of \(v_iv_j f_s(i,j)\) over pairs
with matching bits. Replacing the test values on these pairs by their weighted mean gives the last term of
\(V_w(e)\). At the four irregular weights, the entrywise bound gives \(V_w(e)=NH^2(1+2\delta/n+2h)^2\).

\paragraph*{Rational certificate}
We minimize separately at each report weight before averaging.
The factor \(Z\) in \(P_Y=QZ\) cancels the posterior denominator.
For each admissible protocol, \eqref{eq:finite-private-test} gives, with
\(p_w=\binom nw p^w(1-p)^{n-w}\),
\[
 \Delta_\pi\ge\frac{\sum_{w=0}^n p_w
 \min_{e\in I_w}\{\lambda S_w(e)-\eta V_w(e)\}}{N\ln2}.
\]
For \(M=8,16,32,64\), use \(\lambda=0.210,0.110,0.050,0.018\),
respectively.
Evaluate the quadratic at both endpoints and, if it has an interior minimum, at its vertex. The script \texttt{sharp/finite.py} uses rational arithmetic, with \(\ln2<0.693147180559946\)
certified by the first 20 terms of \(2\operatorname{atanh}(1/3)\)
and a tail bounded by \(9/(4\cdot3^{41})\). Rounding down in units of
\(10^{-12}\) bits gives \(37199380\), \(17619854\), \(6704349\) and
\(1424857\), respectively. An independent verifier splits each interval at the proposed minimizer and subtracts the attained value from the quadratic. On each subinterval the resulting polynomial has nonnegative coefficients in the Bernstein basis of degree two. The basis functions are nonnegative, so the proposed minimum is exact.

\section{Reply length at minimum total communication}
Without shared randomness, the collector sends an input-independent \(d_0\)-bit setup \(U\) and the client returns a \(b\)-bit address \(A\). The parties may use independent private randomness. For equivalence on all nonempty inputs of size at most \(k\ge2\), Proposition 4 gives \(d_0+b\ge n\). We examine the reply length at equality.

\paragraph*{Structure at equality}
By the proof of Proposition 4, each exchange \(z=(U,A)\) of positive probability determines a unique report under equivalence. All \(2^n\) reports have positive probability. At \(d_0+b=n\), exchanges and reports are therefore in bijection. Each setup value \(u\) selects a cell \(C\) of \(2^b\) reports with mass \(P_x(C)=P(U=u)\) independent of \(x\). Conversely, given such a partition, the collector selects a cell according to its mass. The client draws a report from its original law conditional on that cell and sends the report's index within it. The report determines the exchange.

\paragraph*{A fair reference law}
Let \(p=1/2\). In the binary construction of Appendix A of the paper, the unshifted words form a linear subspace of dimension
\[
 r\le \lfloor k/2\rfloor\lceil\log_2(n+1)\rceil+(k\bmod2).
\]
Each word has equally many preimages under the linear map. Thus a uniform word in the subspace has \(k\)-wise independent fair bits. Each coset inherits this property. Since \(v_x\) averages to one on each coset, every coset has probability \(2^{r-n}\) under every input. The collector identifies a uniformly chosen coset in \(n-r\) bits and the client sends the index within it in \(r\) bits. For \(k=2,\ n=2^m-1\) with \(n\ge4\), the Rao bound gives \(r\ge m\), so this protocol simultaneously attains both minima.

\paragraph*{The historical RAPPOR parameters}
Now set \(n=128,\ k=2,\ p=19/32,\ q=21/32\). We show that \(d_0+b=128\) requires \(b\ge16\), even though a 12-bit reply is possible with free shared randomness. Let \(C\) be the cell containing the all-zero vector. Write \(a_i=\mathbf1\{e_i\in C\}\) and \(b_{ij}=\mathbf1\{e_i+e_j\in C\}\), where \(e_i\) is the \(i\)-th unit vector. For a singleton \(i\), reduce the integer \(32^n P_i(C)\) modulo 19. Every report with a one at an inactive position contributes a multiple of 19, leaving \(13^{n-1}(11+21a_i)\). Input independence implies that all \(a_i\) agree, say with \(a\). For a pair \(ij\) the residue is \(13^{n-2}(121+462a+441b_{ij})\). Equating the residues gives
\[
  -3-a+4b_{ij}\equiv0\pmod {19}.
\]
Since the indicators are binary, this forces \(a=b_{ij}=1\). Thus \(C\) contains every report of weight at most two.

For any singleton \(i\), every report outside \(C\) has ones at two or more inactive positions. Thus \(19^2\) divides \(32^nP_i(C^{\rm c})\). For a pair \(ij\), only weight-three reports containing both positions can contribute modulo \(19^2\). Each such term is \(21^2\cdot19\cdot13^{n-3}\), so input independence implies that their number outside \(C\) is divisible by 19. Of 126 possible triples containing \(ij\), at least \(126\bmod19=12\) belong to \(C\). Each triple contributes to three pairs. Consequently
\[
 2^b=|C|\ge1+128+\binom{128}2+4\binom{128}2=40{,}769>2^{15}.
\]
Hence \(b\ge16\) at equality. A 12-bit reply requires at least 129 bits in total.

\medskip
\numberwithin{equation}{section}
\section{Information bounds and guessing with public relabeling}
\label{app:selectors}
Fix the column labels or condition on a public permutation. Under the reference law \(R\), the public state has its prescribed distribution and the address is independent and uniform. The \emph{phase} of a column is the position of the bit read in the unshifted column. Absorb the common shift into the address as in Section V-E. The address and the 127 shifts relative to the first column are then in bijection with the 128 phases. Thus the phases are independent and uniform under \(R\).

\paragraph*{Fixed assignments}
Under \(R\) the report has law \(Q\). Write \(g_x=dP_{T|x}/dR\), \(z_x=v_x(Y)\), and let \(g_\pi,z_\pi\) be their prior averages. By the Kullback--Leibler (KL) chain rule, \(\Delta_\pi\) equals the mean simulation divergence using \(R(T\mid Y)\) minus the divergence from \(g_\pi\) to \(z_\pi\). Both densities lie in \([L^2,H^2]\). For \(V_\pi=\mathbb E_R(g_\pi-z_\pi)^2\), Taylor expansion of \(t\ln t\) bounds the subtracted term between \(V_\pi/(2H^2\ln2)\) and \(V_\pi/(2L^2\ln2)\).

For a pair \(x=\{i,j\}\), the difference \(g_x-z_x\) depends only on phases \(i,j\). Its mean under \(R\) is zero because both densities integrate to one. Disjoint pairs therefore have zero covariance. To compute \(V_\pi\) we need only the pair variances and the covariances of overlapping pairs. Evaluating the lower quadratic bound at a specified rational prior gives a lower bound on the maximum. A tangent plane to the concave upper quadratic bounds it from above on the entire simplex. We round the endpoints outward.

\subsection{Variance across pairs}
For a pair of columns \(e=\{i,j\}\), \(i<j\), let \(K_d\) denote the number of common ones at relative shift \(d\) and set \(u_d=K_d/32\). With \(c_d\) the weight of a mixed row in Section V-A, the simulation divergence is
\[
 U_e=\frac1{32}\sum_{d=0}^{31}2(p-u_d)c_d\log_2\frac{c_d}{HL}.
\]
Only mixed rows contribute. At phases \(s,t\) with \(d=t-s\bmod32\), the actual density minus the simulated density is
\[
 D_e(s,t)=(c_d-HL)\mathbf1\{\text{the two bits differ}\}.
\]
Under \(R\), \(D_e\) has mean zero. Let \(l_{e,i},l_{e,j}\) be its conditional means given the respective phases. Then \(D_e-l_{e,i}-l_{e,j}\) has conditional mean zero given either phase. Hence the residuals are orthogonal to every function of a single phase. Distinct residuals are also orthogonal, by independence for disjoint pairs and by conditioning on the shared phase for overlapping pairs. Denote their variances by \(d_e\). For prior masses \(w_e\) on pairs,
\begin{align}
 V(w)&=\mathbb E_R\left(\sum_e w_eD_e\right)^2\notag\\
 &=\sum_e w_e^2d_e+
   \sum_i\mathbb E_R\left(\sum_{e\ni i}w_e l_{e,i}\right)^2.
 \label{eq:vertex-energy}
\end{align}
For singletons the two densities agree, so only pairs enter the variance in the Taylor bounds above.

\subsection{Bounds for arbitrary priors}
Each public permutation relabels the input prior. Since it is independent of \((X,Y)\), excess information averages over these relabeled priors. An orbit \(o\) consists of all images of one pair. The averaged prior assigns each pair in \(o\) mass \(b_o/|o|\), where \(b_o\) is the prior mass of the orbit. Convexity bounds the average of \(V\) from below by its value at the averaged prior. We drop the nonnegative second term in~\eqref{eq:vertex-energy} and set
\[
 U_o=\frac{\sum_{e\in o}U_e}{|o|},\qquad
 C_o=\frac{\sum_{e\in o}d_e}{2H^2(\ln 2)|o|^2}.
\]
For every orbit in the experiment, \(C_o>0\). The lower Taylor bound on the divergence subtracted above gives, for every prior and \(\theta\ge0\),
\begin{align}
 \Delta_\pi&\le\sum_o (b_o U_o-C_ob_o^2)\notag\\
 &\le\theta+\sum_o\frac{(U_o-\theta)_+^2}{4C_o}.
 \label{eq:orbit-dual}
\end{align}
Completing the square gives the last line since \(\sum_o b_o\le1\). For a lower bound, take a prior uniform within each orbit with zero singleton mass. This prior is invariant under each permutation. The upper Taylor bound gives
\[
 \sup_\pi\Delta_\pi\ge \sum_e w_eU_e - V(w)/(2L^2\ln2)
\]
with both terms of~\eqref{eq:vertex-energy} retained.

Each certificate records \(\theta\) and one integer weight per orbit. We assign this weight to each pair in the orbit and normalize over all pairs. With \(z=(x-1)/(x+1)\), truncating the series for \(\ln x\) at \(2z^{61}/61\) leaves absolute error at most \(2|z|^{63}/[63(1-z^2)]\). We round \(U_o\) up and \(C_o\) down in~\eqref{eq:orbit-dual}. An independent rational check uses another logarithm series and verifies the group actions and both endpoints.

\subsection{Exact top-two accuracy}
For the ten-domain prior in Section V-B, the most probable domain always ranks first. A domain \(d\) can rank second only if \(\pi(d)H^2\ge\pi_{(2)}L^2\), where \(\pi_{(2)}\) is the second-largest prior probability. Four candidates remain for second place. Their maximum prior-weighted likelihood, averaged under \(R\), gives the contribution of the second guess. For each permutation and cohort, conditioning on the phases of the shared columns makes the four scores independent. The conditional distribution function of the maximum is therefore the product of the four conditional distribution functions. Summing over the shared phases and possible maxima gives exact rational probabilities. We average over the public permutations and 32 cohorts. With fixed labels this calculation recovers the gains in Table II.

\subsection{Excess information under the ten-domain prior}
Fix a cohort and a permutation. For domain \(d\), let \(g_d,z_d\) be the two densities defined at the beginning of Part F for its marked positions. The transcript depends on the domain only through these positions. With \(g=\sum_d\pi_dg_d,\ z=\sum_d\pi_dz_d\), exactness gives \(\mathbb E_R[g\mid Y]=z\). For \(f(x)=x\ln x\),
\[
 \Delta_\pi=\sum_d\pi_d U_d-\frac{\mathbb E_R[f(g)-f(z)]}{\ln2},
\]
where \(U_d=U_e\) for a pair \(e\) and zero for a singleton. All ten domains enter both terms, including those that cannot rank second. The reference distribution of \(z\) is invariant under the permutation.

Both densities lie in \([L^2,H^2]\). Write \(r=\max(1-L^2,H^2-1)<1\). In the expansion
\[
 f(1+v)=v+\sum_{j=2}^{14}\frac{(-1)^jv^j}{j(j-1)}+E(v),
 \qquad |E(v)|\le\frac{r^{15}}{14\cdot15(1-r)}\quad (|v|\le r),
\]
the linear terms have zero mean. The sum of the two remainder bounds divided by \(\ln 2\) is less than \(0.000122\) millionths of a bit.

To compute the moments, condition on the phases of columns shared by several domains. The remaining phases are independent across domains. For independent summands with moments \(A_j,B_j\), the moment of order \(j\) of the sum is \(\sum_{h=0}^j\binom jh A_hB_{j-h}\). We apply this identity first to the centered scores within each group of overlapping domains and then to the independent groups after averaging over shared phases. We cross-check the second moment against the variance formula above for every cohort and permutation.

For the penalized table, we average over the 32 public permutations within each cohort. Relative to bitwise exclusive-or (XOR) relabeling, the cyclic design increases both excess and top-two accuracy in 12 cohorts and decreases both in seven. In eight it increases excess and decreases accuracy, and in five it decreases excess and increases accuracy. The two excess intervals are disjoint in every cohort. These counts refer to the 32 specified cohorts, each with its own pair of hash functions.

\medskip
\section{Growing inputs with a fixed channel}
\label{sec:growing-lower}
\paragraph*{Notation and simulation bounds for Parts G--I}
We consider two input domains, the nonempty sets of size at most \(k\) and the \(k\)-sets alone, with \(2\le k\le n/2\). As in the paper, \(v_i(y)=L+(H-L)y_i\), \(H=q/p,\ L=(1-q)/(1-p)\), \(Q=\mathrm{Bern}(p)^{\otimes n}\), and \(P_x=Qv_x\) with \(v_x=\prod_{i\in x}v_i\). Write
\(\sigma^2=p(1-p)(H-L)^2\), \(g=1+\sigma^2\).
In each part, \(F_{n,M}\) refers to the stated \(p,q,k,n\) and requires the original privacy bound \((H/L)^k\) on transcript likelihood ratios.
If a simulator \(K\) given a report produces only transcripts that decode to that report, the chain rule gives, in bits,
\begin{equation}\label{eq:simulation-decomposition}
 \mathbb E_{x\sim\pi} D_{\rm KL}(P_{T\mid x}\|K P_x)
  =\Delta_\pi+D_{\rm KL}(P_T\|K P_Y).
\end{equation}

Under the uniform prior on \(k\)-sets, let
\[
 Z=\mathbb E_\pi v_X,\quad
 \mu_s=P_{Y\mid S=s},\quad \nu_s(y)=\mu_s(y)/Z(y),\quad
 r_x(s)=\int v_x\,d\nu_s-1 .
\]
Then \(\mathbb E\nu_S=Q\) and \(\int Z\,d\nu_s=1\).
Under the simulated law \(P_{X,Y}P_{S\mid Y}\), the marginal of \((X,S)\) has density \(1+r_X(S)\) relative to its actual product law.
Writing \(J(u)=u-1-\ln u\), data processing gives
\begin{equation}\label{eq:information-kl-lower}
 (\ln2)\Delta_\pi\ge \mathbb E J(1+r_X(S))
 \ge \psi((H/L)^k)\,\mathbb E r_X(S)^2 ,
\end{equation}
since \(\psi(u)=J(u)/(u-1)^2=\int_0^1 a/(1+a(u-1))\,da\)
is decreasing, with value \(1/2\) at one, and the density is bounded by \((H/L)^k\).

\paragraph*{Fixed channel}
Fix \(0<p<q<1\), let \(k\to\infty,\ k=o(n)\), and take
\(M\ge C_0 H^k\ln(en/k)\) for sufficiently large \(C_0\).
\begin{theorem}\label{thm:grow-new}
On either domain, for every fixed \(b>0\) and \(M\le n^b\),
\[
 F_{n,M}=\Theta_{p,q,b}(g^k/M).
\]
More generally, if \(\ln M=o(k\ln(n/k))\), then
\[
 \lim_{n\to\infty}\frac{\ln(MF_{n,M})}{k}=\ln g.
\]
Both lower bounds hold under the uniform prior on \(k\)-sets, even without a privacy constraint.
\end{theorem}

The lower bound uses the last few draws of a uniform input. We first control the negative terms that arise from sampling without replacement.

\paragraph*{Products sampled without replacement}
For even \(2\le d\le m/2\) and scores \(z_i\in[-1,1]\), the mean
product over all \(d\)-subsets of \([m]\) is at least
\(- (C d/m)^{d/2}\) for a numerical constant \(C\).
Negate all scores if needed so their mean \(\lambda\) is nonnegative.
Write \(e_t\) for the elementary symmetric polynomials, \(s_t=e_t/\binom mt\).
If \(\lambda\ge4\sqrt{d/m}\), Newton's identities give inductively
\(s_t\ge(\lambda/2)s_{t-1}>0\) up to \(d\).
Indeed, the base is \(s_1=\lambda\) and
\[
 t e_t=m\lambda e_{t-1}
       +\sum_{i=2}^{t}(-1)^{i-1}\Big(\sum_l z_l^i\Big)e_{t-i}.
\]
The induction bounds \(e_{t-i}/e_{t-1}\le(4d/(m\lambda))^{i-1}\).
The geometric sum of these bounds over \(i\ge2\) is at most \(\lambda/2\),
as \(4d/(m\lambda)\le\lambda/4\). This proves the step upon division
by \(t\binom mt\). If \(\lambda<4\sqrt{d/m}\), then on \(|w|=\sqrt{d/m}\),
\[
 \Big|\prod_i(1+wz_i)\Big|\le
 \exp(m\lambda|w|+m|w|^2/2)\le e^{9d/2},
\]
by \(1+x\le e^x\) applied to squared moduli. Cauchy's coefficient
bound and \(\binom md\ge(m/d)^d\) give the claim.

\paragraph*{Revealing the input one coordinate at a time}
Given the public state \(S=s\), write \(a_y=\mu_s(y)\). Draw the \(k\) elements of \(X\) uniformly without replacement. Let \(\mathcal F_t\)
be the sigma field generated by \(S\) and the first \(t\) draws. Define the martingales
\[
 w_y(t)=a_y\frac{\mathbb E[v_X(y)\mid\mathcal F_t]}{Z(y)},\qquad
 f_t=\sum_y w_y(t).
\]
Thus \(w_y(0)=a_y,\ f_0=1,\ f_k=1+r_X(S)\).
Set \(D=\mathbb E J(f_k)\le(\ln 2)\Delta_\pi\).
Call a row typical if
\(\big||y|-np-(q-p)k\big|\le 2\sqrt n\).
The expected mass of typical rows exceeds \(3/4\) by Chebyshev's inequality. Under \(P_Y\), the weight is the sum of independent \(\mathrm{Bin}(k,q)\)
and \(\mathrm{Bin}(n-k,p)\) variables.

Put \(\eta=k/n+n^{-1/2}\). For every typical row of positive mass and every prefix of length \(t<k\), the following bounds hold with a common \(C_1=C_1(p,q)\) for large \(n\).
\[
 \frac{w_y(t+1)}{w_y(t)}\le U=H(1+C_1\eta),\qquad
 \mathbb E\!\left[\left.\left(\frac{w_y(t+1)}{w_y(t)}\right)^2
 \right|\mathcal F_t\right]\ge G=g(1-C_1\eta)>1 .
\]
To verify this, let \(N=n-t\), \(h=k-t-1\), and let \(B_i\) average
the products of \(h\) remaining factors after excluding the next choice \(i\).
The next multiplier equals \(v_i B_i\) divided by its uniform average over \(i\).
For two possible choices \(i,i'\), the unnormalized sums for \(B_i,B_{i'}\)
are \(e_h+v_{i'}e_{h-1}\) and \(e_h+v_i e_{h-1}\), with the elementary symmetric polynomials evaluated on the common \(N-2\) positions. For \(h>0\), counting extensions gives
\(e_{h-1}/e_h\le h/[(N-1-h)L]\). For \(h=0\) all \(B_i=1\).
Thus the \(B_i\) differ by relative \(O(k/n)\).
The means of \(v_i,v_i^2\) are \(1+O(\eta),g+O(\eta)\) respectively,
even after an arbitrary prefix. This proves both bounds.

\paragraph*{Stopping at a large density}
Choose an even \(d=o(k)\), possibly fixed, and let \(j=k-d\).
Stop at the first \(t\le j\) with \(f_t>2\), taking \(\tau=\infty\)
if the density never exceeds two. Set \(A=\{\tau=\infty\}\) and
\(l_y(s)=\sum_{t=1}^j\mathbb E[w_y(t)\mathbf1_{\{\tau=t\}}\mid S=s]\).
Conditional Jensen's inequality and \(J(u)\ge c u\) on \(u>2\) give
\(\mathbb E_S\sum_y l_y(S)\le C D\).
For a typical row,
\begin{align*}
 \mathbb E[w_y(j)^2\mathbf1_A\mid S=s]
 &\ge \left[G^j a_y^2-\sum_{t=1}^j G^{j-t}
       \mathbb E[w_y(t)^2\mathbf1_{\{\tau=t\}}\mid S=s]\right]_+\\
 &\ge G^j\big(a_y-(U/G)^j l_y(s)\big)_+^2 .
\end{align*}
The first line iterates the second-moment inequality, subtracting paths
at their first crossing. The second uses \(w_y(t)\le a_yU^t\),
\(U/G>1\) and nonnegativity of the left side.
Summing over typical rows and applying Cauchy--Schwarz over at most \(M\) rows and Jensen's inequality over public states,
either \(D\ge c(G/U)^j\) or
\begin{equation}\label{eq:killed}
 \mathbb E\mathbf1_A\sum_{y\ {\rm typical}}w_y(j)^2\ge c G^j/M .
\end{equation}

\paragraph*{The final \(d\) choices}
On \(A\), conditional on the prefix, the remaining \(d\)-set \(B\) is uniform among the subsets of \(N=n-j\) coordinates. Write \(Z_y'\) for the average of \(v_B(y)\)
over these choices and \(b_y=w_y(j)/Z_y'\). Then
\(f_k(B)=\sum_y b_y v_B(y)\le2(H/L)^d\).
Consequently \(J(f_k)\ge c^d(f_k-1)^2\) for some \(0<c<1\),
by Taylor's formula. Draw \(d\) disjoint ordered pairs of coordinates
uniformly. Average \(f_k(B)-1\) over the \(2^d\) choices of one
coordinate per pair with signs alternating in each pair.
The mean square of this signed average is at most
\(\mathbb E[(f_k-1)^2\mid\mathcal F_j]\) by Jensen and symmetry.
Expanding gives the lower bound
\[
 \mathbb E[(f_k-1)^2\mid\mathcal F_j]\ge
 \left(\frac{H-L}{2}\right)^{2d}
 \sum_{y,y'} b_y b_{y'}\,\mathbb E_{\rm pairs}
 \prod_{l=1}^d (y_{i_l}-y_{i'_l})(y'_{i_l}-y'_{i'_l}).
\]
For \(y=y'\) typical, the product has mean at least \(c^d\) because
after any previous draws, zeros and ones each occupy a constant fraction of the remaining coordinates. For all other terms, pair up
the \(N\) coordinates uniformly, leaving one unused if necessary,
then sample \(d\) of the \(\lfloor N/2\rfloor\) pairs without replacement.
Conditional on the pairing, the products of bit differences are scores in \([-1,1]\), so the sampling inequality above applies. As \(Z_y'\in[L^d,H^d]\)
and \(\sum b_y\le2 L^{-d}\), averaging over prefixes and states in the case of~\eqref{eq:killed} gives, with adjusted constants,
\[
 D\ge c^d G^{k-d}/M-(C d/n)^{d/2}.
\]

\paragraph*{Choosing \(d\)}
For \(M\le n^b\), take a fixed even \(d>2b\).
Here \(k=O(\ln n)\), \(k\eta=o(1)\), \(G^{k-d}\asymp g^k\),
\(U^{k-d}=O(M)\), and the error is \(o(1/M)\). Both alternatives give the first lower bound. To prove the logarithmic limit, take the smallest even
\(d\ge\max(2,4\ln M/\ln(n/k))\). Then \(d=o(k)\) and
\((C d/n)^{d/2}\le M^{-2}\) eventually, since \(Cd\le k\).
We have \(G^{k-d}=g^k e^{-o(k)}\),
\(U^{k-d}\le M\exp(o(k))\) and \(c^d=\exp(-o(k))\).
This proves the second lower bound. Appendix B-C of the paper supplies both upper bounds. \hfill\(\square\)

\section{Communication and information at a fixed privacy budget}
\label{app:fixed-budget-gain}

Fix \(p\in(0,1)\) and \(\varepsilon>0\). Throughout this section let
\[
 q=\frac{p e^{\varepsilon/k}}{1-p+p e^{\varepsilon/k}},
 \qquad k\longrightarrow\infty,\qquad 2k\le n .
\]
Then \(k\ln(H/L)=\varepsilon\), \(\gamma=H-L\sim\varepsilon/k\),
and \(\sigma^2=p(1-p)\gamma^2\). Write
\[
 A_k=\frac{\binom{k}{2}\sigma^4}{2\ln 2}
 \sim\frac{p^2(1-p)^2\varepsilon^4}{4k^2\ln 2}.
\]
The original likelihoods \(v_x=P_x/Q\) for inputs of size at most \(k\) lie in
\([L^k,H^k]\subset[e^{-\varepsilon},e^\varepsilon]\).
Constants below may depend on \(p,\varepsilon\).

The address count in H.1 concerns feasibility alone. To bound the excess we first project onto pairs of coordinates (H.2), then construct a table that matches the resulting bound to first order (H.3). The cost of rounding column weights is treated separately in H.4.

\subsection{Number of addresses}
On the full domain put \(U=e^{(1-p)\varepsilon}\), \(u=H^k\) and
\(\ell=L^k\). We show \(M_{\rm out}\le M_0=\lceil U\rceil\)
for all sufficiently large \(k\). Draw \(M_0\) candidate reports independently from \(Q\). For any event \(E\) of \(Q\)-mass \(z\), the probability that at least one candidate lies in \(E\) is \(h(z)=1-(1-z)^{M_0}\). By the finite flow
argument in Section III-A it suffices to show \(h(z)\ge P_x(E)\).

Taylor expansion gives
\(\ln u=\ln U-p(1-p)\varepsilon^2/(2k)+O(k^{-2})\).
Thus \(M_0-u\ge c/k\), even when \(U\) is an integer. For \(z\le d/k\) with a sufficiently small fixed \(d>0\),
\(h(z)\ge M_0 z-\binom{M_0}{2}z^2\ge uz\).
For \(1-z\le d/k\), \((1-z)^{M_0}\le\ell(1-z)\), since \(M_0\ge2\) and \(\ell\) is bounded away from zero.
For the remaining values of \(z\), \(h(z)-z\ge z(1-z)\ge\min(z,1-z)/2\).
Changing one active bit changes \(v_x\) by \(O(1/k)\), and \(\mathbb E_Qv_x=1\).
The bounded differences inequality gives \(Q(|v_x-1|>1/4)\le 2e^{-c'k}\) uniformly in \(x\).
Integrating on the smaller of \(E,E^c\) bounds \(|P_x(E)-z|\) by
\(\min(z,1-z)/4+O(e^{-c'k})\), which suffices.
If \(k=o(n)\), each report must be available with probability at least its largest probability over inputs. Thus
\[
 M_{\rm out}\ge\sum_y\max_x P_x(y)
 \ge u\,Q(|Y|\ge k)\longrightarrow U.
\]
Since \(M_{\rm out}\) is integral, it eventually equals \(M_0\).

To preserve the original privacy bound, the repeated columns in Section III-A impose the constraint
\[
 (k-1)2^M\ge n[(pu+(1-p)\ell-1)/u-Q(|Y|<k\text{ or }|Y|>n-k)] .
\]
The numerator \(pu+(1-p)\ell-1\) has positive limit by strict convexity.
For sufficiently large \(n/k\) the binomial tails are exponentially small.
Thus \(M\ge\log_2(n/k)-O(1)\), and \(M\ge1\) suffices as a lower bound
for bounded \(n/k\). The construction with \(D=0\) at the end of this part uses no auxiliary rows and works for \(M\ge C\ln(en/k)\) and every fixed \(p\). This proves the communication bounds in Section III-A.

\subsection{A converse under the uniform prior on sets of size \texorpdfstring{\(k\)}{k}}
\label{app:fixed-budget-lower}

For every exact protocol and \(M\le n\), even without transcript privacy,
the uniform prior \(\pi\) on the \(k\)-sets satisfies
\begin{equation}
 \Delta_\pi\ge \frac{A_k}{M}
 \left[\left(1-\frac{k}{n}\right)^2
       \left(1-\frac{M}{n}\right)-o(1)\right].
 \label{eq:fixed-budget-lower}
\end{equation}
The error tends to zero uniformly in this range. Using the maximum likelihood ratio would lose a constant factor. To recover it, we project the simulation error onto quadratic functions of the input.

\paragraph*{Linear and quadratic projections on the uniform slice}
Use \(Z,\nu_s,r_x(s)\) from Part G. In particular,
\(\mathbb E_S\nu_S=Q\), \(\int Z\,d\nu_s=1\), and
\(\nu_s\) has bounded mass and at most \(M\) atoms.
Set \(z_i=v_i-1=\gamma(y_i-p)\), and use bars for coordinate means.
For \(j=1,2\), let \(h_j(y)\) be the mean of the product of
\(k-j\) coordinate likelihoods chosen uniformly without replacement
after deleting \(j\) ones and \(j\) zeros from \(y\).
It depends only on \(|y|\). Set it to one if deletion is impossible.
Write \(h_0=Z\). Uniformly for \(j=0,1,2\),
\[
 |h_j(y)-1|\le C(|\bar y-p|+n^{-1/2}).
\]
On admissible weights the change per unit of weight is \(O(1/n)\) because changing one of the remaining bits affects a \((k-j)/(n-2j)\)
fraction of products, each by \(O(\gamma)\). For a random weight \(W'=j+\mathrm{Bin}(n-2j,p)\), independence gives mean one for \(h_j\). The bound follows from
\(\mathbb E|W'-|y||\le n|\bar y-p|+O(\sqrt n)\).
If the deletion is impossible, the bound holds by definition.

Fix the public state \(s\) and put
\[
 \begin{aligned}
 a_j&=\frac{(k)_j(n-k)_j}{(n)_{2j}},\qquad
 b_i=\int h_1(z_i-\bar z)\,d\nu_s,\\
 D_{ij}&=\int h_2(z_i-\bar z)(z_j-\bar z)\,d\nu_s ,
 \end{aligned}
\]
where \((u)_j\) is the falling factorial. Let \(J\) be the
orthogonal projection of the off-diagonal entries of \(D\)
onto symmetric pair arrays with zero row sums, using the inner
product over unordered pairs. Extend \(J\) by a zero diagonal.
The functions
\[
 f_1(X)=\sum_{i\in X}b_i,\qquad
 f(X)=\sum_{\{i,j\}\subset X}J_{ij}
\]
are the projections of \(r_X\) onto the corresponding spaces of
linear and quadratic functions with zero coefficient sums and
zero row sums, respectively. In particular, for expectations over
the uniform \(X\) at this state,
\begin{align}
 \mathbb E_X r_X^2&\ge a_1\sum_i b_i^2,\notag\\
 \mathbb E_X r_X f&=\mathbb E_X f^2
              =a_2\sum_{i<j}J_{ij}^2 .
 \label{eq:fixed-budget-pair-test}
\end{align}

To see this, put \(I_i=\mathbf1_{\{i\in X\}}\). Swapping \(i,j\)
gives \(\mathbb E_X r_X(I_i-I_j)=a_1(b_i-b_j)\).
For four distinct indices, expanding the two differences gives
\begin{align*}
 &\mathbb E_X r_X(I_i-I_l)(I_j-I_m)\\
 &\quad=a_2\int h_2(v_i-v_l)(v_j-v_m)\,d\nu_s\\
 &\quad=a_2(D_{ij}-D_{im}-D_{lj}+D_{lm}).
\end{align*}
Only choices of one position from each of the two pairs contribute.
When both differences of likelihoods are nonzero, the four positions
contain two ones and two zeros. Expanding the corresponding contrasts for \(f_1,f\) gives the same values, since the projection defining \(J\) subtracts an array of the form \(u_i+u_j\). The contrasts span the required spaces.
Indeed, if a symmetric pair array has vanishing four-point contrasts,
then its row differences are constant away from the two row indices.
After subtracting its projection onto the arrays \(u_i+u_j\),
zero row sums force all those differences, and then all entries,
to vanish. Finally, the coefficient arrays defining the two spaces
are orthogonal to constants and the second space is orthogonal to
the first by the row sums. Expanding a squared linear or quadratic
sum gives the multipliers \(a_1,a_2\). For the latter, the multiplier
is \((k)_2/(n)_2-2(k)_3/(n)_3+(k)_4/(n)_4\).

\paragraph*{Fourth moment of the quadratic test}
Since \(D\mathbf1=0\), the subtracted array \(u_i+u_j\)
satisfies
\[
 (n-2)u_i+\sum_j u_j=-D_{ii}.
\]
Thus \(u_i=O(\gamma^2/n)\) and \(B:=\max|J_{ij}|=O(k^{-2})\).
Uniformly in the state,
\begin{equation}
 \mathbb E_X f^4\le C k^{-2}\mathbb E_X f^2 .
 \label{eq:fixed-budget-fourth}
\end{equation}
In the expansion of the fourth power, group the four ordered
edges according to which endpoints coincide. A pattern with
\(d\) distinct vertices contributes its sum over injective
labellings times \((k)_d/(n)_d\), up to a bounded multiplicity.
If a vertex has degree one, sum its label first. By the zero row
sums this is the negative sum over labels already used by the
other vertices. The signed sum therefore splits into a bounded number of sums in which this vertex coincides with another.
Loops vanish. Repeat until every vertex has degree at least two,
leaving \(2\le d'\le\min(d,4)\) vertices. Bound two factors by
\(B\) and the product of the other two by the mean of their
squares. The remaining sum is bounded by
\(C B^2 n^{d'-2}\sum_{i<j}J_{ij}^2\).
Since \((k)_d/(n)_d\le(k/n)^{d'}\) and
\(a_2\asymp(k/n)^2\), summing the finitely many patterns proves
\eqref{eq:fixed-budget-fourth}.

We now use this fourth moment to control the error in a quadratic approximation. The simulation inequality in \eqref{eq:information-kl-lower}
gives \(\Delta_\pi\ln 2\ge\mathbb E[r_X-\ln(1+r_X)]\).
For \(t<1\) and \(r>-1\),
\[
 r-\ln(1+r)\ge tr+t+\ln(1-t).
\]
Take \(t\) equal to \(f\) clipped to \([-1/2,1/2]\).
Since \(r_X\) is bounded, replacing \(t\) by \(f\) in the linear
term costs \(O(\mathbb E f^4)\).
Use \(t+\ln(1-t)\ge-t^2/2-C|t|^3\) and
\(\mathbb E|f|^3\le(\mathbb E f^2\mathbb E f^4)^{1/2}\).
Equations~\eqref{eq:fixed-budget-pair-test}
and~\eqref{eq:fixed-budget-fourth} give
\begin{equation}
 \Delta_\pi\ln 2\ge(1/2-O(k^{-1}))\,a_2\,
                \mathbb E_S\sum_{i<j}J_{ij}^2 .
 \label{eq:fixed-budget-kl-test}
\end{equation}

\paragraph*{Rank bound and diagonal terms}
Put \(w_s=\int(|\bar y-p|+n^{-1/2})\,d\nu_s\).
Then \(\mathbb E_S w_S=O(n^{-1/2})\) and
\(\nu_s(\mathcal Y)=1+O(w_s)\). Using
\(z_i^2=\sigma^2+(1-2p)\gamma z_i\) and the bounds on \(h_j\),
\[
 D_{ii}=\sigma^2+(1-2p)\gamma b_i+O(\gamma^2 w_s).
\]
Write \(\rho=\mathbb E_{S,X} r_X^2\). As \(\sum_i b_i=0\),
\begin{align*}
 \mathbb E\operatorname{tr}D
    &=n\sigma^2(1+O(n^{-1/2})),\\
 \mathbb E\sum_iD_{ii}^2
    &\le n\sigma^4(1+O(n^{-1/2}))+O(\gamma^2\rho/a_1).
\end{align*}
The positive semidefinite matrix \(D\) has rank at most \(M\).
Consequently \(\mathbb E\operatorname{tr}(D^2)\ge
(\mathbb E\operatorname{tr}D)^2/M\).
The squared norm lost in the off-diagonal projection is
\(O(\gamma^4)\) by the bound on \(u_i\). Thus
\[
 2\mathbb E\sum_{i<j}J_{ij}^2\ge
 \frac{n^2\sigma^4}{M}\bigl(1-M/n-O(n^{-1/2})\bigr)
 -O(\gamma^2\rho/a_1).
\]
By \eqref{eq:information-kl-lower}, \(\rho=O(\Delta_\pi)\).
The last error after multiplication by \(a_2\) is therefore
\(O(\Delta_\pi/(kn))\), which can be absorbed on the left
of~\eqref{eq:fixed-budget-kl-test}. Since
\(n^2 a_2=k(k-1)(1-k/n)^2(1+O(n^{-1}))\),
this proves~\eqref{eq:fixed-budget-lower}.

\subsection{An exact protocol with the original privacy bound}
\label{app:fixed-budget-upper}

Put \(\theta=k/n\) and shift the reference law to
\[
 p_0=p+\theta(q-p),\qquad Q_0=\mathrm{Bern}(p_0)^{\otimes n},
 \qquad D_0(y)=Q(y)/Q_0(y).
\]
Since \(|p_0-p|=O(1/n)\), \(D_0\) and its inverse are bounded
uniformly over all reports. Let \(V(y)=P_x(y)/Q_0(y)=D_0(y)v_x(y)\).
The common factor \(D_0\) cancels in all comparisons between inputs.
The construction uses two independent halves of \(m+bD\) addresses
each, with \(m\ge C\ln(en/k)\) and an integer \(b>3/\min(p,1-p)\)
fixed. We allocate the \(M\) available addresses in one of two ways.
\begin{enumerate}
\item For rational \(p\), take \(b,m\) multiples of its denominator,
\(D=\lfloor\sqrt M\rfloor\) and \(m\) maximal with \(2(m+bD)\le M\).
\item For arbitrary \(p\), take \(D=\lceil\log_4 k\rceil\)
and \(m=\lfloor M/2\rfloor-bD\).
\end{enumerate}
In the first case \(M\ge C'\ln(en/k)\) suffices. In the second use
\(M\ge C'(\ln(en/k)+\ln k)\). Taking \(C'\) sufficiently large
gives \(m\asymp M\) and the required lower bound on \(m\).
For \(M\to\infty\) the first choice gives \(2m\sim M\).
The second gives this when \(M/\ln k\to\infty\).
In both cases the excess information is \(O(1/(k^2m))\) on either domain. If \(m\to\infty\), its maximum over priors is at most
\begin{equation}
 (1+o(1))\frac{A_k}{2m}(1-\theta)^2 .
 \label{eq:fixed-budget-upper}
\end{equation}

\paragraph*{A balanced table}
Within each half call the first \(m\) rows the main rows and give each weight
\[
 \omega_0=\frac{1}{2[m+b(1-2^{-D})]} .
\]
For \(1\le j\le D\), give a group of \(b\) auxiliary rows weight \(2^{-j}\omega_0\) per row. Write \(\omega_i\) for the
weight of row \(i\) in the full table, so each half has weight
\(1/2\). Generate columns independently in each half.
Let \(\mathcal R(u)\) round \(u\) to its floor or ceiling with
mean \(u\). In a column set \(N_0=\mathcal R(mp_0)\),
\(t_0=N_0-mp_0\), and recursively take
\[
 N_j=\mathcal R(bp_0-2t_{j-1}),\qquad
 t_j=2t_{j-1}+N_j-bp_0 .
\]
Each rounding uses independent randomness. Since \(|t_j|\le1\), the group sizes accommodate every rounded count. Also \(\mathbb E t_j=0\),
so \(\mathbb E N_j=bp_0\) for \(j\ge1\).
Given the counts, choose the positions of the ones uniformly and independently across groups, subject to the prescribed counts.
Every row \(R_i\) has law \(Q_0\), and the weighted imbalance
relative to \(p_0\) in each half of a column telescopes to \(\omega_0 2^{-D}t_D\).
Put \(E_D=\mathbb E[(2^{-D}t_D)^2]\). In the second case \(E_D\le1/k\).
In the rational case write \(N=2^D(m+b)-b\). Then \(t_D\)
is an integer minus \(Np_0\), has mean zero and satisfies
\(|t_D|<1\). Its variance is therefore the fractional part of
\(Np_0\) times one minus that part. As \(Np\) is integral,
\[
 E_D\le 4^{-D}|N(p_0-p)|=O(2^{-D}m/n).
\]
In particular \(E_D=O(m/k)\) and \(E_D=o(m/k)\) as \(m\to\infty\)
under both choices.

\paragraph*{Moments under the shifted reference law}
For \(|x|=r\le k\) let \(p_t=q\) for \(t\in x\) and \(p_t=p\)
otherwise, and define \(\lambda_t=(p_t-p_0)^2/[p_0(1-p_0)]\).
The coordinate likelihoods under \(Q_0\) have variances \(\lambda_t\) with sum
\[
 S_x=\sum_t\lambda_t
 =\frac{(q-p)^2}{p_0(1-p_0)}
   \left[r(1-2\theta)+k^2/n\right]
 \le (1+O(n^{-1}))\,k\sigma^2(1-\theta).
\]
Here \(\theta\le1/2\). Thus \(S_x=O(1/k)\) and the second
elementary symmetric sum is at most \(S_x^2/2\).
Squaring the variance bound recovers the factor \((1-\theta)^2\) in the converse.

Put \(V_i=V(R_i)\), \(e_0=\sum_i\omega_i(1-V_i)\) and
\(R_m=1/(k^2m^2)+E_D/(km^2)\). Unless otherwise stated, we average over the initial distribution of tables. Uniformly in \(x\),
\begin{align}
 \mathbb E e_0^2
 &\le\frac{\binom{k}{2}\sigma^4(1-\theta)^2}{2m}
       \bigl(1+O(m^{-1}+k^{-1})\bigr)+O(R_m),\notag\\
 \max_i\mathbb E[(\mathbb E[e_0\mid R_i])^2]&=O(R_m),\notag\\
 \mathbb E e_0^4&=O(1/(k^2m^2)).
 \label{eq:fixed-budget-table-moments}
\end{align}

For a single column let \(c_{ij}\) be its correlation between
rows \(i,j\), with \(c_{ii}=1\). Rows in different halves
have zero correlation. Within a half, distinct main rows
have correlation \(O(1/m)\) since the variance of the total count over the \(m\) main rows is at most \(1/4\).
A main row and an auxiliary row have correlation \(O(1/m)\)
because even conditional on all counts and auxiliary masks the
main row has success probability \(N_0/m=p_0+O(1/m)\).
The auxiliary rows have total weight \(O(1/m)\).
Consequently
\begin{align*}
 \max_i\sum_j\omega_j|c_{ij}|&=O(1/m),\\
 \sum_{ij}\omega_i\omega_j c_{ij}^2
 &=2m\omega_0^2+O(m^{-2})=1/(2m)+O(m^{-2}).
\end{align*}
The column imbalance and Cauchy--Schwarz give
\[
 \max_i\left(\sum_j\omega_j c_{ij}\right)^2
 \le\sum_{ij}\omega_i\omega_j c_{ij}=O(E_D/m^2).
\]
The sum on the right is the variance of the weighted column total
divided by \(p_0(1-p_0)\). With \(e_d(\lambda)\) the elementary
symmetric sums of the coordinate variances, independence of columns
and conditioning on one bit within each column give
\begin{align*}
 \mathbb E e_0^2
 &=\sum_{d=1}^n e_d(\lambda)\sum_{ij}\omega_i\omega_j c_{ij}^d,\\
 \mathbb E[(\mathbb E[e_0\mid R_i])^2]
 &=\sum_{d=1}^n e_d(\lambda)
                 \left(\sum_j\omega_j c_{ij}^d\right)^2 .
\end{align*}
Indeed a centered bit in row \(j\), conditional on the bit in row
\(i\), has mean \(c_{ij}\) times that centered bit in row \(i\).
Products over distinct subsets of columns are orthogonal.
The terms of degree one contribute \(O(E_D/(km^2))\).
For \(d\ge2\) use the correlation bounds and
\(e_d(\lambda)\le S_x^d/d!\), giving the first two estimates.

To bound the fourth moment, reveal each column one half at a time.
Reveal the counts and auxiliary masks together, then the uniform
main mask one entry at a time. At coordinate \(t\) each of the
\(O(m)\) successive conditional expectations of \(e_0\) changes
by at most \(C l_t/m\), with \(l_t=1/k\) on \(x\) and \(1/n\)
elsewhere. Indeed, for two possible sets of counts and auxiliary masks, we can use the same permutation of the main rows. This changes at most one main bit and auxiliary bits of total weight \(O(1/m)\). Two possible
next bits can be coupled by swapping at most two main entries.
With other columns fixed, changing one bit changes its row likelihood by \(O(l_t)\), including at inactive coordinates. We have \(\sum l_t=O(1)\) and \(\sum l_t^2=O(1/k)\).
The conditional exponential moment bound for bounded centered
increments gives
\(\Pr(|e_0|>t)\le 2\exp(-c k m t^2)\), since \(\mathbb E e_0=0\).
Integration proves the last estimate
in~\eqref{eq:fixed-budget-table-moments}.

\paragraph*{Rejecting exceptional tables}
Choose a small constant \(a>0\) such that
\([1-2a,1+2a]\subset(L^k,H^k)\) for all large \(k\).
This is possible since \(L^k\to e^{-p\varepsilon}\) and
\(H^k\to e^{(1-p)\varepsilon}\).
Let \(G\) be the event that the table satisfies
\[
 \sum_i\omega_i\big(|V_i-1|+|v_x(R_i)-1|\big)\le\delta
 \quad\text{for every input of size at most }k ,
\]
where \(\delta>0\) is a sufficiently small constant.
Even conditional on any one specified row in each half,
\begin{equation}
 \Pr(G^{\mathrm c}\mid R_i=y,R_j=z)
 \le\tau:=\exp(-c k m).
 \label{eq:fixed-budget-good}
\end{equation}
Here and below \(c>0\) may decrease from line to line.
For each input, the test statistic has mean \(O(k^{-1/2})\)
by \(\mathbb E(V_i-1)^2=\prod_t(1+\lambda_t)-1=O(1/k)\),
\(\mathbb E_Q(v_x-1)^2=g^{|x|}-1=O(1/k)\), and bounded \(1/D_0\).
The argument for \(e_0\) bounds the probability of exceeding \(\delta/2\) by a constant times \(\exp(-ckm)\). Conditioning on one row in each
half changes the statistic by at most \(C/m\) under a coupling.
In each column of each half, first draw the counts and auxiliary masks conditional on the specified bit. The main count differs from its unconditional counterpart by at most one. Couple the main masks using the same random permutation.
If a prescribed main bit has the wrong value, swap it with a uniformly chosen bit of the opposite value. By symmetry the new mask is
uniform given the count and prescribed bit. The total weight of changed
positions per column in one half is \(O(1/m)\), and each bit affects a row
likelihood by \(O(l_t)\). Different columns and the two halves remain independent under this conditioning.
Taking \(m\) large and summing over at most \((en/k)^k\) inputs proves
\eqref{eq:fixed-budget-good} for \(m\ge C\ln(en/k)\).
Under \(Q\), the identity
\(\ln v_x(y)=(\varepsilon/k)\sum_{t\in x}(y_t-p)+O(k^{-1})\)
and the binomial tail give \(Q(|v_x-1|>a)=O(e^{-ck})\).
Both \(P_x\) and \(Q_0\) have bounded density relative to \(Q\),
so the estimate holds under those laws as well.

\paragraph*{Normalization and exactness}
We adapt the pairwise correction of Appendix B-C of the paper
using transfers only between halves. Define
\begin{align*}
 a_i(y)&=\Pr(G\mid R_i=y),\\
 a_{ij}(y,z)&=\Pr(G\mid R_i=y,R_j=z)
\end{align*}
for indices in opposite halves, and abbreviate evaluations at
the realized rows by \(a_i,a_{ij}\). Set \(w_i=1/a_i\),
\(W=\sum_i\omega_i w_i\). Give the public table density
\(\mathbf1_G W\) relative to its initial law. Use
\(\omega_i w_i/W\) as reference address probabilities.
Since \(\mathbb E[\mathbf1_G w_i\mid R_i]=1\), this defines a
probability law \(\mu\) on transcripts with decoded marginal \(Q_0\).

For the input under consideration let
\[
 \begin{aligned}
 I&=\{y:|v_x(y)-1|\le a\},\qquad
 \beta=\sum_{y\in I}Q(y)v_x(y),\\
 e&=\sum_i\omega_i w_i(1-V_i),\qquad
 B=\sum_{i:R_i\in I}\omega_i w_i V_i .
 \end{aligned}
\]
The preceding tail estimate gives \(1-\beta=O(e^{-ck})\).
On \(G\), at most \(\delta/a\) of the reference weight \(\omega\)
lies outside \(I\). Thus \(B\ge(\inf D_0)(1-a)(1-\delta/a)>0\) and
\(|e|\le\delta/(1-\tau)\). Put \(d=e/B\) there and zero
elsewhere. Write \(m_i(y)=\mathbb E[d\mid G,R_i=y]\).
For each half \(J\) of the table,
\begin{equation}
 \sum_{j\in J}\omega_j\sum_{y\in I} Q(y)v_x(y)m_j(y)=0 .
 \label{eq:fixed-budget-half-mean}
\end{equation}
Indeed, the sum over both halves is
\(\mathbb E[\mathbf1_G B d]=\mathbb E[\mathbf1_G e]=0\).
Interchanging the halves preserves the law and the event \(G\),
so their contributions agree.

For \(i\) with \(R_i\in I\), use the opposite half \(J\) and put
\begin{align*}
 \lambda_{ij}&=\frac{2\omega_j a_i V_j}{\beta a_{ij}},\\
 P_i&=\sum_{j\in J:R_j\in I}
             \lambda_{ij}\bigl(m_j(R_j)-m_i(R_i)\bigr),\qquad
 c_i=d+P_i .
\end{align*}
Use \(P_i=c_i=0\) elsewhere. The actual address probability is
\[
 \omega_i w_i V_i(1+c_i)/W .
\]
The products \(\omega_i w_i V_i\lambda_{ij}\) are symmetric in the two indices, so the transfers cancel in pairs. Since \(Bd=e\), the probabilities sum to one. The sum of the coefficients at any \(i\)
is bounded by \((\sup D_0)(1+a)/[\beta(1-\tau)]\).
Thus \(c_i=O(\delta)\) uniformly on \(G\), and taking \(\delta\)
small ensures \(v_x(R_i)(1+c_i)\in[L^k,H^k]\).
The extra factor \(D_0(R_i)\) in \(V_i\) is the same for all inputs
at this address. It cancels in every transcript likelihood ratio,
proving the original privacy bound.

Before rejection the two halves are independent. Consequently,
conditional on \(G,R_i=y\), the law of \(R_j\) in the other half
is \(Q_0(z)a_{ij}(y,z)/a_i(y)\). Since \(Q_0 V=Qv_x\), by~\eqref{eq:fixed-budget-half-mean} the conditional mean of
\(P_i\) is \(-m_i(y)\) for \(y\in I\).
Hence \(\mathbb E[c_i\mid G,R_i]=0\) for every row.
Averaging the address probabilities under the new table law
now gives \(Q(y)v_x(y)\) for every \(y\).

\paragraph*{Cost of the correction}
Let \(s_*^2=1/(k^2m)\). On \(G\), \(|e-e_0|=O(\tau)\).
For \(U=\sum_i\omega_i\mathbf1_{\{R_i\notin I\}}\),
we have \(\mathbb E U^2\le\mathbb E U=O(e^{-ck})\) and
\(|B-1|=O(|e_0|+U+\tau)\).
From~\eqref{eq:fixed-budget-table-moments},
\[
 \mathbb E[e_0^2 U]\le
   (\mathbb E e_0^4\,\mathbb E U^2)^{1/2}
     =O(e^{-ck}/(km))=o(s_*^2).
\]
It follows that
\begin{align*}
 \mathbb E(d-e_0)^2
   &=O\bigl(\tau+\mathbb E e_0^4+\mathbb E[e_0^2 U]\bigr),\\
 \mathbb E[\mathbf1_G B d^2]
   &=\mathbb E e_0^2+
     O\bigl(\tau+\mathbb E|e_0|^3+\mathbb E[e_0^2 U]\bigr).
\end{align*}
The errors are \(O(s_*^2)\) and become \(o(s_*^2)\)
as \(m\to\infty\), by Cauchy--Schwarz for the cubic moment.
Conditional Jensen applied to
\(a_i(R_i)m_i(R_i)=\mathbb E[d\mid R_i]\)
therefore yields
\[
 \max_i\mathbb E m_i(R_i)^2
 \le C\bigl(\mathbb E(d-e_0)^2+R_m\bigr).
\]
As \(\lambda_{ij}\le C\omega_j\), Cauchy--Schwarz bounds
\(\mathbb E[\mathbf1_G\sum_i\omega_i w_i V_iP_i^2]\)
by \(C\max_j\mathbb E m_j(R_j)^2\).
This contribution is \(O(s_*^2)\) and becomes \(o(s_*^2)\) when \(m\to\infty\).

Conditioning \(\mu\) on the decoded report gives a common simulator \(K\). The actual and simulated densities
relative to \(\mu\) are \(V_i(1+c_i)\) and \(V_i\).
In the KL expansion in nats, the linear term averages to
zero by normalization. Pairwise cancellation gives the
quadratic sum
\[
 \mathbb E\!\left[\mathbf1_G\sum_i\omega_iw_iV_i c_i^2\right]
 =\mathbb E[\mathbf1_G B d^2]
 +\mathbb E\!\left[\mathbf1_G\sum_i\omega_iw_iV_iP_i^2\right].
\]
The absolute cubic remainder is bounded by a constant times
\(\tau+\mathbb E|e_0|^3+
\mathbb E[\mathbf1_G\sum_i\omega_iw_iV_iP_i^2]\)
since \(B\) is bounded away from zero and \(P_i\) is bounded.
Thus the simulation divergence is \(O(s_*^2)\) in bits, and
for \(m\to\infty\) it equals
\(\mathbb E e_0^2/(2\ln 2)+o(s_*^2)\).
The simulation decomposition~\eqref{eq:simulation-decomposition}
and~\eqref{eq:fixed-budget-table-moments}
prove~\eqref{eq:fixed-budget-upper}.

\begin{theorem}[Minimax excess information at a fixed privacy budget]\label{thm:dense}
For any fixed \(0<c_0<1\), on either input domain,
\[
 F_{n,M}=\Theta(1/(k^2M)),\qquad
 C\bigl(\ln(en/k)+\ln k\bigr)\le M\le c_0 n .
\]
The implicit constants may depend on \(c_0\). For rational \(p\) we may replace the lower endpoint by
\(C\ln(en/k)\), including bounded admissible \(M\).
If \(M\to\infty\), \(M=o(n)\), and either \(p\) is rational
or \(M/\log k\to\infty\), then in these ranges
\[
 F_{n,M}=(1+o(1))A_k(1-k/n)^2/M .
\]
This includes \(k/n\) tending to any positive constant up to \(1/2\). When \(M/n\) stays bounded away from zero and below \(c_0\), the factor \(1-M/n\) in the converse leaves a gap in the leading constant.
\end{theorem}
Indeed, \eqref{eq:fixed-budget-lower} and \eqref{eq:fixed-budget-upper}
give the two assertions because \(1-k/n\ge1/2\). For the second use
\(2m/M\to1\) and \(1-M/n\to1\).

\subsection{Rational and irrational bit probabilities}
\label{app:fixed-budget-arithmetic}

For irrational \(p\), a bounded number of addresses can change the order of the minimum excess information. The obstruction comes from a finite set of rational numbers. For a nonempty binary matrix \(C\) with \(r\le M\) rows define its game value by
\[
 v(C)=\min_{w\in\mathcal P_r}\max_j\sum_{i=1}^r w_i C_{ij},
\]
where \(\mathcal P_r\) is the probability simplex. Let
\(d=d_M(p)\) be the distance from \(p\) to the set of all
such values. Repeated columns can be dropped, so this set is
finite. Every value is rational with denominator at most
\((M+1)^{(M+1)/2}\). Indeed, minimize \(t\) subject to the
simplex constraints and \(\sum_i w_i C_{ij}\le t\) for all
\(j\). At an optimal vertex, Cramer's rule bounds the denominator
by the absolute determinant of an \((r+1)\)-square matrix with
entries \(0,\pm1\). The product of its row norms gives the
claimed bound.

For every exact protocol the uniform \(k\)-set prior satisfies
\begin{equation}
 \Delta_\pi\ge
 \frac{c}{k}\left[d_M(p)^3-C_1 n^{-1}\right]_+ ,
 \label{eq:fixed-budget-arithmetic}
\end{equation}
where \([u]_+=\max(u,0)\) and \(c,C_1>0\) depend only on
\(p,\varepsilon\). For the proof suppose \(d>0\).
Use any matrix \(C\) as above, any row law \(w\) and any
column law \(u\), and put
\begin{align*}
 A&=\sum_j u_j\left(\sum_i w_i C_{ij}-p\right)^2,\\
 B&=\sum_i w_i\left(\sum_j u_j C_{ij}-p\right)^2 .
\end{align*}
Then \(A+B\ge d^3/64\). Otherwise remove rows and columns whose
respective means differ from \(p\) by more than \(d/4\).
Their deleted masses are at most \(16B/d^2\) and \(16A/d^2\),
both less than \(d/4\). Conditioning either law on its remaining
indices changes any binary mean by at most the removed mass.
Thus the restricted row law guarantees at most \(p+d/2\) and
the restricted column law guarantees at least \(p-d/2\).
The resulting submatrix would have value within \(d/2\) of \(p\),
contradicting the definition of \(d\).

At state \(s\) use the atoms of \(\nu_s\) as the rows of \(C\),
their normalized masses as \(w\), and the uniform law on the
\(n\) coordinates as \(u\). The mass \(m_s=\nu_s(\mathcal Y)\)
is bounded above and away from zero since \(\int Z\,d\nu_s=1\).
With \(w_s,b_j\) as in the converse,
\[
 \mathbb E_S B=O(n^{-1}),\qquad
 b_j/\gamma=m_s\left(\sum_i w_i C_{ij}-p\right)+O(w_s).
\]
The first estimate uses \(\mathbb E_S\nu_S=Q\) and the binomial variance. The second follows by replacing \(h_1\) by one and
\(\bar y\) by \(p\) in the definition of \(b_j\).
Consequently \(A\le C_2(\sum_j b_j^2/(n\gamma^2)+w_s^2)\).
Since \(\mathbb E w_S^2=O(n^{-1})\) by Cauchy--Schwarz and
\(\mathbb E\nu_S=Q\), averaging the matrix inequality and using
\eqref{eq:fixed-budget-pair-test} and
\eqref{eq:information-kl-lower} proves
\eqref{eq:fixed-budget-arithmetic}, with \(a_1 n\gamma^2\asymp1/k\).

For an upper bound valid for all \(p\), omit the auxiliary rows by setting \(D=0\) even when \(mp_0\) is nonintegral.
Unbiased rounding gives \(E_D\le1\), so
\(R_m=O(1/(km^2))\). The first two estimates of
\eqref{eq:fixed-budget-table-moments} still hold with this error.
The fourth moment, acceptance and exactness estimates are unchanged.
In the cost bound, \(B\) is bounded below on \(G\), so
\(\mathbb E[\mathbf1_G B d^2]\) and \(\mathbb E d^2\)
are both \(O(\mathbb E e_0^2+\tau)\) with \(d=e/B\) on \(G\)
as in the construction. Conditional Jensen's inequality gives the same order for the transfer term. Since \(c_i\) is uniformly small, this bound also applies to the divergence. Thus, taking \(m=\lfloor M/2\rfloor\),
\[
 F_{n,M}=O\left(\frac1{kM^2}+\frac1{k^2M}\right)
 \quad\text{for }M\ge C\ln(en/k).
\]
In particular, for irrational \(p\), \(k=\Theta(n)\) and fixed
\(M\) satisfying this requirement, \(F_{n,M}=\Theta(1/k)\),
with constants allowed to depend on \(M\). More generally, if
\(|p-a/b|\ge c_p/b^2\) for all integers \(a,b\) with \(b>0\),
then \(d_M(p)\ge c_p(M+1)^{-(M+1)}\).
For \(M=o(\ln k/\ln\ln k)\), \eqref{eq:fixed-budget-arithmetic}
then implies \(\Delta_\pi\ge k^{-1-o(1)}\), ruling out the
\(1/(k^2 M)\) rate in that range.

\section{When are balanced columns optimal to first order?}
\label{sec:fixed-opt}
For fixed \(k\), we give a sufficient condition for the balanced columns in Section IV-C to attain the optimal leading coefficient. Part I.3 gives a strict improvement for some parameters.
For fixed \(p,q,k\) write \(r=|x|\), \(z\in\{0,1\}^r\),
\(t_z=p^{|z|}(1-p)^{r-|z|}\), \(w_z=H^{|z|}L^{r-|z|}\) and let
\(h_z\) denote the fraction of rows with pattern \(z\). Let \(\mathcal Z_r=\{0,1\}^r\) for \(r<k\) and \(\mathcal Z_k=\{0,1\}^k\setminus\{0^k,1^k\}\).
Put \(b_r=\sum_{z\in\mathcal Z_r}t_zw_z\),
\(\alpha_z=t_zw_z\mathbf1_{\{z\in\mathcal Z_r\}}/b_r\).
In Section IV-C each address with pattern \(z\) has probability \(w'_z/M\), where
\begin{equation}\label{eq:address-correction}
 e=1-\sum_z h_z w_z,\qquad w'_z=w_z+\alpha_z e/h_z.
\end{equation}
The calculation in Appendix C-A of the paper gives
\begin{equation}\label{eq:bank-leading}
 D_{\rm KL}(P_{T\mid x}\|K P_x)
 =\frac{g^r-1-r\sigma^2}{2b_r\ln2}\frac1M+O(M^{-3/2})
\end{equation}
for the simulator obtained by conditioning the public table and an independent uniform address on the decoded report. The leading coefficient is largest at \(r=k\).

To compare two posterior laws \(A,P\), we use Taylor's formula and Jensen's inequality with density \(2(1-u)\) on the unit interval.
For \(t>-1\),
\[
 (1+t)\ln(1+t)-t=t^2\!\int_0^1\frac{1-u}{1+ut}\,du
 \ge\frac{t^2}{2(1+t/3)} .
\]
We use \(t=A_x/P_x-1\) and sum with weights \(P_x\).

\subsection{A lower bound for any fixed number of marks}
\label{app:general-leading}

Write \(a=1-L\), \(d=H-1\), \(B=1-q^k-(1-q)^k\), and
\[
 h(t)=(1+t)^k-1-kt,\qquad
 J=[-\min(a^3,ad^2),\,\min(d^3,a^2d)].
\]
The polynomial \(h\) is nonnegative on \([-1,\infty)\).
The following polynomial measures the contribution of third moments in the lower bound. Define
\begin{align*}
 \Phi(t)&=\tfrac23 h(t)-q^k h(t/a)-(1-q)^k h(-t/d),\\
 \Lambda&=\max_{t\in J}\max\{0,\Phi(t)/t^2\},
\end{align*}
where we use the continuous extension of the quotient at zero. Write
\(s_0=\sigma^2=ad\), \(r_0=\min(a^2,d^2)\), and
\begin{align*}
 B_+&=B+\Lambda s_0^3/h(s_0),&
 B_-&=B+\Lambda s_0 r_0^2/h(-r_0),\\
 \xi&=\min\{1/B_+,2/B_-\},&
 K&=2\xi-B_+\xi^2 .
\end{align*}

\begin{theorem}[A sufficient condition for optimality]
\label{thm:general-leading}
Fix \(k\ge2\) and \(0<p<q<1\). Suppose
\begin{equation}
 \tfrac23 h(t)\le q^k h(t/a)+(1-q)^k h(-t/d)
 \quad(t\in J).
 \label{eq:triple-condition}
\end{equation}
On either domain of Theorem 2 of the paper, for
\(C_{p,q,k}\ln n\le M\le n\),
\begin{equation}
 F_{n,M}=\frac{h(\sigma^2)}{2B\ln 2}\frac1M
          +O_{p,q,k}(M^{-5/4}+n^{-1}).
 \label{eq:general-leading}
\end{equation}
The lower bound holds under the uniform prior on \(k\)-sets for every exact protocol satisfying the original privacy bound. Without~\eqref{eq:triple-condition}, the same
lower bound holds with \(1/B\) replaced by \(K\), or by
\(1/(B+\Lambda s_0/\binom{k}{2})\), whichever is larger.
The upper bound is unchanged. A simpler sufficient condition
for~\eqref{eq:triple-condition} is
\begin{equation}
 q^k(1-a^2)^{k-2}\ge \tfrac23 a^2.
 \label{eq:small-gap}
\end{equation}
It holds for each fixed \(p,k\) and \(q\) sufficiently close to \(p\)
from above, and for \(p=19/32,\ q=21/32\) with \(2\le k\le9\).
\end{theorem}

For \(t\in J\), both \(t/a\) and \(-t/d\) are at least \(-a^2\).
Taylor's formula gives
\[
 h(x)=k(k-1)x^2\int_0^1(1-u)(1+ux)^{k-2}\,du .
\]
For \(t\ge0\) it gives \(h(t/a)\ge h(t)/a^2\).
For \(t<0\) it gives \(h(t/a)\ge(1-a^2)^{k-2}h(t)/a^2\).
This proves the sufficiency of~\eqref{eq:small-gap}. At the historical RAPPOR parameters \(a=2/13\), and the left side decreases with \(k\) but still exceeds the right side at \(k=9\).
For \(k=2\), \(a=(q-p)/(1-p)<q\), so the condition always holds
and the coefficient is \(\sigma^4/(4q(1-q)\ln 2)\). Appendix C-C of the paper sharpens the remainder for pairs.
Equation~\eqref{eq:bank-leading} gives the upper bound in~\eqref{eq:general-leading}. For the converse we work in nats.

\paragraph*{A test on the input coordinates}
Take the uniform prior on the \(N=\binom nk\) inputs of size \(k\).
At a public state \(s\), let \(\mu=P_{Y\mid S=s}\), a law supported on at most \(M\) reports. For each such report let \(A=P_{X\mid S,Y}\),
\(P=P_{X\mid Y}\), and \(D=(A+2P)/3\) be laws on the inputs.
Write
\[
 d_s=\mathbb E_\mu D_{\rm nat}(A\|P),\qquad
 w_y=n^{-1}\sum_i y_i .
\]
Then \(\mathbb E_S d_S\le\Delta_\pi\ln 2\). Privacy gives
\(NA_x,NP_x=O(1)\). The scalar inequality above gives
\begin{equation}
 2d_s\ge\mathbb E_\mu\sum_x (P_x-A_x)^2/D_x .
 \label{eq:general-square}
\end{equation}
In this proof only, \(P_x\) denotes the posterior mass assigned to input \(x\) by \(P\). All constants below may depend on \(p,q,k\).
It suffices to consider states satisfying
\begin{equation}
 d_s\le \frac{h(\sigma^2)}{2BM},\qquad
 \mathbb E_\mu(w_y-p)^2\le M^{-1}.
 \label{eq:general-good}
\end{equation}
States violating the first inequality already meet the desired
lower bound. The probability of violating the second is \(O(M/n)\)
since the unconditional report law has bounded density relative to
\(Q\). Using the trivial lower bound zero on those states reduces the final estimate by \(O(n^{-1})\).

For a row \(y\) set
\[
 \bar v_y=L+(H-L)w_y,\qquad
 u_y(i)=v_i(y)/\bar v_y-1 .
\]
Each \(u_y\) is uniformly bounded and has mean zero over coordinates. Denote the uniform coordinate average by
\(\langle\cdot\rangle\). Define
\[
 \beta(i)=\mathbb E_\mu u_y(i),\qquad
 f(x)=\mathbb E_\mu\left[
   \prod_{j=1}^k(1+u_y(i_j))-1-\sum_{j=1}^k u_y(i_j)\right]
\]
on tuples \(x=(i_1,\ldots,i_k)\). This symmetric function also
defines a test on sets. Denote the expectation over \(k\)
independent uniform indices by \(\mathbb E_*\). The probability of a repeated index is \(O(1/n)\), so replacing uniform sets by such tuples changes the mean of any bounded symmetric integrand by \(O(1/n)\). In particular, the mixture likelihood \(Z(y)\) is \(\bar v_y^k+O(1/n)\)
uniformly. Since \(N\mathbb E_\mu A_x=1\) by independence of the input and the public state,
for distinct indices we have
\[
 N\mathbb E_\mu(P_x-A_x)=
 f(x)+\sum_{j=1}^k\beta(i_j)+O(1/n).
\]
Let \(V=\mathbb E_* f^2\). Under \(\mathbb E_*\), centered products
on different subsets of the \(k\) arguments are orthogonal.
By~\eqref{eq:general-square}, Jensen's inequality and \(ND_x=O(1)\),
\begin{align}
 V+k\langle\beta^2\rangle&=O(M^{-1}), \notag\\
 \mathbb E_\mu(P-A)(f)&=V+O(1/n).
 \label{eq:general-signal}
\end{align}

Let \(Y_1,Y_2,Y_3\) be independent with law \(\mu\), and abbreviate
\(u_j=u_{Y_j}\). Put
\[
 C_{ij}=\langle u_i u_j\rangle,\qquad
 T=\langle u_1 u_2 u_3\rangle .
\]
Unless otherwise indicated, expectations below are over these independent rows.
Orthogonality gives the exact identity \(V=\mathbb E h(C_{12})\).
Since \(1+C_{12}=\langle(1+u_1)(1+u_2)\rangle>0\), on the bounded
range in question \(h(C_{12})\ge c C_{12}^2\) for some \(c>0\).
Consequently \(\mathbb E C_{12}^2=O(M^{-1})\).
Retaining only the terms with \(Y_1=Y_2\) in the nonnegative sum for \(V\) gives
\begin{align}
 V&\ge \sum_y\mu(y)^2 h(\langle u_y^2\rangle)\notag\\
  &\ge M^{-1}
   \left(\mathbb E_\mu\sqrt{h(\langle u_y^2\rangle)}\right)^2
   =\frac{h(\sigma^2)}{M}+O(M^{-3/2}).
 \label{eq:general-diagonal}
\end{align}
Indeed \(\langle u_y^2\rangle=(H-L)^2w_y(1-w_y)/\bar v_y^2\)
equals \(\sigma^2\) at \(w_y=p\). The expression under the expectation is
Lipschitz in \(w_y\) by the integral formula for \(h\), so
\eqref{eq:general-good} bounds the error.

\paragraph*{Controlling products of row moments}
Let \(G(i,j)=\mathbb E_\mu u_y(i)u_y(j)\) be the kernel of an operator on the coordinates with uniform measure, so the matrix of the operator has entries \(G(i,j)/n\).
Its squared Hilbert--Schmidt norm is
\(\mathbb E_{i,j}G(i,j)^2=\mathbb E C_{12}^2=O(M^{-1})\),
and its operator norm is \(O(M^{-1/2})\). Therefore
\begin{align}
 \sup_{Y_1}\mathbb E[C_{12}^2\mid Y_1]
   &=O(M^{-1/2}),\notag\\
 \sup_{Y_1,Y_2}\mathbb E[T^2\mid Y_1,Y_2]
   &=O(M^{-1/2}),\notag\\
 \sup_{Y_1}\mathbb E[T^2\mid Y_1]
   &=O(M^{-1}).
 \label{eq:general-rows}
\end{align}
The first two bounds follow by applying the operator to \(u_1\) and \(u_1u_2\).
For the last one, expand the conditional expectation as
\(\mathbb E_{i,j}u_1(i)u_1(j)G(i,j)^2\).

Two consequences, also valid after permuting the rows, are
\begin{align}
 \mathbb E[C_{12}^2 C_{13}^2]
   +\mathbb E[C_{12}^2 T^2]&=O(M^{-3/2}),\notag\\
 \mathbb E\big[(\mathbb E[T\mid Y_1,Y_2])^2\big]
   &=O(M^{-3/2}).
 \label{eq:general-products}
\end{align}
For the first line condition on \(Y_1\) and on \((Y_1,Y_2)\),
respectively, and use~\eqref{eq:general-rows}. The expectation in the second line equals \(\mathbb E_{i,j}\beta(i)\beta(j)G(i,j)^2\).
Each row average of \(G(i,j)^2\) is bounded by
\(\|G\|_{\rm op}G(i,i)=O(M^{-1/2})\) since \(G\) is positive
semidefinite. Use \(2|\beta(i)\beta(j)|\le\beta(i)^2+\beta(j)^2\)
and~\eqref{eq:general-signal}.

\paragraph*{Using both extreme likelihoods}
Call a report regular when it has at least \(k\) ones and \(k\)
zeros. Let \(E_y\) consist of inputs selecting only ones or only zeros. For a regular report \(y\), the ratios \(A_x/P_x\) agree over \(x\in E_y\). Indeed, comparing any \(k\)-set of ones with any \(k\)-set of zeros attains the original privacy bound. The nonnegative slack therefore vanishes almost surely over public states given that report. Replace \(f\)
on \(E_y\) by its joint \(P\)-weighted mean to obtain \(f^*\),
leaving it unchanged on irregular reports. This preserves both
posterior means. Completing a square in~\eqref{eq:general-square}
gives
\begin{equation}
 2d_s\ge 2z\mathbb E_\mu(P-A)(f)
              -z^2\mathbb E_\mu D((f^*)^2)
 \label{eq:general-test}
\end{equation}
for any fixed \(z>0\).

The inputs in \(E_y\) contribute \(O(M^{-3/2}+n^{-1})\) to the last expectation. Indeed, on a regular report \(P(E_y)\) is bounded away from zero since the larger bit class contains at least \(n/2\) positions.
The absolute value of the replacement mean is at most
\[
 C\left(\mathbb E[C_{12}^2\mid Y_1=y]+1/n\right).
\]
The indicators of the two extreme patterns are products of
\(w_y+\bar v_y u_y(i)/(H-L)\) or its complement. Expanding their
products against \(f\) under \(\mathbb E_*\) leaves powers of
\(C_{12}\) of degree at least two. The posterior likelihood is
constant within each extreme class, and repetitions cost \(O(1/n)\).
The expected square is bounded by~\eqref{eq:general-products}.
Irregular reports have \(\mu\)-mass \(O(1/M)\)
by~\eqref{eq:general-good}, and \(D(f^2)=O(V+1/n)\).

Write \(I_y=E_y^c\) for the mixed inputs, also on irregular reports. For a regular report let \(\kappa\) be the common ratio on \(E_y\). The lower bound on \(P(E_y)\) and
\eqref{eq:general-square} give
\(\mathbb E_\mu[\mathbf1_{\rm reg}|\kappa-1|]=O(M^{-1/2})\).
Using \(NP_x,NA_x=O(1)\) on the other reports as well, we obtain
uniformly in \(x\)
\[
 N\mathbb E_\mu[D_x\mathbf1_{\{x\in I_y\}}]
 =\tfrac13+\tfrac23 N\mathbb E_\mu P_x
  -N\mathbb E_\mu[P_x\mathbf1_{\{x\in E_y\}}]+O(M^{-1/2}).
\]
Expanding the likelihood and both extreme indicators as above
expresses the right side as
\begin{equation}
 B+\sum_{\varnothing\ne U\subseteq[k]} c_{|U|}
      \mathbb E_\mu\prod_{j\in U}u_y(i_j)+O(M^{-1/2}),
 \quad
 c_j=\tfrac23-\frac{q^k}{a^j}-\frac{(1-q)^k}{(-d)^j}.
 \label{eq:general-mixed}
\end{equation}
In the coefficients of the extreme products we replaced \(Z\)
by \(\bar v_y^k\) and then \(w_y\) by \(p\). Since these coefficients are smooth and bounded, the average error is \(O(1/n+\mathbb E_\mu|w_y-p|)\).

\paragraph*{Contribution of the third moment}
Multiply~\eqref{eq:general-mixed} by \(f^2\) and average using \(\mathbb E_*\). The total error, including repeated indices, is \(O(M^{-3/2}+1/n)\).
In the expansion each of the two factors of \(f\) contributes a
subset of size at least two, and the mixed term contributes a
nonempty subset. Associate rows \(1,2,3\), respectively, with these subsets. Any term in which an argument occurs only once has mean zero by centering.
Each argument occurring twice contributes \(C_{ij}\) for its two
rows, and an argument occurring three times contributes \(T\).
When the three subsets coincide, the sum of these terms is
\(\mathbb E\,\Phi(T)\).
Every other monomial has expectation \(O(M^{-5/4})\). A monomial with two distinct pair moments must have
at least three factors since the subsets have total size at least
five. Apply Cauchy--Schwarz to the product of those two pair
moments and one remaining factor, using~\eqref{eq:general-products}
and the \(O(M^{-1})\) second moments. Additional factors are bounded.
With one type of pair moment and at least two factors \(T\), use
the same argument with \(C_{ij}T\) and \(T\).
The only remaining possibility is \(C_{12}^j T\) for \(j\ge1\),
since the first two subsets each have size at least two.
Condition on \(Y_1,Y_2\) and apply Cauchy--Schwarz with the second
line of~\eqref{eq:general-products}.

To bound \(\mathbb E\,\Phi(T)\), put
\[
 R=\sum_{i<j}|C_{ij}|+\sum_{i=1}^3 |w_{Y_i}-p|.
\]
We have \(\operatorname{dist}(T,J)=O(R)\). Indeed the functions
\(u_i+a\) and \(d-u_i\) are nonnegative up to errors
\(O(|w_{Y_i}-p|)\), since the exact bounds on \(u_i\) are
\(L/\bar v_{Y_i}-1\) and \(H/\bar v_{Y_i}-1\).
Average the products formed by choosing one of the two functions
for each row. Terms with a single \(u_i\) vanish, and pair terms
are \(O(R)\). The four resulting inequalities are
\[
 a^3+T,\quad ad^2+T,\quad d^3-T,\quad a^2d-T
 \ \ge -O(R).
\]
Since \(\Phi(t)/t^2\) extends to a polynomial bounded above by
\(\Lambda\) on \(J\), it is at most
\(\Lambda+O(\operatorname{dist}(t,J))\) on the
bounded range of \(T\). Thus
\[
 \mathbb E\Phi(T)\le \Lambda\mathbb E T^2+O(M^{-5/4}).
\]
To bound \(\mathbb E T^2R\), use Cauchy--Schwarz on \(C_{ij}T\)
and \(T\) for pair terms. For terms involving row weights, use the last line
of~\eqref{eq:general-rows}
and~\eqref{eq:general-good}.

\paragraph*{A bound valid for all fixed channel parameters}
We have
\begin{equation}
 \mathbb E T^2=\mathbb E_{i,j}G(i,j)^3
 \le s_0\mathbb E C_{12}^2+O(M^{-5/4}).
 \label{eq:general-third}
\end{equation}
Indeed \(G(i,j)\le (G(i,i)+G(j,j))/2\). Since the two values
of \(v_i-1\) are \(-a,d\), their squares equal
\(s_0+(d-a)(v_i-1)\). The normalization by \(\bar v_y\) changes
the function and its square by \(O(|w_y-p|)\). Hence
\(G(i,i)=s_0+(d-a)\beta(i)+O(M^{-1/2})\).
For \(b_i=\mathbb E_j G(i,j)^2\) we have
\(\sup_i b_i=O(M^{-1/2})\), \(\mathbb E_i b_i=O(M^{-1})\).
Thus \(\mathbb E_i|\beta(i)|b_i=O(M^{-5/4})\) by Cauchy--Schwarz.

Combining the mixed and extreme contributions with
\eqref{eq:general-signal}, \eqref{eq:general-test} and
\eqref{eq:general-third} gives
\begin{align}
 2d_s&\ge\mathbb E\,L_z(C_{12})-O(M^{-5/4}+n^{-1}),
 \notag\\
 L_z(c)&=(2z-Bz^2)h(c)-z^2\Lambda s_0 c^2.
 \label{eq:general-scale}
\end{align}
For each integer \(j\ge2\), \(\mathbb E C_{12}^j\ge0\) by
expanding in independent uniform coordinates and averaging the
two rows to obtain a square. Hence \(V\ge\binom{k}{2}\mathbb E C_{12}^2\).
Taking \(z=1/(B+\Lambda s_0/\binom{k}{2})\)
in~\eqref{eq:general-scale} yields
\(2d_s\ge zV-O(M^{-5/4}+n^{-1})\).
Equation~\eqref{eq:general-diagonal} gives the claimed bound
with this \(z\).

For the second bound take \(z=\xi\). The integral formula shows
that \(h(c)/c^2\) is nondecreasing for \(c\ge-1\).
Thus \(L_\xi(c)\ge0\) for \(c\ge-r_0\) since \(\xi\le 2/B_-\).
For actual row pairs, averaging
\((u_1+a)(u_2+a)\) and \((d-u_1)(d-u_2)\) gives
\[
 C_{12}\ge-r_0-O(|w_{Y_1}-p|+|w_{Y_2}-p|).
\]
Consequently the negative part of \(L_\xi(C_{12})\) has mean
\(O(M^{-5/4})\). Indeed the polynomial \(L_\xi(c)/c^2\)
is Lipschitz on the bounded range of \(C_{12}\), and
\(\mathbb E[C_{12}^2 |w_{Y_1}-p|]=O(M^{-5/4})\) by conditioning
on \(Y_1\) and using Cauchy--Schwarz with~\eqref{eq:general-good}
and~\eqref{eq:general-products}.
Thus we may drop the terms with \(Y_1\ne Y_2\) in~\eqref{eq:general-scale} at a cost of at most this error. For \(c\ge0\), \(L_\xi(c)\ge0\), and
\(L_\xi(s_0)=K h(s_0)>0\). As in~\eqref{eq:general-diagonal},
Cauchy--Schwarz bounds the diagonal sum below by
\[
 M^{-1}\left(\mathbb E_\mu
       \sqrt{L_\xi(\langle u_y^2\rangle)}\right)^2
 =\frac{K h(s_0)}{M}+O(M^{-3/2}).
\]
Here the square root is smooth near \(w_y=p\) and bounded
elsewhere. Under~\eqref{eq:triple-condition}, \(\Lambda=0\)
and both bounds give the coefficient \(1/B\).
Averaging over the states as in~\eqref{eq:general-good} and
converting to bits proves~\eqref{eq:general-leading}.

\paragraph*{Numerical evaluation}
For rational \(p,q\), set \(m=\max_{t\in J}|t|\). The coefficients in \eqref{eq:general-mixed} give a rational bound
\[
 \Lambda\le
 \max\left\{0,\binom{k}{2}c_2+
       \sum_{j=3}^k\binom{k}{j}|c_j|m^{j-2}\right\}.
\]
For \(2\le k\le100\), \texttt{coefficients.py} evaluates this bound and tests
\eqref{eq:small-gap} at the historical probabilities.

\paragraph*{Simultaneous constraints from privacy}
For \(M=o(n)\), applying the privacy inequalities simultaneously to all \(k\)-sets sharpens~\eqref{eq:general-third}. Define
\[
 \alpha_*=\frac{1-L^k}{H^k-L^k},\qquad
 \rho=\frac{(\alpha_*/p)^{1/(k-1)}-p}{1-p}.
\]
We have \(p^k<\alpha_*<p\). The first inequality follows by averaging
\(v_x\) under \(Q\), since every mixed pattern has likelihood above \(L^k\).
The second follows by strict convexity from \(pH^k+(1-p)L^k>1\).
Thus \(0<\rho<1\). We show that at almost every public state satisfying
\eqref{eq:general-good},
\begin{equation}
 \mathbb E T^2\le \rho s_0\,\mathbb E C_{12}^2+o(1/M).
 \label{eq:restricted-third}
\end{equation}

Identify \(y\) with its set of ones. On regular reports, privacy and
equality on the extreme inputs give, simultaneously for all \(k\)-sets \(x\),
\[
 NA_x\ge\frac{\kappa}{Z(y)}
 \left[L^k+(H^k-L^k)\mathbf1_{\{x\subseteq y\}}\right].
\]
We have \(N\mathbb E_\mu A_x=1\), \(Z\ge L^k\),
\(\mathbb E_\mu|Z-1|=O(M^{-1/2})\), and \(\mathbb E_\mu[\mathbf1_{\rm reg}|\kappa-1|]\) is of the same order.
Integrating and using the \(O(M^{-1})\) mass of irregular reports yields
\begin{equation}
 \mu\{x\subseteq y\}\le\alpha_*+O(M^{-1/2})\qquad(|x|=k).
 \label{eq:all-subsets}
\end{equation}

Fix \(i\), put \(p_i=\mathbb E_\mu y_i\),
\(c_{ij}=\mathbb E_\mu y_i y_j\), and let \(J_i\) index the
\(m=\lceil\sqrt{n/M}\rceil\) largest \(c_{ij}\) with \(j\ne i\).
For \(p_i>0\), condition on \(y_i=1\) and sample \(k-1\) independent
uniform indices from \(J_i\). Jensen's inequality applied to the
fraction of ones in \(J_i\), followed by~\eqref{eq:all-subsets} on
distinct draws and the \(O(1/m)\) probability of a repetition, gives
\[
 p_i\left(\frac{\sum_{j\in J_i}c_{ij}}{m p_i}\right)^{k-1}
 \le\alpha_*+O(M^{-1/2}+1/m).
\]
For \(j\notin J_i\cup\{i\}\), the average of the selected \(c_{ij}\)
bounds \(c_{ij}\) from above. Hence
\[
 c_{ij}\le p(\alpha_*/p)^{1/(k-1)}+O(|p_i-p|+M^{-1/2}+1/m).
\]
Here \(p_i^{(k-2)/(k-1)}\) is Lipschitz near \(p\) and bounded
elsewhere, and \(p_i=0\) gives \(c_{ij}=0\) directly.
Since \((H-L)(p_i-p)=\beta(i)+O(M^{-1/2})\),
\begin{align*}
 G(i,j)&=(H-L)^2(c_{ij}-pp_i-pp_j+p^2)+O(M^{-1/2})\\
 &\le\rho s_0+O(|\beta(i)|+|\beta(j)|+M^{-1/2}+1/m).
\end{align*}
Multiply by \(G(i,j)^2\) and average. The omitted entries contribute \(O((m+1)/n)=o(1/M)\). The two terms involving \(\beta\) contribute
\(O(M^{-5/4})\) as in~\eqref{eq:general-third}, and
\(\mathbb E_{i,j}G(i,j)^2=O(1/M)\). This proves~\eqref{eq:restricted-third}.

Consequently the proof from~\eqref{eq:general-scale} onward applies
with \(\Lambda\) replaced by \(\rho\Lambda\) throughout the kernel
and \(B_\pm\), with error \(o(1/M)\). Any upper bound \(v\ge\rho\Lambda\)
may replace this product. In particular, writing
\[
 B_+(v)=B+v s_0^3/h(s_0),\qquad
 B_-(v)=B+v s_0 r_0^2/h(-r_0),
\]
if \(B_-(v)\le2B_+(v)\) the choice \(z=1/B_+(v)\) gives
\(\liminf MF_{n,M}\ge h(s_0)/(2B_+(v)\ln2)\).

\subsection{A uniform bound on the ratio at the historical RAPPOR probabilities}
\label{sec:tensor}
Let \(\tau=\max(a,d)<1\) and \(B\ge2/3\), with \(k\) fixed.
For large fixed \(k\), we can bound the contribution of the third moment directly, without maximizing a polynomial.
Set \(A^{\rm bal}_k=h(s_0)/(2B\ln2)\).
For \(C\ln n\le M\le n\),
\begin{equation}\label{eq:tensor-ratio}
 F_{n,M}\ \ge\ \frac{A^{\rm bal}_k}{M}
 \left(1-\frac{2h(\tau s_0)}{3B h(s_0)}\right)
 -O_{p,q,k}(M^{-5/4}+n^{-1}).
\end{equation}

Consider the public states satisfying~\eqref{eq:general-good}. The bound on the distance of \(T\) from \(J\) gives
\(\mathbb E\Phi(T)\le(2/3)\mathbb E h(T)+O(M^{-5/4})\).
Indeed, both terms subtracted in \(\Phi\) are nonnegative on \(J\). Their sum divided by \(T^2\) extends to a polynomial that is Lipschitz on the bounded range of \(T\). For \(j\ge2\) and independent uniform
coordinates \(i_1,\ldots,i_j\) put
\(W_j=\mathbb E_\mu\prod_l u_y(i_l)\).
Normalizing a row changes each \(v_i-1\) by \(O(|w_y-p|)\), so
\(W_j\le\tau^j+O(M^{-1/2})\) uniformly. Hence
\[
 \mathbb E T^j=\mathbb E_* W_j^3
 \le (\tau^j+O(M^{-1/2}))\,\mathbb E_* W_j^2
 =(\tau^j+O(M^{-1/2}))\,\mathbb E C_{12}^j.
\]
Each moment of \(C_{12}\) on the right is nonnegative and bounded by \(C/M\).
Summing gives \(\mathbb E h(T)\le\mathbb E h(\tau C_{12})+O(M^{-3/2})\).
Use \(z=1/B\) in~\eqref{eq:general-test}, retaining this bound
in place of the term with \(\Lambda\) in~\eqref{eq:general-scale}.
The resulting kernel is
\(B^{-1}[h(c)-2h(\tau c)/(3B)]\), nonnegative for \(c\ge-1\)
by convexity and \(h(0)=0\). Retaining only terms with \(Y_1=Y_2\) and applying the Cauchy--Schwarz estimate in~\eqref{eq:general-diagonal} proves~\eqref{eq:tensor-ratio}.

\begin{theorem}[Historical RAPPOR probabilities for every fixed \(k\)]\label{thm:all-k}
Fix \(p=19/32,\ q=21/32\) and \(k\ge2\). Let \(M\ge C_k'\ln n\) with \(M=o(n)\) and \(C_k'\) sufficiently large. On either domain the ratio \(R_{n,M}'=M F_{n,M}/A^{\rm bal}_k\) satisfies
\[
 \begin{array}{rl}
  2\le k\le9 &\quad R_{n,M}'\longrightarrow1,\\[2pt]
  k\ge10 &\quad 0.99215\le\liminf R_{n,M}'
           \le\limsup R_{n,M}'<1 .
 \end{array}
\]
\end{theorem}

\noindent The table gives strict bounds for selected values of \(k\). The upper bounds use the amplitude \(\lambda\) from Section~\ref{app:walsh-improvement}.
\par\nopagebreak
\begin{center}
\begin{tabular}{rrrr}
\toprule
\(k\)&Lower bound on \(\liminf R_{n,M}'\)&Upper bound on \(\limsup R_{n,M}'\)&\(\lambda\)\\
\midrule
10 & 0.9992838 & 0.9999447 & 0.360\\
12 & 0.9948554 & 0.9995980 & 0.350\\
20 & 0.9921598 & 0.9994930 & 0.338\\
64 & 0.9938112 & 0.9997180 & 0.320\\
\bottomrule
\end{tabular}
\end{center}
These estimates leave open whether \(R_{n,M}^\prime\) converges for \(k\ge10\).

\paragraph*{Lower bounds}
For \(2\le k\le9\) apply Theorem~\ref{thm:general-leading}.
For \(10\le k\le150\) use \(a=2/13\), \(d=2/19\), \(r_0=d^2\)
and \(\max_{t\in J}|t|=ad^2\).
The program \texttt{verify\_ratio.py} rounds \((\alpha_*/p)^{1/(k-1)}\)
up to a multiple of \(10^{-11}\) and verifies the rounding using integer powers.
With \(\bar\rho\) the resulting upper bound for \(\rho\), take
\[
 v=\bar\rho\left[\binom{k}{2}c_2+
             \sum_{j=3}^k\binom{k}{j}|c_j|(ad^2)^{j-2}\right].
\]
Here \(c_2>0\), so \(v\ge\rho\Lambda\).
Rational comparisons give \(B_-(v)\le2B_+(v)\),
\(10^5 B>99215B_+(v)\) and the displayed lower bounds.
The minimum of \(B/B_+(v)\) over this finite range occurs at \(k=20\).
For \(k\ge150\), use~\eqref{eq:tensor-ratio}, whose factor in
parentheses exceeds \(0.99318\) at \(k=150\).
This estimate extends to larger \(k\) because \(B\) increases with \(k\) and \(h(a s_0)/h(s_0)\) decreases.
The latter is the mean of \(a^j\) under weights \(\binom{k}{j}s_0^j\)
for \(2\le j\le k\). Passing to \(k+1\) multiplies these weights
by the increasing function \((k+1)/(k+1-j)\) and adds mass at \(k+1\).
The constants in the error terms may depend on \(k\).

\subsection{A strict improvement using Walsh characters}
\label{app:walsh-improvement}

The Walsh construction below gives the strict upper bounds for \(k\ge10\) in Theorem~\ref{thm:all-k}. The coefficient of \(1/M\) in \(\mathbb E e^2\) is the same as for the balanced columns in Section IV-C. To compare divergences, we track linear relations among the active character indices.

Fix \(0<p<q<1\), \(k\ge2\), and use \(r\) for the input size.
For \(0<\lambda<\min(p,1-p)\) and \(2\le j\le k\) put
\[
 \theta_j=(-(H-L)\lambda)^j,\quad
 E_j=q^k/a^j+(1-q)^k/(-d)^j,\quad
 m_j=B+(1-E_j)\theta_j.
\]
We require
\begin{align}
 \tfrac12[(p+\lambda)^k+(p-\lambda)^k]&<\alpha_*,
 &\tfrac12[(1-p+\lambda)^k+(1-p-\lambda)^k]&<1-\alpha_*,
 \label{eq:extreme-slack}\\
 L<1/(1+\theta_j)&<H,
 & m_j>0,\qquad L/H<(m_j-\theta_j)/m_j&<H/L.
 \label{eq:mixed-slack}
\end{align}
For \(r<k\) set \(m_{rj}=1+\theta_j\), and for \(r=k\) set
\(m_{kj}=m_j\). Recall \(b_r=1\) for \(r<k\) and \(b_k=B\).
Define the following coefficients in nats
\begin{align*}
 A_r&=\frac{g^r-1-r\sigma^2}{2b_r},\\
 U_r&=\sum_{j=2}^r\binom rj
 \left[(m_{rj}-\theta_j)\ln\frac{m_{rj}-\theta_j}{m_{rj}}
        +\theta_j-\frac{\theta_j^2}{2b_r}\right].
\end{align*}

\begin{theorem}[Walsh construction]\label{thm:walsh-improvement}
Let \(D\) be the smallest power of two strictly greater than \(M\).
Under \eqref{eq:extreme-slack}--\eqref{eq:mixed-slack}, for
\(M\ge C\ln n\) with \(C=C(p,q,k,\lambda)\) sufficiently large,
there exist an exact protocol satisfying the original privacy bound and a common simulator such that
\[
 D_{\rm nat}(P_{T\mid x}\|K P_x)=
 \frac{A_r}{M}+\frac{U_r}{D-1}+o(1/M)
 \qquad(1\le r=|x|\le k).
\]
Consequently, on either domain,
\[
 \limsup_{n\to\infty}\frac{M F_{n,M}}{A_k^{\rm bal}}\le
 \max_{1\le r\le k}
 \frac{A_r+\max(U_r,U_r/2)}{A_k}.
\]
If \(c_2>0\) in~\eqref{eq:general-mixed}, some \(\lambda\) makes this upper bound strictly less than one.
\end{theorem}

\paragraph*{Public randomness}
Write \(D=2^m\). Choose a set of \(M\) distinct nonzero addresses
\(\mathcal A\subset\mathbb F_2^m\) such that
\[
 \chi_J(b)=(-1)^{J\cdot b},\qquad
 \bar\chi_J=M^{-1}\sum_{b\in\mathcal A}\chi_J(b),\qquad
 \max_{J\ne0}|\bar\chi_J|\le\delta_M=C_0\sqrt{(\ln M)/M}.
\]
Such a set exists by Hoeffding's inequality for sampling without
replacement and a union bound over \(D-1<2M\) nonzero indices.
Indeed every nontrivial character has mean \(-1/(D-1)\) over
nonzero addresses. By symmetry, averaging \(\chi_J(b)\) over nonzero
\(J\) gives this same mean at each \(b\in\mathcal A\).

For each column and each \(J\ne0\), partition \(\mathcal A\)
by the sign of \(\chi_J\). The desired bit means
\[
 p_b=p-\lambda(\chi_J(b)-\bar\chi_J)
\]
are constant on each stratum, lie in \((0,1)\) for large \(M\), and
sum to \(Mp\). On each stratum of size \(s\) store independent
uniform binary masks of weights \(\lfloor sp_b\rfloor\) and
\(\lceil sp_b\rceil\), independently across columns and indices.
After the frequency test below, draw an independent uniform nonzero
\(J\) for each column. Round each \(sp_b\) independently to its floor or ceiling with mean \(sp_b\), then apply a fresh uniform cyclic shift to the corresponding mask within its stratum. All these choices are public. Conditional on the
retained masks, the bits at any fixed address are independent with mean
\(p\), since \(\mathbb E_J(\chi_J(b)-\bar\chi_J)=0\).

\paragraph*{Relations among character indices and pattern frequencies}
A relation is a nonempty subset of active columns whose character indices sum to zero. With the active indices fixed, let \(h^\circ_z\) be the probability of pattern \(z\) under independent bits of means \(p-\lambda\chi_{J_i}(b)\), averaged uniformly over all \(b\in\mathbb F_2^m\), including zero. The empirical frequency \(h_z\) uses only the \(M\) addresses in \(\mathcal A\). Without a relation \(h^\circ_z=t_z\).
With exactly one relation \(S\) of size \(j\), character orthogonality gives
\[
 h^\circ_z-t_z=(-\lambda)^j
 \prod_{i\in S}(2z_i-1)\prod_{i\notin S}p^{z_i}(1-p)^{1-z_i}.
\]
Thus \(e(h^\circ)=-\theta_j\) in~\eqref{eq:address-correction}.
For \(r=k\) the total weighted mass of \(0^k,1^k\) changes by
\(E_j\theta_j\), since \(p(H-L)=a\) and \((1-p)(H-L)=d\).

Retain only mask collections satisfying \(\|h-h^\circ\|_\infty\le\delta\)
for every input, index choice, rounding and shift, with \(\delta>0\)
a sufficiently small fixed constant. Before the frequency test, for any fixed choices,
\[
 \Pr\{\|h-h^\circ\|_\infty>C_1(\delta_M+1/M)+v\}
    \le C_2\exp(-cMv^2),\qquad v>0.
\]
By the character expansion, centering the means and restricting the average to \(\mathcal A\) change each frequency by \(O(\delta_M)\).
Partition the addresses into at most \(2^r\) cells according to the signs of the active characters. Intersect each
cell successively with the specified masks or complements. Each count
is conditionally hypergeometric. The sampled fraction differs from
the desired fraction by at most \(3/M\) due to rounding, since each
stratum has size at least \(M/3\). The probability of a count differing
from its conditional mean by more than \(Mv/(k2^k)\) is at most
\(2\exp[-2Mv^2/(k2^k)^2]\). Each step multiplies previous errors by at most one, so a union bound proves the estimate.

There are at most \(\sum_{r=1}^k\binom nr (4(D-1)M^2)^r\) choices.
Rejection thus has probability \(O(M^{-2})\) for large enough \(C\).
Since we test the masks before drawing the indices, acceptance is independent of the index draws. For fixed indices, integrating the tail bound and dividing by the acceptance probability gives
\(\mathbb E\|h-h^\circ\|_\infty^4=O(\delta_M^4+M^{-2})\)
where we average over the retained masks and the subsequent random choices.
Each \(h_z\) is bounded below by a positive constant since
\(h^\circ_z\ge(\min(p,1-p)-\lambda)^r\).

A particular subset of size \(j\ge2\) is a relation with probability
\(1/(D-1)+O(D^{-2})\). Indeed the first \(j-1\) indices sum to zero
with probability at most \(1/(D-1)\), and a nonzero sum fixes the last
index. Two distinct relations impose two independent binary equations,
so their joint probability is \(O(D^{-2})\) by conditioning on all but
two indices. Since \(k\) is fixed, each specified subset is the unique
relation with probability \(1/(D-1)+O(D^{-2})\). These probabilities
hold for every retained mask collection.

\paragraph*{Normalizing each table}
Keep \(w_z\) outside \(\mathcal Z_r\). With at most one relation,
multiply \(w_z\) on \(\mathcal Z_r\) by
\(1+e/m(h)\), where \(m(h)=\sum_{z\in\mathcal Z_r}h_z w_z\).
The resulting provisional weights \(w_z^0\) satisfy
\(\sum_z h_z w_z^0=1\). At \(h^\circ\) the multiplier is one without
a relation, and \(1-\theta_j/m_{rj}\) with a unique relation of size \(j\).
For \(r<k\), the initial weights lie in \([L^{k-1},H^{k-1}]\).
For \(r=k\), the adjustable weights lie in \([HL^{k-1},LH^{k-1}]\).
Thus~\eqref{eq:mixed-slack} keeps every adjustable weight strictly inside the allowed interval for sufficiently small perturbations.

If there are multiple relations, take \(w_z^0=1\) for \(r<k\).
For \(r=k\) assign each mixed pattern the density
\[
 \frac{1-H^k h_{1^k}-L^k h_{0^k}}{1-h_{1^k}-h_{0^k}},
\]
strictly between \(L^k\) and \(H^k\) when \(h_{1^k}<\alpha_*\)
and \(h_{0^k}<1-\alpha_*\). H\"older's inequality bounds the
corresponding probabilities \(h^\circ_{1^k}\) and \(h^\circ_{0^k}\) by the left sides
of~\eqref{eq:extreme-slack}, even for repeated indices.
Hence the mixed densities also stay uniformly away from both endpoints in this case.

\paragraph*{Exactness and privacy}
For each input, conditional on the retained masks \(\mathcal B\), put
\[
 d_z(\mathcal B)=\mathbb E[h_z(w_z^0-w_z)\mid\mathcal B],
 \qquad w'_z=w_z^0-d_z(\mathcal B)/h_z.
\]
The expectation uses only fresh choices for active columns. Since
\(\mathbb E[h_z\mid\mathcal B]=t_z\), we have
\(\mathbb E[e\mid\mathcal B]=0\), \(\sum_z d_z(\mathcal B)=0\),
and \(\mathbb E[h_z w'_z\mid\mathcal B]=t_z w_z\).
Selecting each address of pattern \(z\) with probability \(w'_z/M\)
therefore gives the required pattern law. Conditional on \(\mathcal B\), the selected address depends only on the active columns. The unused bits at that address therefore remain independent with mean \(p\), giving the exact report law.

For \(z\notin\mathcal Z_r\), \(d_z=0\). For adjustable \(z\) and
no relation we have
\[
 h_z(w_z^0-w_z)=\frac{t_z w_z}{b_r}e+O(\|h-t\|_\infty^2).
\]
Subtract \((t_z w_z/b_r)e\) before taking the conditional mean, since \(\mathbb E[e\mid\mathcal B]=0\). On the event \(R\) of at least one relation, the remainder is bounded and \(\Pr(R\mid\mathcal B)=O(1/M)\). Its contribution to \(d_z\) is thus \(O(1/M)\). On \(R^c\) we have \(h^\circ=t\), so the remainder is \(O(\delta^2)\). Hence \(d_z=O(\delta^2+1/M)\) uniformly. Squaring the first contribution and applying Jensen's inequality conditionally to the second gives
\[
 d_z^2\le C'\bigl(M^{-2}+\mathbb E[\mathbf 1_{R^c}\|h-t\|_\infty^4\mid\mathcal B]\bigr).
\]
The fourth moment bound now gives \(\mathbb E d_z^2=O(\delta_M^4+M^{-2})\).

Choosing \(\delta\) small before fixing \(C\) ensures that \(w'_z\)
lies in \([L^k,H^k]\) for every pattern in every state. This proves
the original privacy bound for the transcript.

\paragraph*{Second moment and divergence}
Before the frequency test, let \(V_b\) be the likelihood of one column at address
\(b\), and \(\Gamma_{bc}=\mathbb E[(V_b-1)(V_c-1)]\).
Then \(\Gamma_{bb}=\sigma^2\), and \(\Gamma_{bc}=O(1/M)\) for
\(b\ne c\). Within a stratum the covariance bound follows from uniform sampling at two adjacent weights. Between strata the conditional covariance given \(J\) is zero. For the conditional means, average the products of characters over all nonzero \(J\) and subtract the row and column means to get
\[
 \mathbb E_J[(\chi_J(b)-\bar\chi_J)(\chi_J(c)-\bar\chi_J)]
 =\frac{D}{D-1}(\mathbf1_{\{b=c\}}-1/M).
\]
The total column weight differs from \(Mp\) by at most two, so
\(\sum_{b\ne c}\Gamma_{bc}=-M\sigma^2+O(1)\).
Independence of columns before the frequency test gives
\[
 \mathbb E e^2=\frac{g^r-1}{M}+
 \frac1{M^2}\sum_{b\ne c}[(1+\Gamma_{bc})^r-1]
 =\frac{g^r-1-r\sigma^2}{M}+O(M^{-2}).
\]
The estimate holds after the frequency test because \(e\) is bounded and the rejection probability is \(O(M^{-2})\).

Under the law of the public state and an independent uniform address, \(Y\sim Q\).
Use the conditional law given \(Y\) as the common simulator \(K\).
Actual and simulated transcript densities relative to this reference
law are \(w'_z,w_z\). Thus the divergence in nats is
\(\mathbb E\sum_z h_z\phi_z(w'_z)\), with
\(\phi_z(u)=u\ln(u/w_z)-u+w_z\).
The second moment above and the \(O(M^{-2})\) probability of multiple
relations give \(\mathbb E\sum_z h_z(w_z^0-w_z)^2=O(1/M)\).
We have \(\phi_z'(w_z)=0\), a bounded second derivative on the allowed interval and \(\mathbb E d_z^2=o(1/M)\). By Cauchy--Schwarz, replacing \(w_z^0\) by \(w'_z\) therefore changes the divergence by \(o(1/M)\).

With at most one relation, the provisional integrand is
\((m(h)+e)\ln(1+e/m(h))-e\). After subtracting \(e^2/(2b_r)\), the remainder in the absence of a relation is \(O(\|h-t\|_\infty^3)\), with mean \(O(\delta_M^3+M^{-3/2})=o(1/M)\). With a unique relation the remainder is Lipschitz in \(h\), so its conditional mean differs by \(o(1)\) from the value at \(h^\circ\). There \(m(h^\circ)=m_{rj}\),
\(e=-\theta_j\). Summing over all unique relations gives
\(U_r/(D-1)+o(1/M)\). Multiple relations contribute \(O(M^{-2})\).
This proves the divergence formula. The upper bound follows
from~\eqref{eq:simulation-decomposition}, \(A_k=A_k^{\rm bal}\ln2\)
and \(1/2\le M/(D-1)\le1\).

\paragraph*{Strictness and numerical bounds}
Conditions~\eqref{eq:extreme-slack}--\eqref{eq:mixed-slack}
hold for all sufficiently small \(\lambda>0\), since
\(p^k<\alpha_*\) and \((1-p)^k<1-\alpha_*\) by averaging \(v_x\).
For \(r=k\), the expression inside the brackets in \(U_k\) has expansion
\[
 \frac{\theta_j^2}{2m_j}+\frac{\theta_j^3}{6m_j^2}
 -\frac{\theta_j^2}{2B}+O(\theta_j^4)
 =-\frac{c_j\theta_j^3}{2B^2}+O(\theta_j^4).
\]
Thus \(U_k=-\binom k2 c_2(H-L)^6\lambda^6/(2B^2)+O(\lambda^8)\).
For \(c_2>0\), this is negative for small \(\lambda>0\).
For \(r<k\), \(U_r\to0\) and \(A_r<A_k\).
This proves Theorem~\ref{thm:walsh-improvement}. At \(p=19/32\),
\(q=21/32\), \(c_2>0\) at \(k=10\) and increases with \(k\).

For the tabulated amplitudes, \texttt{verify\_amplitude.py} checks
\eqref{eq:extreme-slack}--\eqref{eq:mixed-slack} and the upper
bound for every \(1\le r\le k\) by rational arithmetic. For \(x>0\)
and \(y=(x-1)/(x+1)\) it uses
\[
 \left|\ln x-2\sum_{i=0}^7\frac{y^{2i+1}}{2i+1}\right|
 \le\frac{2|y|^{17}}{17(1-y^2)} .
\]
This completes the upper bounds in Theorem~\ref{thm:all-k}.
Strict improvement can also occur for negative \(c_2\).
For \(p=19/32,\ q=261/400,\ k=10,\ \lambda=9/25\), the same checks
give \(-0.004880<c_2<-0.004879\) and
\(\limsup MF_{n,M}/A_k^{\rm bal}<0.9999982\).

\section{Variation in report weight within a public state}

We return to \(n=128,\ p=19/32,\ q=21/32\) and \(M=32\), with all singletons and pairs as inputs. Let \(D(S)\) be the maximum minus the minimum
of \(W=|Y|\) among reports with positive conditional probability given \(S\).
Write \(U=10^6\sup_\pi\Delta_\pi\).
We show that
\[
 U\le9.43075\quad\Longrightarrow\quad
 \Pr(D(S)\ge1)>0.5490,\qquad \Pr(D(S)\ge12)>0.00221 .
\]
Moreover, \(D(S)\le11\) almost surely implies \(U>10.0962\).
These probabilities use the original public law. By finite likelihood ratios, the support of the address law is the same for all inputs at almost every state.

\paragraph*{Information about input size}
A prior on both input sizes makes the report weight informative about size, whereas the public state is independent of size. One such prior suffices for a lower bound on \(U\).
Let \(C=\mathbf1_{\{|X|=2\}}\) and take \(\Pr(C=1)=t=0.602\), uniform within each input size.
At weight \(i\), the mean likelihoods for singletons and pairs are
\[
 Z_{1i}=\frac{iH+(n-i)L}{n},\qquad
 Z_{2i}=\frac{\binom i2 H^2+i(n-i)HL+\binom{n-i}2 L^2}{N}.
\]
Set \(Z_i=(1-t)Z_{1i}+tZ_{2i}\),
\(p_i=\binom ni p^i(1-p)^{n-i}Z_i\), \(q_i=tZ_{2i}/Z_i\), and \(m_i=q_i-t\).
The prescribed channel gives \(\Pr(W=i)=p_i\) and \(\Pr(C=1\mid Y)=q_W\)
even for asymmetric protocols. For \(B=\Pr(C=1\mid T)-t\), we have
\(\mathbb E[B\mid S]=0\) by independence and
\(\mathbb E[B\mid W]=m_W\) since \(Y=d(T)\).
The chain rule gives
\[
 \Delta_\pi=I(C;T\mid Y)+tI(X;T\mid Y,C=1)+(1-t)I(X;T\mid Y,C=0).
\]
Applying Part B to the protocol restricted to pairs gives \(10^6I(X;T\mid Y,C=1)\ge L_0=7.99388\).
Hence \(\mathbb E d_{\rm nat}(t+B\|q_W)\le10^{-6}(U-tL_0)\ln2\)
for binary divergence in nats.

\paragraph*{Bounding the second moment}
Let \(a_*=q_*-1/2\), where \(q_*=\min_i q_i=3311/5898>1/2\).
For \(\kappa=2+\tfrac83 a_*^2+\tfrac{32}9a_*^4\), we claim that
\(d_{\rm nat}(x\|q_i)\ge\kappa(x-q_i)^2\).
Indeed, at \(s\in(0,1)\) the second derivative with respect to the first argument is
\[
 \frac{1}{s(1-s)}\ge4+16(s-1/2)^2+64(s-1/2)^4 .
\]
For \(a=q_i-1/2,\ b=x-q_i\), put \(I_j=\int_0^1(1-u)(a+ub)^j\,du\).
Then \(I_2=a^2/6+(2a+b)^2/12\) and Cauchy--Schwarz gives
\(I_4\ge2I_2^2\ge a^4/18\). Taylor's formula with integral remainder
gives the claim, including the endpoints by continuity.
Conditioning on \(W\) yields
\[
 \mathbb E B^2=\sum_i p_i m_i^2+\mathbb E(B-m_W)^2
 \le V(U):=\sum_i p_i m_i^2+\frac{10^{-6}(U-tL_0)\ln 2}{\kappa}.
\]

\paragraph*{A test for short intervals}
For \(d\in\{0,11\}\), put \(j(i)=\min(48,\max(0,i-52))\).
Take real \(z_0,\ldots,z_{48}\) and \(b_0,\ldots,b_{48-d}\) and set
\[
 a_j=\max\big\{z_j^2-1,\ \max_{s:\,s\le j\le s+d}(z_j-b_s)^2\big\}.
\]
If \(D(S)\le d\), all projected weights fit in some \([s,s+d]\).
Take \(b(S)=b_s\) for the first such interval and zero when \(D(S)>d\).
Then \((z_{j(W)}-b(S))^2\le a_{j(W)}+\mathbf1_{\{D(S)>d\}}\).
Since \(\mathbb E[B b(S)]=0\), Cauchy--Schwarz gives
\[
 \left(\sum_i p_i m_i z_{j(i)}\right)^2
 =\big(\mathbb E[B(z_{j(W)}-b(S))]\big)^2
 \le V(U)\left(\sum_i p_i a_{j(i)}+\Pr(D(S)>d)\right).
\]
\paragraph*{Rational witnesses}
Write \(A_d=\sum_i p_i a_{j(i)}\), \(M_d=(\sum_i p_i m_i z_{j(i)})^2\)
and \(V_0=\sum_i p_i m_i^2\). The entries in the table are integers. Divide
by \(10^6\) to obtain each test \(z^{(d)},b^{(d)}\), starting at index zero.
Blanks denote indices outside the corresponding vector.
\begin{center}
\footnotesize\setlength{\tabcolsep}{4pt}
\begin{tabular}{@{}rrrrr@{\qquad}rrrrr@{}}
\toprule
&\multicolumn{2}{c}{\(d=0\)}&\multicolumn{2}{c}{\(d=11\)}&
&\multicolumn{2}{c}{\(d=0\)}&\multicolumn{2}{c}{\(d=11\)}\\
\cmidrule(lr){2-3}\cmidrule(lr){4-5}\cmidrule(lr){7-8}\cmidrule(lr){9-10}
\(j\) & \(10^6z_j\)& \(10^6b_j\)& \(10^6z_j\)& \(10^6b_j\)&
\(j\) & \(10^6z_j\)& \(10^6b_j\)& \(10^6z_j\)& \(10^6b_j\)\\
\midrule
0 & \(-3612305\) & \(-7083435\) & \(-1239746\) & \(-1193534\) & 25 & \(1000000\) & \(999939\) & \(208356\) & \(367719\)\\
1 & \(-3345703\) & \(-6538465\) & \(-1147461\) & \(-1193534\) & 26 & \(1000000\) & \(999939\) & \(227399\) & \(405805\)\\
2 & \(-3196289\) & \(-6232119\) & \(-1097168\) & \(-1193534\) & 27 & \(1000000\) & \(999939\) & \(253138\) & \(457282\)\\
3 & \(-3047852\) & \(-5926983\) & \(-1045687\) & \(-936664\) & 28 & \(1000000\) & \(999939\) & \(283502\) & \(518012\)\\
4 & \(-2898926\) & \(-5619913\) & \(-1015691\) & \(-837848\) & 29 & \(1000000\) & \(999939\) & \(305890\) & \(562787\)\\
5 & \(-2757812\) & \(-5327937\) & \(-1045240\) & \(-741059\) & 30 & \(1000000\) & \(999939\) & \(340743\) & \(632492\)\\
6 & \(-2604004\) & \(-5008341\) & \(-1096040\) & \(-647370\) & 31 & \(1000000\) & \(999939\) & \(383832\) & \(718671\)\\
7 & \(-2456055\) & \(-4699312\) & \(-1166272\) & \(-566113\) & 32 & \(1108521\) & \(999939\) & \(429364\) & \(809735\)\\
8 & \(-2309814\) & \(-4391939\) & \(-1239039\) & \(-507453\) & 33 & \(1246826\) & \(999939\) & \(476850\) & \(904706\)\\
9 & \(-2163574\) & \(-4082181\) & \(-1190166\) & \(-449618\) & 34 & \(1384277\) & \(999939\) & \(524091\) & \(999188\)\\
10 & \(-2016602\) & \(-3767796\) & \(-1076663\) & \(-384524\) & 35 & \(1522095\) & \(999939\) & \(571210\) & \(999188\)\\
11 & \(-1871338\) & \(-3453079\) & \(-971515\) & \(-329181\) & 36 & \(1659180\) & \(999939\) & \(936826\) & \(999188\)\\
12 & \(-1726318\) & \(-3133505\) & \(-877643\) & \(-285602\) & 37 & \(1796021\) & \(999939\) & \(1022122\) & \(999451\)\\
13 & \(-1581543\) & \(-2806810\) & \(-798907\) & \(-256427\) & 38 & \(1932129\) & \(999939\) & \(1120653\) & \\
14 & \(-1436035\) & \(-2466665\) & \(-443835\) & \(48993\) & 39 & \(2068848\) & \(999939\) & \(1224235\) & \\
15 & \(-1292114\) & \(-2110380\) & \(-394427\) & \(48993\) & 40 & \(2204102\) & \(999939\) & \(1169829\) & \\
16 & \(-1148071\) & \(-1712046\) & \(-346033\) & \(48993\) & 41 & \(2340088\) & \(999939\) & \(1106769\) & \\
17 & \(-1004639\) & \(-1101069\) & \(-299189\) & \(48993\) & 42 & \(2475098\) & \(999939\) & \(1055064\) & \\
18 & \(-1000000\) & \(-1000092\) & \(-258560\) & \(48993\) & 43 & \(2610352\) & \(999939\) & \(1022353\) & \\
19 & \(-1000000\) & \(-1000061\) & \(-229230\) & \(48993\) & 44 & \(2744629\) & \(999939\) & \(1005019\) & \\
20 & \(-1000000\) & \(-1000061\) & \(-200313\) & \(48993\) & 45 & \(2878906\) & \(999939\) & \(1000000\) & \\
21 & \(-1000000\) & \(-1000061\) & \(-167766\) & \(48993\) & 46 & \(3013184\) & \(999939\) & \(1033691\) & \\
22 & \(-1000000\) & \(-1000061\) & \(-140094\) & \(48993\) & 47 & \(3146973\) & \(999939\) & \(1079590\) & \\
23 & \(-1000000\) & \(-1000061\) & \(-118304\) & \(48993\) & 48 & \(3361328\) & \(999939\) & \(1153809\) & \\
24 & \(-1000000\) & \(-1000061\) & \(-103717\) & \(48993\) &  &  &  &  & \\
\bottomrule
\end{tabular}
\end{center}
With \(c_2=.693147180559946>\ln 2\) as in Part B,
let \(\overline V=V_0+10^{-6}(9.43075-tL_0)c_2/\kappa\).
Substituting the table and summing over \(i=0,\ldots,128\) in rational arithmetic
gives
\[
 M_0/\overline V-A_0>.5490401091,\qquad
 M_{11}/\overline V-A_{11}>.0022198213 .
\]
These are lower bounds for \(\Pr(D(S)>d)\) when \(U\le9.43075\).
If \(D(S)\le11\) almost surely, the same calculation gives
\(A_{11}>0\) and \(M_{11}/A_{11}>V_0\). Solving \(V(U)\ge M_{11}/A_{11}\) yields
\[
 U\ge tL_0+10^6\kappa(M_{11}/A_{11}-V_0)/c_2>10.0962798810.
\]

\section{Exact output with a relaxed privacy bound}
\label{app:slack}
We prove the corollary in Section III for fixed \(0<p<q<1\), \(k\ge2\) and \(n\ge 2k\). Write \(Q=\operatorname{Bern}(p)^{\otimes n}\), \(H=q/p\), \(L=(1-q)/(1-p)\), \(u=H^k\), \(\ell=L^k\) and \(\varepsilon_*=\ln(u/\ell)\). Each input satisfies \(\ell\le dP_x/dQ\le u\). In this part \(M\) counts addresses rather than transmitted bits.

\subsection{A flow with lower and upper bounds on each address probability}
For \(\eta>0\), let
\[
 d=\ell\tanh(\eta/2),\qquad a=\ell-d,\qquad b=u+d .
\]
Then \(0<a<1<b\) and \(b/a\le (u/\ell)(1+d/\ell)/(1-d/\ell)=e^{\varepsilon_*+\eta}\).
Draw \(M\) rows independently from \(Q\). For each input \(x\) we seek a distribution on the addresses with each probability in \([a/M,b/M]\). This gives the claimed privacy bound conditional on every table, hence also on the transcript.

Start with mass \(a/M\) at each address. This accounts for \(aQ\) of the output law. A table of probability \(w\) supplies \(w(1-a)\) additional mass, and each address provides an edge of capacity \(w(b-a)/M\) to its decoded report. Report \(y\) demands \(P_x(y)-aQ(y)\ge0\), with total demand \(1-a\). Repeated rows contribute separate edges. For a set \(E\) of reports with \(z=Q(E)\), the number of rows in \(E\) has law \(J\sim\operatorname{Bin}(M,z)\). For a cut placing \(E\) on the sink side, each table contributes at least the smaller of its supply and the capacity of its edges to \(E\), with equality by choosing its side independently. Adding the demands outside \(E\), the max-flow min-cut theorem gives the necessary and sufficient conditions
\[
 P_x(E)\le A_M(z):=az+\mathbb E\min\{1-a,(b-a)J/M\}.
\]
Flows may be chosen separately for each \(x\) because the table law is common.

The sequence \(f(j)=\min\{1-a,(b-a)j/M\}\) has nonpositive second differences. Differentiating the binomial sum twice gives \(A_M''(z)=M(M-1)\mathbb E[\Delta^2 f(J')]\le0\), with \(J'\sim\operatorname{Bin}(M-2,z)\), for \(M\ge2\). Thus \(A_M\) is concave, with endpoints 0 and 1. The upper bound \(P_x(E)\le\min\{uz,1-\ell(1-z)\}\) has just one interior corner \(z_0=(1-\ell)/(u-\ell)\). It suffices to dominate that corner. Replacing \(J/M\) by \(z\) in \(A_M\) gives \(\min\{bz,1-a(1-z)\}\), at most \((b-a)\mathbb E|J/M-z|\le(b-a)/(2\sqrt M)\) above \(A_M\). At \(z_0\) the replacement exceeds the required value by \(d\min(z_0,1-z_0)\). Consequently it suffices to take
\[
 M\ge\max\left\{2,\left(\frac{b-a}{2d\min(z_0,1-z_0)}\right)^2\right\}.
\]
This bound is independent of \(n\). For any transcript event of probabilities \(P,P'\) under two inputs, \(P-e^{\varepsilon_*}P'\le (1-e^{-\eta})P\le1-e^{-\eta}\). Taking \(\eta=-\ln(1-\delta)\) proves the assertion for \((\varepsilon_*,\delta)\)-local differential privacy.

\subsection{A one-bit construction for the historical probabilities}
Set \(p=19/32,\ q=21/32,\ k=2\). For the comparison in Section III-B of the paper, accepting a draw \(y\sim Q\) with probability \(v_x(y)/2\) gives a report with probability \(1/2\). The ratio of rejection probabilities conditional on the public draw is at most \((2-\ell)/(2-u)<u/\ell\) since \(u+\ell<2\). The construction below always produces a report, at a slightly larger privacy parameter.

For each column independently draw its two entries from \(11,10,01\) with probabilities \(6/32,13/32,13/32\), respectively. Let \(c_1,c_2\) count the ones in the two rows on the marked set \(x\). For equal counts select either row uniformly. Otherwise choose the row with more ones with probability \((1+\theta)/2\), using
\[
\begin{array}{c|c|c}
 |x|&(\max c_i,\min c_i)&\theta\\\hline
 1&(1,0)&2/13\\
 2&(2,0)&48/169\\
 2&(2,1)&8/39
\end{array}
\]
The table covers every unequal case because a zero always faces a one. The unmarked columns retain their independent \(\operatorname{Bern}(p)\) law. Relative to a fair choice of row, the probability of a single marked one increases by \((26/32)(1/13)=2/32\). For two marks, the probability transferred from \(00\) to \(11\) is \(2(13/32)^2(24/169)=48/1024\). Mixed rows transfer a further \(4(6/32)(13/32)(4/39)=32/1024\) to \(11\). The resulting masses of \(00,01,10,11\) are \(121,231,231,441\) divided by \(1024\), as required. Each address probability lies between \(121/338\) and \(217/338\). The ratio \(217/121\) equals \(e^{\varepsilon_*}(11191/10647)\), proving sufficiency for all \(n\ge4\). We make no claim of a smallest relaxation at \(n=128\).

\section{Leakage measures and numerical comparisons}
\label{app:aux}
\subsection{The simulator and the role of ties}
The common simulator argument in Section IV also works for general state laws. Use \(\nu\), the average transcript law under a uniform input, as the dominating probability measure. By privacy, all input densities relative to \(\nu\) lie between \(e^{-\varepsilon_*}\) and \(e^{\varepsilon_*}\) almost everywhere. Mixtures have the same bounds, and \(P_\pi(y)>0\) for every prior and report. Thus dominated convergence gives continuity of the excess on the compact prior simplex. At a maximizing prior, define the conditional simulator by restriction to each decoding fiber and normalization. On a line from this prior toward any point mass, the two densities in the residual divergence are affine, agree at the starting point and are bounded away from zero in a neighborhood. A uniform second-order Taylor bound therefore gives the same zero directional derivative of that divergence as for finite transcripts. No compactness of a space of simulators is needed.

Take \(n=4,\ k=2,\ p=1/2,\ q=2/3\) and assign prior masses \(1/4,1/4,1/2\) to three distinct pairs \(x_1,x_2,x_3\). Fix the public state. Use one address per report except for \(1111\), which has two. Given this report, use the first address with probability \((1+h)/2\) for \(x_1\), \((1-h)/2\) for \(x_2\), and \(1/2\) for all other inputs, where \(0<h\le1/2\). Both addresses decode to \(1111\), preserving the report law for all ten inputs. Before splitting, the likelihood ratio at \(1111\) is at most \(4/3\). For either address the ratio is bounded by \(4(1+h)/(3(1-h))\le4\), so the original privacy bound holds.

The report \(1111\) has probability \(1/9\) under each pair. It leaves \(x_3\) first and \(x_1,x_2\) tied for second. Observing the address raises the second-largest posterior mass from \(1/4\) to \((1+h)/4\), increasing overall two-guess accuracy by \(h/36\). Given \(1111\), the two addresses are equiprobable. Only \(x_1,x_2\), with total posterior mass \(1/2\), bias the choice between them. Hence
\[
 \Delta_\pi=\frac{1-h_2((1+h)/2)}{18}=\frac{h^2}{36\ln 2}+O(h^4),
\]
where \(h_2\) is binary entropy. The example illustrates the effect of a tie using 17 addresses for 16 reports.

\subsection{What maximal leakage detects}
Throughout this comparison the input support includes every singleton and pair, unless stated otherwise. Use bits for leakage. In the formula for maximal leakage of Issa, Wagner and Kamath (2020), let
\[
 Z(T)=\mathbb E_S\sum_a\max_x W_S(a\mid x),
 \qquad Z(Y)=\sum_y\max_x P_x(y).
\]
The difference is \(\log_2[Z(T)/Z(Y)]\). Write \(t_x(s,a)=W_s(a\mid x)\) for the density with respect to the product of the state law and counting measure. Decoding implies \(Z(T)\ge Z(Y)\).

Set \(n=128,\ p=19/32,\ q=21/32,\ H=q/p,\ L=(1-q)/(1-p)\) and \(R=H^2/L^2\). On the fiber decoding to a report \(y\) of weight \(2\le w\le126\), take a pair \(x_+\) of its ones and a pair \(x_-\) of its zeros. The nonnegative difference \(Rt_{x_-}-t_{x_+}\) integrates to zero there. Thus \(t_{x_+}=\max_x t_x\) almost everywhere on that fiber, and its contribution to the two sums is identical. At other weights integrate \(\max_x t_x\le R t_{x_0}\) for a fixed input minimizing \(P_x(y)\). Let \(m_w,h_w\) be the minimum and maximum of \(H^jL^{r-j}\) over \(r=1,2\) and \(\max(0,r+w-n)\le j\le\min(r,w)\). With \(W\sim\operatorname{Bin}(n,p)\),
\[
 0\le Z(T)-Z(Y)\le
 \sum_{w\in\{0,1,127,128\}}\Pr(W=w)(R m_w-h_w)
 <2.113\times10^{-28}.
\]
Since \(Z(Y)\ge1\), division of this last bound by \(\ln2\) suffices to prove the stated leakage bound. For the three tables in Section V, \(c_J<H\) at every feasible mixed row (\(6\le J\le17\)). Relative to uniform addressing, the largest likelihood is \(H^2,H,L\) at weights \(w\ge2,\ w=1,\ w=0\), respectively. This is also the native maximum relative to the unmarked law. Thus their differences in maximal leakage are exactly zero.

For finite transcripts, conditional maximal leakage given \(Y\) has the expression
\[
 \log_2\max_y\sum_{t:d(t)=y}
      \max_{x\in\operatorname{supp}\pi}P(t\mid x,y).
\]
Every \(P_x(y)\) is positive. For each \(y\), normalize the inner maxima over \(t\) to get a candidate center for the posterior average of the divergences of \(P(T\mid x,y)\). Each divergence to that center is at most the logarithm of the normalizer. The posterior mixture minimizes the average. Averaging over \(y\) proves the upper bound on \(I_\pi(X;T\mid Y)\). Enlarging the support cannot decrease the expression. In particular, a support containing all pairs inherits the lower bound for the uniform prior on pairs in Proposition 3. This argument does not transfer an upper bound on mutual information. With full support, zero conditional information makes \(P(T\mid x,y)\) independent of \(x\) on every fiber, giving a simulator and zero conditional maximal leakage.

\subsection{Worst prior for the three-bit certificate}
The random column permutation in Proposition 2 makes the excess invariant under coordinate permutations. By concavity in the prior (Section IV-B), it suffices to distribute mass \(1-t\) uniformly on singletons and mass \(t\) uniformly on pairs.

Use the notation of the certificate, with \(u=H^2\) and \(\ell=L^2\). Give record \(s\), permutation and row \(a\) reference mass \(\lambda_s/(g_s n!)\). Relative to this measure, the density is \(u\) or \(\ell\) according as the row is tagged or not. Write \(N_{r,sa}\) for the number of size-\(r\) inputs tagging this row in the original table. For the transcript and native report, respectively, the densities averaged over these inputs are
\[
 b_{r,sa}=\ell+(u-\ell)N_{r,sa}/\binom nr,\qquad
 z_r(w)=\sum_{j=0}^r
 \frac{\binom wj\binom{n-w}{r-j}}{\binom nr}H^jL^{r-j}.
\]
The second expression uses the unmarked law as reference. Write \(\phi(v)=v\log_2 v\), \(D=q\log_2 H+(1-q)\log_2 L\). Subtracting the two mutual informations gives
\begin{align*}
 \Delta(t)={}&\sum_s\lambda_s
 \left[\frac{j_s\phi(u)+(g_s-j_s)\phi(\ell)}{g_s}
 -\frac1{g_s}\sum_a\phi((1-t)b_{1,sa}+t b_{2,sa})\right]\\
 &-(1+t)D+\mathbb E\phi((1-t)z_1(W)+t z_2(W)).
\end{align*}
The \(1/\ln2\) terms in the derivative cancel by normalization. For a positive argument \(v\), set \(z=(v-1)/(v+1)\). The error in replacing \(\ln v\) by \(2\sum_{j=0}^{18}z^{2j+1}/(2j+1)\) is at most \(2|z|^{39}/[39(1-z^2)]\). Applying these bounds also to \(\ln 2\) yields
\[
\begin{array}{rl}
 10^{14}\Delta(0)&\in[2756013704340,2756013704341],\\
 10^{14}\Delta(1)&\in[1584408471299,1584408471300],\\
 10^{14}\Delta'(0+)&\in[-322578833119,-322578833118].
\end{array}
\]
By concavity the maximum occurs at \(t=0\), so the uniform distribution on singletons is a worst prior for this protocol. This explains why a three-bit protocol that retains the privacy parameter can reveal appreciably more than the five-bit construction. The calculation does not identify the three-bit optimum.

\subsection{Numerical scales}
For the penalized table under the ten-domain prior, round the upper endpoints in Part M.2 up to \(10.93724\) microbits for XOR 32 and \(10.98869\) for cyclic 32. The risk bound in Section IV-A then limits the increase in two-guess success probability to \(0.00194694\) and \(0.00195151\), respectively. These are about 3,362 and 3,207 times the observed gains. The bound applies to every loss in the specified range. The optimal single guess never changes for this prior.

For \(k=2\), \(A_*=(q-p)^4/[4p^2(1-p)^2 q(1-q)\ln 2]\). For scale, \(10^6 A_*/32\) is about \(13.1\) for the historical channel and \(3{,}420\) for its permanent response alone (\(p=3/8,\ q=5/8\)). For symmetric bits \(p=1-q\) at \(\varepsilon_*=1,2,4\) the corresponding values are about \(181,\ 3{,}125,\ 67{,}631\). These are leading terms, not guarantees at 32 addresses. For example, at \(p=19/32,\ \varepsilon_*=4\) we have \(q\simeq0.91525\) and \(c_{16}\simeq-1.076\). The rule in Section V would fail even to define a probability.

Keeping the historical bit probabilities and two marks fixed, we can evaluate the finite antichain inequality in Section III for larger reports. The third column is the first number of addresses passing that necessary test. The last column uses the dimension bounds for equivalence, with the sharper construction for 128 positions.
\begin{center}
\begin{tabular}{@{}rrrrrr@{}}
\toprule
\(n\) & Right side & First \(M\) & Output bits & Private bits & Equivalent bits\\
\midrule
128 & 4.09959 & 5 & 1 & 3 & \([8,12]\)\\
1,024 & 32.79668 & 8 & 1 & \(\ge3\) & \([11,20]\)\\
4,096 & 131.18672 & 11 & 1 & \(\ge4\) & \([13,24]\)\\
65,536 & 2098.98755 & 15 & 1 & \(\ge4\) & \([17,32]\)\\
\bottomrule
\end{tabular}
\end{center}
Here all protocols have free shared randomness and must work for every singleton and pair. Right sides are rounded to the nearest displayed digit. The integer tests use the unrounded values.

\subsection{A conditional communication bound for repeated reports}
Suppose the receiver has no prior observation of the permanent response \(Z\). Require an exact instantaneous report for every \(z\in\{0,1\}^{128}\), with any shared randomness independent of \(Z\). At any state the sum over outputs of the largest conditional output probabilities over \(z\) is at most the number of addresses. Averaging over states can only reduce that sum. On each bit the probabilities of a one given a zero or a one are \(1/2\) and \(3/4\), respectively. Thus
\[
 M\ge\sum_y\max_z P(y\mid z)=(1/2+3/4)^{128},\qquad
 \log_2 M\ge41.2067.
\]
This requires at least 42 bits at fixed width. It does not apply after disclosing \(Z\), or when only the law averaged over \(Z\) must be simulated.

\subsection{Exact sampling and verification}
The smallest positive record probability in the three-bit certificate is about \(6.89\times10^{-51}\). A reduced denominator can require 1,636 bits. One can accumulate rational probabilities as integers over a common denominator and sample a uniform integer below it by rejection from fair bits. This requires preprocessing. Rejection has finite expected time but no deterministic time limit. A fixed cutoff may change the law. Public choices can be drawn before the input is known. For private selections the implementation must also prevent input-dependent timing from reaching the collector if the transcript model is to apply. If a normalized implementation preserves support and changes every positive transcript probability by a relative error at most \(\delta<1\), total variation is at most \(\delta/2\) for each input and the privacy parameter increases by at most \(\ln[(1+\delta)/(1-\delta)]\). Neither bound proves exactness. Once the public state is available, the five-bit table rule in Section V uses at most 32 row weights per input. The 136-table construction can precompute the adjusted row probabilities for each table and input. A forward scan samples an address in \(O(M)\) arithmetic operations once these weights are available, and the decoder writes \(n\) bits. For a fixed choice of masks and shifts in the balanced construction, checking all inputs directly costs \(O(Mk\sum_{r=1}^k\binom nr)\) operations. The acceptance test in Appendix C-A ranges over all choices of masks and shifts. The procedure in Appendix B also requires conditional acceptance probabilities given one and two rows, for which direct enumeration can take exponential time. These are existence results without a claim of efficient preprocessing.

\begin{center}\small
\begin{tabular}{@{}p{.24\linewidth}p{.69\linewidth}@{}}
\toprule
Method & Scope\\
\midrule
Analytic proofs & Reduction to scalar tests, moment arguments, asymptotic orders and error estimates.\\
Numerical search & Candidate tables, multipliers and weights. The proofs check the resulting candidates directly.\\
Rational arithmetic & Normalization, class masses, integer tests and polynomial bounds on the prescribed intervals.\\
Outward bounds & Series remainders, logarithms and conversion to displayed enclosing intervals.\\
Lean 4 checks & Selected finite comparisons in Parts B and J, including all 140 rectangles for the unscaled test in Part B.6 and a lower bound on the weighted sum in Part B.7 conditional on the supplied bounds for each report weight. The analytic reduction and software have not been formalized in full.\\
Simulation & Repeated independent reports, with sampling uncertainty reported separately in Part M.\\
\bottomrule
\end{tabular}
\end{center}

\section{Tables, domain guesses and communication costs}
\label{app:empirical}

\subsection{Fixed tables and priors}
We stored each column as a little-endian 32-bit word with row zero in the least significant bit. Using Python's \texttt{random.Random} with seed 751041, we drew 19 positions uniformly without replacement for the ones in each word. We accepted a word if it shared at most 17 ones with every cyclic shift of each earlier column. Of the 1,033 draws, 1,024 were accepted. The first 128 accepted columns form the reference table.

\paragraph*{Search criterion}
We sought to reduce the mean over pairs $e$ of the simulation divergence $U_e$ in Part F. For the mean-only table we started from the reference and used the sum of the pair costs below as the objective. For the penalized table we first ran the same search from the reference, penalizing pairs whose cost exceeded the largest reference pair cost. Starting from this intermediate table, we ran three separate searches with thresholds of 20, 24 and 30 microbits per pair.

For each feasible relative shift $d$, we subtracted $2(p-u_d)(c_d-HL)/\ln 2$ from the summand in $U_e$ before rounding to the nearest $10^{-12}$ bit. For a pair with all 32 shifts feasible, these terms sum to zero because the mean of $u_d$ is $p^2$. In these integer units an overlap outside $6,\ldots,17$ cost $10^{13}$. We summed the 32 shift costs for each pair. In a penalized search we replaced this sum by $10^{13}$ if its average per shift exceeded the threshold.

\paragraph*{Search procedure}
Each run used \texttt{mt19937\_64} with seed 119371. Four successive pools contained 8,192, 12,288, 16,384 and 16,384 columns, counting cyclic shifts as one column. In each pool we made the single column replacement giving the greatest strict improvement, stopping after 400 replacements or when none improved the objective. We then visited columns in random order. For each column we tested every exchange of a one and a zero and kept the best strict improvement. We stopped at the first pass without changes or after 6, 6, 16 and 16 passes, respectively.

\paragraph*{Selection and verification}
We tested all $260{,}096$ combinations of pairs and relative shifts for each candidate. The 20-microbit candidate was infeasible because 51 combinations left no mixed rows. Both feasible candidates improved on the reference under the uniform prior on all 8,256 inputs. We chose the 24-microbit threshold over 30 because it gave a smaller certified upper bound on the worst excess (23.384 versus 28.892 microbits, rounded up). The bounds apply to the selected tables regardless of search quality. The repository includes the generators and the selection script.

For the reference, mean-only and penalized tables, the largest overlaps were 17, 16 and 16, respectively. With a uniform prior on the 8,128 pairs alone, the three excesses in the same order lie in
\[
 [15.2074,15.2086],\quad [14.6878,14.6889],\quad [14.8283,14.8294]
 \quad\text{microbits}.
\]
The priors witnessing lower bounds on the three worst cases assign mass to only 24, 18 and 113 pairs. They illustrate what a collector with a short list of plausible inputs can learn. These support sizes apply to the witnesses and need not describe a maximizing prior.

\paragraph*{Domain frequencies}
The US General Services Administration's 30-day table records sources of sessions on participating federal websites. The snapshot at 2026-11-29 02:08:50 UTC contains 20 rows. We kept the ten literal hosts ($74{,}850{,}441$ of $1{,}811{,}092{,}538$ sessions) and excluded labels such as \texttt{(direct)} and \texttt{google / organic}. The six shortened hosts were
\begin{center}\small
\begin{tabular}{@{}ll@{}}
\toprule
Published host & Hash input\\
\midrule
\texttt{secure.login.gov} & \texttt{login.gov}\\
\texttt{api.va.gov} & \texttt{va.gov}\\
\texttt{login.usajobs.gov} & \texttt{usajobs.gov}\\
\texttt{cn.bing.com} & \texttt{bing.com}\\
\texttt{teams.public.onecdn.static.microsoft} & \texttt{static.microsoft}\\
\texttt{ntp.msn.com} & \texttt{msn.com}\\
\bottomrule
\end{tabular}
\end{center}
For each of the ten hosts, we used the last two dot-separated labels. The ten hash inputs remain distinct and retain their original counts, but the marked positions can change. Conditioning on this subset changes the prior. The counts may reflect sampling and provide no information about users' homepages or longitudinal behavior. We generate synthetic reports for a fixed domain and a uniformly drawn public cohort. The two hash seeds for cohort $c$ are $2c$ and $2c+1$. If the positions coincide we mark a single bit.

For the reference table, we also hashed the names as published, keeping the counts and the column orderings for the two 32-choice designs in Part~M.2 fixed. With these names, XOR gave the collector both more information and higher top-two accuracy than cyclic relabeling on average over the 32 cohorts, although the two criteria still ranked the designs differently in 14 cohorts.

\paragraph*{Scope}
In Chromium 36, each call to \texttt{RapporMetric::AddSample} sets bits in the same Bloom filter for that metric until export. Bitwise OR across different samples can leave more than two positions marked. We model one hashed string per report. The certificates for $k=2$ do not cover an accumulated filter with more than two marks. The reproduction guide links to the service, metric and filter source files.

\subsection{Public permutations}
For each table, let $\pi_0$ list the 128 column labels in an order agreed upon by the client and collector. Let $j=\pi_0^{-1}(i)$ be the zero-based position of label $i$. A fresh public integer $r$ drawn uniformly from $\{0,\ldots,m-1\}$ maps $i$ to
\[
  \pi_0(j\mathbin{\oplus}r) \quad\text{or}\quad
  \pi_0\big(m\lfloor j/m\rfloor+((j+r)\bmod m)\big)
\]
for XOR or cyclic relabeling, respectively. We undo this permutation at the decoder. The prior is fixed before drawing $r$. All three tables use the same XOR ordering. For each cyclic ordering we sought to reduce the largest average simulation divergence over the images of a pair. The ordering search uses \texttt{mt19937} with seed 17351, 300,000 swap attempts per restart, and seven restarts for each reference and mean-only design or 42 for each penalized design. These settings apply only to the ordering search.

\begin{table}[htbp]
\centering
\caption{Public relabeling. Setup excludes the five-bit reply. Excess is in microbits per report. The worst prior ranges over all 8,256 inputs. The last two columns use the same ten-domain prior and average over the 32 public cohorts. Gain is the increase in top-two success per million reports relative to the native report alone, rounded to six decimals.}
\label{tab:all-layouts}
\small\setlength{\tabcolsep}{4pt}
\begin{tabular}{@{}llrrrr@{}}
\toprule
Table & Rule & Setup & Worst excess & Domain excess & Gain\\
\midrule
Reference & XOR 32 & 640 & $[17.538708,17.689241]$ & $[11.209789,11.210032]$ & 0.980591\\
 & Cyclic 16 & 639 & $[16.278992,16.312624]$ & $[11.275508,11.275751]$ & 1.069847\\
 & Cyclic 32 & 640 & $[15.802625,15.819933]$ & $[11.252816,11.253059]$ & 0.953927\\
 & Cyclic 64 & 641 & $[15.505136,15.520883]$ & $[11.230110,11.230353]$ & 0.947499\\
\midrule
Mean only & XOR 32 & 640 & $[15.680690,15.722007]$ & $[10.847390,10.847634]$ & 0.578166\\
 & Cyclic 16 & 639 & $[16.311774,16.364468]$ & $[10.901113,10.901356]$ & 0.579722\\
 & Cyclic 32 & 640 & $[15.441952,15.473072]$ & $[10.829985,10.830229]$ & 0.547803\\
 & Cyclic 64 & 641 & $[15.068819,15.082370]$ & $[10.849576,10.849819]$ & 0.585349\\
\midrule
Penalized & XOR 32 & 640 & $[16.537717,16.678195]$ & $[10.936987,10.937231]$ & 0.579064\\
 & Cyclic 16 & 639 & $[15.678573,15.707311]$ & $[10.917236,10.917480]$ & 0.601955\\
 & Cyclic 32 & 640 & $[15.268048,15.287753]$ & $[10.988442,10.988685]$ & 0.608515\\
 & Cyclic 64 & 641 & $[15.056499,15.066300]$ & $[10.965924,10.966167]$ & 0.595359\\
\bottomrule
\end{tabular}
\end{table}

Part F gives the calculation. We checked the second moments independently for all $3\cdot32(32+16+32+64)=13{,}824$ combinations of tables, cohorts and permutations. When comparing cyclic 32 with XOR 32 under the ten-domain prior, excess and list gain rank the designs differently in 16, 12 and 13 cohorts, respectively. Only the reference table exhibits this reversal after averaging over cohorts. For the mean-only table, cyclic 16 has a higher worst excess than XOR 32. The rule, ordering, number of choices and cost all change in this comparison.

\subsection{Repeated reports}
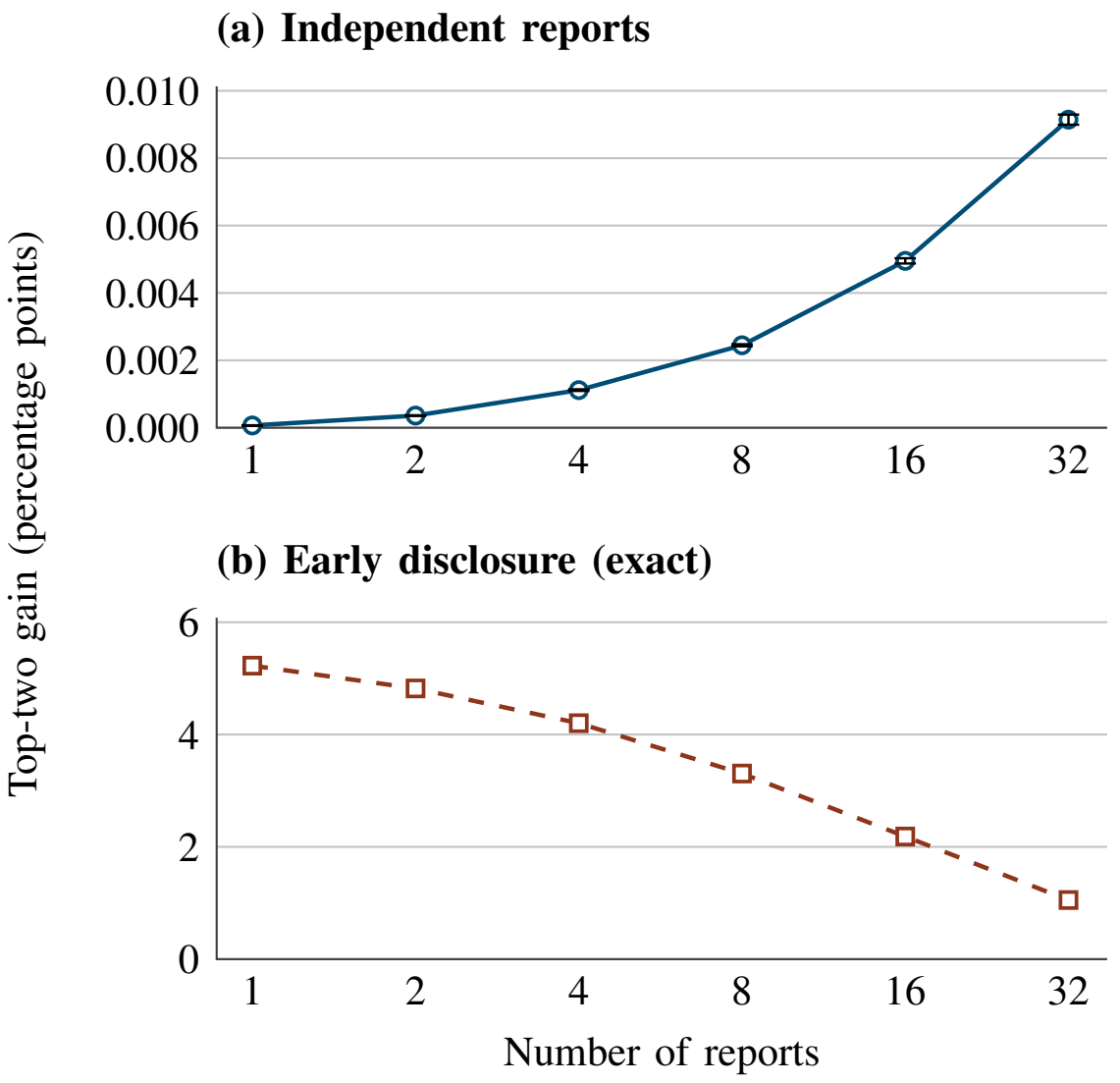
\begin{figure}[htbp]
\centering
\begin{tikzpicture}[x=1cm,y=1cm,font=\footnotesize,outer sep=0pt]
\definecolor{fresh}{RGB}{0,77,118}\definecolor{early}{RGB}{142,53,26}
\begin{scope}[shift={(0,3.58)}]
\node[anchor=west,inner sep=0pt,font=\footnotesize\bfseries] at (0,2.67) {(a) Independent reports};
\draw[black!23,thin] (0,0.00000) -- (6.0,0.00000);
\node[anchor=east] at (0,0.00000) {0.000};
\draw[black!23,thin] (0,0.45400) -- (6.0,0.45400);
\node[anchor=east] at (0,0.45400) {0.002};
\draw[black!23,thin] (0,0.90800) -- (6.0,0.90800);
\node[anchor=east] at (0,0.90800) {0.004};
\draw[black!23,thin] (0,1.36200) -- (6.0,1.36200);
\node[anchor=east] at (0,1.36200) {0.006};
\draw[black!23,thin] (0,1.81600) -- (6.0,1.81600);
\node[anchor=east] at (0,1.81600) {0.008};
\draw[black!23,thin] (0,2.27000) -- (6.0,2.27000);
\node[anchor=east] at (0,2.27000) {0.010};
\draw[black!75,thin] (0,2.30) -- (0,0) -- (6,0);
\draw[fresh,solid,line width=.85pt] (0.24,0.01526663) -- (1.34,0.08189354) -- (2.44,0.25342999) -- (3.54,0.55550750) -- (4.64,1.12408176) -- (5.74,2.07547980);
\node[below] at (0.24,0) {1};
\draw[fresh,fill=white,line width=.7pt] (0.24,0.01526663) circle[radius=1.55pt];
\draw[black,line width=.45pt] (0.24,0.01369713) -- (0.24,0.01683613) (0.24,0.01369713) ++(-.072,0) -- ++(.144,0) (0.24,0.01683613) ++(-.072,0) -- ++(.144,0);
\node[below] at (1.34,0) {2};
\draw[fresh,fill=white,line width=.7pt] (1.34,0.08189354) circle[radius=1.55pt];
\draw[black,line width=.45pt] (1.34,0.07959234) -- (1.34,0.08419475) (1.34,0.07959234) ++(-.072,0) -- ++(.144,0) (1.34,0.08419475) ++(-.072,0) -- ++(.144,0);
\node[below] at (2.44,0) {4};
\draw[fresh,fill=white,line width=.7pt] (2.44,0.25342999) circle[radius=1.55pt];
\draw[black,line width=.45pt] (2.44,0.24786080) -- (2.44,0.25899919) (2.44,0.24786080) ++(-.072,0) -- ++(.144,0) (2.44,0.25899919) ++(-.072,0) -- ++(.144,0);
\node[below] at (3.54,0) {8};
\draw[fresh,fill=white,line width=.7pt] (3.54,0.55550750) circle[radius=1.55pt];
\draw[black,line width=.45pt] (3.54,0.54825499) -- (3.54,0.56276002) (3.54,0.54825499) ++(-.072,0) -- ++(.144,0) (3.54,0.56276002) ++(-.072,0) -- ++(.144,0);
\node[below] at (4.64,0) {16};
\draw[fresh,fill=white,line width=.7pt] (4.64,1.12408176) circle[radius=1.55pt];
\draw[black,line width=.45pt] (4.64,1.10632844) -- (4.64,1.14183508) (4.64,1.10632844) ++(-.072,0) -- ++(.144,0) (4.64,1.14183508) ++(-.072,0) -- ++(.144,0);
\node[below] at (5.74,0) {32};
\draw[fresh,fill=white,line width=.7pt] (5.74,2.07547980) circle[radius=1.55pt];
\draw[black,line width=.45pt] (5.74,2.04135548) -- (5.74,2.10960411) (5.74,2.04135548) ++(-.072,0) -- ++(.144,0) (5.74,2.10960411) ++(-.072,0) -- ++(.144,0);
\end{scope}
\begin{scope}[shift={(0,0)}]
\node[anchor=west,inner sep=0pt,font=\footnotesize\bfseries] at (0,2.67) {(b) Early disclosure (exact)};
\draw[black!23,thin] (0,0.00000) -- (6.0,0.00000);
\node[anchor=east] at (0,0.00000) {0};
\draw[black!23,thin] (0,0.75667) -- (6.0,0.75667);
\node[anchor=east] at (0,0.75667) {2};
\draw[black!23,thin] (0,1.51333) -- (6.0,1.51333);
\node[anchor=east] at (0,1.51333) {4};
\draw[black!23,thin] (0,2.27000) -- (6.0,2.27000);
\node[anchor=east] at (0,2.27000) {6};
\draw[black!75,thin] (0,2.30) -- (0,0) -- (6,0);
\draw[early,dashed,line width=.85pt] (0.24,1.97733026) -- (1.34,1.82378731) -- (2.44,1.58958887) -- (3.54,1.25048274) -- (4.64,0.82630013) -- (5.74,0.39824766);
\node[below] at (0.24,0) {1};
\draw[early,fill=white,line width=.7pt] (0.24,1.97733026) ++(-.054,-.054) rectangle ++(.108,.108);
\node[below] at (1.34,0) {2};
\draw[early,fill=white,line width=.7pt] (1.34,1.82378731) ++(-.054,-.054) rectangle ++(.108,.108);
\node[below] at (2.44,0) {4};
\draw[early,fill=white,line width=.7pt] (2.44,1.58958887) ++(-.054,-.054) rectangle ++(.108,.108);
\node[below] at (3.54,0) {8};
\draw[early,fill=white,line width=.7pt] (3.54,1.25048274) ++(-.054,-.054) rectangle ++(.108,.108);
\node[below] at (4.64,0) {16};
\draw[early,fill=white,line width=.7pt] (4.64,0.82630013) ++(-.054,-.054) rectangle ++(.108,.108);
\node[below] at (5.74,0) {32};
\draw[early,fill=white,line width=.7pt] (5.74,0.39824766) ++(-.054,-.054) rectangle ++(.108,.108);
\end{scope}
\node[rotate=90] at (-1.28,3.0) {Top-two gain (percentage points)};
\node at (3,-.65) {Number of reports};
\end{tikzpicture}
\caption{Gain in top-two accuracy over native reports, in percentage points. Panel (a) uses independent reports and paired Monte Carlo estimates at all six counts, including one. Pointwise 95\% intervals can be narrower than the markers. Panel (b) compares memoized observations with early disclosure of the permanent response using exact gains. At eight reports the two native accuracies are approximately $61.55\%$ and $60.83\%$, respectively. The vertical scales differ.}
\label{fig:ranks}
\end{figure}

\paragraph*{Independent reports}
With the penalized table and fixed column labels, we draw fresh shifts and report randomness at every transmission. We sample from the law $R$ with no marked positions. Let $O$ denote an observation and $w_d(O)=\pi(d)P(O\mid d)/R(O)$ the score of domain $d$ within the observed cohort. Let $B_Y$ and $B_T$ be the optimal two-element lists given the decoded sequence and the full transcript, respectively. On the same draw we compute
\[
 \sum_{d\in B_T} w_d(T)-\sum_{d\in B_Y} w_d(T).
\]
Both sums use the full scores. Their difference is nonnegative because $B_T$ maximizes the first sum. By change of measure its expectation is the gain in success probability. An independent implementation gave $0.002438$ percentage points at eight reports, within the paired interval $[0.002415,0.002480]$.

\paragraph*{Early disclosure of the permanent response}
A single permanent response $Z$ generates all instantaneous reports. For native observations, the count of ones at each position is sufficient. Under the all-unmarked law we condition on the counts at positions shared by multiple domains, leaving independent scores within each cohort. At a fixed threshold, let $N$ count scores above it. The expected number of the largest two above the threshold is $2-2\Pr(N=0)-\Pr(N=1)$. We average these probabilities over shared counts within each group of overlapping domains and combine independent groups. Integrating over thresholds and averaging over cohorts gives exact accuracy. Two integer calculations agree on the reduced fractions for all six gains from revealing $Z$ at the outset.

We also simulated this comparison, pairing each permanent response with its noisy sequence. The exact gain fell inside five of the six pointwise intervals. At 32 reports the exact gain was $1.052637$ percentage points and the simulated interval was $[1.053966,1.063470]$, rounded outward. Figure~\ref{fig:ranks}(b) uses the exact calculation throughout.

\paragraph*{Monte Carlo error}
In each model, 16 independently seeded replicates each comprise 2,048 paths per cohort for 32 cohorts. Each path supplies all six report counts. Replicate $r=0,\ldots,15$ uses \texttt{mt19937\_64} with seeds $245671093+41719r$ for independent reports and $937490202+51217r$ for memoized reports. Splitting the fixed simulation budget into 16 groups gives independent estimates of the gain while retaining the same cohort allocation in each. We form pointwise intervals from the replicate means using Student's $t$ with 15 degrees of freedom. These intervals measure simulation error conditional on the prior, cohorts and model, with no simultaneous coverage guarantee.

For each path $i$ and observation type, set $W_i=\sum_d w_d(O_i)$. Table~\ref{tab:weight-diagnostics} reports the effective sample size $(\sum_i W_i)^2/\sum_i W_i^2$ and the largest normalized weight $\max_i W_i/\sum_i W_i$, pooling $1{,}048{,}576$ paths. These statistics measure concentration of the mixture likelihood ratios. They do not quantify uncertainty in the paired difference. For the permanent response alone the values are constant at 895,231 and $2.572\times10^{-6}$.

\begin{table}[htbp]
\centering
\caption{Weight concentration by report count. Effective sample size (ESS) is rounded to the nearest integer. Shares are in millionths of the total weight.}
\label{tab:weight-diagnostics}
\begin{tabular}{@{}rrrrrrr@{}}
\toprule
& \multicolumn{2}{c}{Fresh reports} & \multicolumn{2}{c}{Full transcript} & \multicolumn{2}{c}{Memoized reports}\\
\cmidrule(lr){2-3}\cmidrule(lr){4-5}\cmidrule(lr){6-7}
Count & ESS & Max.\ share & ESS & Max.\ share & ESS & Max.\ share\\
\midrule
1 & 1,038,887 & 1.165 & 1,038,881 & 1.165 & 1,038,869 & 1.165\\
2 & 1,029,076 & 1.398 & 1,029,064 & 1.397 & 1,030,027 & 1.391\\
4 & 1,009,097 & 1.862 & 1,009,074 & 1.864 & 1,014,656 & 1.678\\
8 & 967,843 & 3.278 & 967,797 & 3.279 & 990,665 & 2.044\\
16 & 880,422 & 7.735 & 880,321 & 7.692 & 958,699 & 2.277\\
32 & 695,682 & 33.394 & 695,284 & 34.171 & 925,570 & 2.399\\
\bottomrule
\end{tabular}
\end{table}

\subsection{Disclosure and compression of the permanent response}
\paragraph*{Sequence privacy}
At a marked position the permanent bit is one with probability $5/8$, versus $3/8$ elsewhere. Conditional on this bit, the instantaneous probabilities of a one are $3/4$ for bit one and $1/2$ for bit zero. For $s$ ones in $m$ observations at a position, put
\[
 r_m(s)=3^s2^{-m},\qquad h_m(s)=\frac{3+5r_m(s)}{5+3r_m(s)} .
\]
Here $r_m$ compares likelihoods for the two permanent bits, and $h_m$ compares a marked with an unmarked position after averaging over that bit. Since $h_m$ is increasing, two disjoint pairs with counts $m$ on the first pair and zero on the second attain the sequence parameter $2\ln(h_m(m)/h_m(0))$. It increases to $4\ln(5/3)$. Independent reports instead give $2m\ln(H/L)$. The latter also holds for the independent compressed transcripts by composition and the lower bound from their decoded reports. These parameters concern the full sparse domain.

\paragraph*{Encoding $Z$ itself}
For the uniform prior on 8,256 inputs, $I(X;Z)$ is approximately $0.35971011$ bits. Applying the fixed-table rule to the permanent channel with $p=3/8$, $q=5/8$ and 12 ones per column gives an additional $[4.0554,4.0565]\times10^{-3}$ bits, about $1.13\%$ of $I(X;Z)$. This calculation uses a separate table, \nolinkurl{data/permanent.bin}, and the variance bounds in Part F. It measures the extra information in the encoding given $Z$, separately from the effect of disclosing $Z$ early.

\paragraph*{One instantaneous report conditional on $Z$}
Part L gives a 42-bit lower bound when the collector has no prior observation of $Z$ and exact simulation is required for every $Z$. If we restrict the allowed weights of $Z$ to a set $A$, the same argument gives
\[
 M\ge 2^{-128}\sum_{t=0}^{128}\binom{128}{t}
    \max_{w\in A} 3^{\min(t,w)}2^{-w}.
\]
Indeed, for an output of weight $t$ the best choice of a vector of weight $w$ puts as many ones as possible on the output's ones. For weights fixed at 40, 48 or 56 the respective base-two logarithms of the sum are about 23.40, 28.08 and 32.67. Allowing all weights from 40 through 56 gives 32.70. 

\subsection{Communicating the public state}
A common cyclic shift can be absorbed into the address. The remaining 127 relative shifts require 635 bits, plus $\log_2 m$ for the permutation. The parties preinstall the 512-byte table and, when applicable, a 112-byte ordering. We packed the setup and reply separately for the 12 designs in Table~\ref{tab:all-layouts} and three additional cyclic orderings of the mean-only table used only for packing and bound checks. All $15\cdot8{,}256=123{,}840$ decoded vectors matched the selected rows. Each 32-choice design used 660,480 setup bytes and 5,160 reply bytes, or $645/128$ times the 132,096 bytes for direct upload. These counts exclude installation, headers and timing.

For the 136-table protocol, an eight-bit label and a 717-bit permutation rank give 730 bits including the reply. The binary tables occupy 68 KiB before encoder parameters. A separate 128-table protocol with adjusted row weights uses a seven-bit label and 729 bits in total. Its maximum excess lies in $[9.969721774,9.969721778]$ microbits. Its payload for 8,256 fresh setups and replies was 747,168 downlink and 5,160 uplink bytes.

If the same shifted table is reused, deterministic decoding allows only 32 possible reports. With independent address draws at fixed input, the probability that two reports coincide is $\sum_y r_y^2\ge 1/32$, where $r_y$ is the probability of decoding $y$. For native memoized reports on a pair this probability is $(35/64)^{126}(37/64)^2\simeq3.15\times 10^{-34}$. Even adaptive address choices must repeat a vector within 33 reports. A decoder given $Z$ can instead use fresh randomness to generate the full sequence.